\documentclass[hypertexnames=false,twocolumn,aps,superscriptaddress,prl]{revtex4-2}
\usepackage{array, makecell}

\usepackage{fancyref}
\usepackage{hyperref}
\usepackage{dcolumn}
\usepackage{bm}
\usepackage{tikz}
\usepackage{pgfplots}
\pgfplotsset{compat=1.18}
\tikzset{>=latex}
\usetikzlibrary{quantikz}
\usepackage{amsfonts}
\usepackage{amssymb}

\usepackage{booktabs}

\newlength{\stagew}\AtBeginDocument{\settowidth{\stagew}{Stage}}

\newcommand{\decodercell}[1]{\parbox[t]{\dimexpr\textwidth-\stagew-2\tabcolsep\relax}{\raggedright\strut#1\strut}}

\usepackage[mode=buildnew]{standalone}

\usepackage{lipsum}
\usepackage{graphicx} 
\usepackage{standalone}
\usepackage[caption=false]{subfig}
\usepackage[percent]{overpic}
\usepackage{verbatim}
\usepackage{tcolorbox}

\usepackage{physics} 
\usepackage{enumerate}
\usepackage{dsfont}
\usepackage{xcolor}

\usepackage[normalem]{ulem}
\usepackage[capitalise]{cleveref}

\usepackage{lipsum}

\begin{document}

\title{Ultra-high-rate qLDPC codes with static qubits
}

\author{Laura Pecorari}
\affiliation{University of Strasbourg and CNRS, CESQ and ISIS (UMR 7006), aQCess, 67000 Strasbourg, France}

\author{Guido Pupillo}
\affiliation{University of Strasbourg and CNRS, CESQ and ISIS (UMR 7006), aQCess, 67000 Strasbourg, France}
\affiliation{Institut Universitaire de France (IUF), 75000 Paris, France}

\date{\today}

\begin{abstract}
Quantum error correction can enable reliable quantum computation, but its physical-qubit overhead remains a major obstacle. High-rate codes, which encode many logical qubits within one block, reduce this overhead, but at the highest rates their connectivity requirements have mostly tied them to reconfigurable qubit platforms. Here we show that compact ultra-high-rate quantum low-density parity-check codes can instead run on static processors. Removing selected checks from bivariate bicycle codes with heavier checks caps the distance at the check weight. We develop a family of codes  that saturate this cap at rates up to $3/7$ with exactly certified distances up to $18$ with just a few hundred data qubits, while higher rates are reached below the cap. Their checks are either confined to a bounded disk, as required for neutral atoms coupled through atomic buses, or combine a compact core with a few long-range links, as suited to multilayer superconducting circuits. Under circuit-level noise at a physical error rate of $10^{-3}$, a distance-$16$ code reaches a logical error rate of $\sim2\times10^{-11}$ per logical qubit and round with fewer than four physical qubits per logical qubit, and an extrapolated $\sim10^{-17}$ under erasure-dominated gate noise, as relevant for erasure conversion and detected atom loss. In static atom arrays, the estimated gate and readout times per logical qubit are two to three orders of magnitude shorter than in shuttling-based experiments. These results open a route to compact, fast quantum memories without qubit transport.

\end{abstract}

\maketitle

Quantum low-density parity-check (qLDPC) codes, in which each stabilizer acts on only a few qubits and each qubit participates in only a few stabilizers, are highly desirable for reducing the qubit overhead of fault-tolerant quantum computation, since a single code block can encode many logical qubits~\cite{Breuckmann_2021,panteleev2022asymptoticallygoodquantumlocally}. Recent theoretical breakthroughs are pushing the parameters of these codes towards their limits~\cite{Kasai_2026,yang2026designercodesgalacompact,lee2026designprinciplesultrahighratequantum,bhardwaj2026highrateqldpcprocessors,lu2026quantumerrorcorrectionultralow}, and the most advanced proposals for ultra-high-rate codes reach encoding rates $k/n \to 1/2$, with $k$ the number of logical qubits and $n$ the number of physical data qubits (i.e., the block size), at code distances $d$ relevant for practical algorithms, while retaining a sizable automorphism group, formed by the qubit permutations that map the stabilizer group onto itself and thus act as logical gates. Many of these constructions can be cast in a common framework as lifts over a product group $H_k \times C_m$, or its semidirect generalization $H_k \ltimes C_m^{k}$~\cite{yang2026designercodesgalacompact}. In this framework, a small non-abelian factor $H_k$ provides the so-called \emph{active orthogonality}, through which the CSS commutation condition is enforced only on a selected subset of stabilizer rows, while the remaining rows, which do not need to commute with the kept ones, are discarded. The large abelian factor $C_m$ instead provides the automorphisms of the code, which enable fast logical operations without resorting to lattice surgery, such as virtual permutation gates and fold-transversal Clifford gates on codes with a $ZX$ duality~\cite{yang2026designercodesgalacompact}.

Ultra-high-rate codes, however, come at a large price in terms of locality. The Bravyi-Poulin-Terhal (BPT) bound states that any stabilizer code with stabilizers acting only on nearby qubits of a two-dimensional array must satisfy $kd^2 \le cn$, with $c$ a constant that grows with the interaction range~\cite{Bravyi_2010}. At a fixed rate $k/n$, the code distance $d$ thus cannot grow with the block size $n$, and any increase in distance comes at the cost of a quadratic reduction of the achievable rate. Existing ultra-high-rate codes circumvent this bound by giving up locality altogether, namely by employing stabilizers whose support spans the full qubit array, and theoretical proposals for these codes have so far been mostly restricted to platforms that can physically move distant qubits, such as reconfigurable neutral atom arrays~\cite{Zhao_2026,yang2026designercodesgalacompact} or shuttled spin qubits~\cite{siegel2026nestultrahighrateqldpccodes}.

Currently, no experimental platform combines fast operation with the connectivity required by high-rate codes at scale. Neutral atom arrays have scaled to several thousand atoms with coherence times exceeding ten seconds and two-qubit gate fidelities of $\sim 99.9\%$~\cite{Manetsch_2025,wang_2026,Evered_2023,Evered_2026,Liu_2026}, and, since optical tweezers can move atoms between gates, they have realized surface codes below threshold, small high-rate code blocks and toric codes with real-time replacement of lost atoms~\cite{Bluvstein_2025,AtomComputing_2026}, but atom transport and readout make a single syndrome-extraction cycle last several milliseconds~\cite{Bluvstein_2025}. Superconducting processors, by contrast, complete a cycle about three orders of magnitude faster, in $\sim 1\,\mu$s~\cite{google2024}, but their couplers are fixed and mostly connect nearest-neighbor qubits. Proposals for such static platforms, including atom arrays that avoid the time cost of shuttling~\cite{Poole_2025,n1ll-yxtt}, have therefore relied on surface and cyclic hypergraph-product (La-cross) codes~\cite{Pecorari_2025,Hong_2024}, whose stabilizers stay local at the cost of a reduced rate, or on bivariate bicycle (BB) codes with a few long-range links through additional wiring layers~\cite{Bravyi_2024,Voss_2024,Mathews_2026}, of which an $[[18,4,4]]$ instance on $32$ qubits has recently been realized~\cite{Wang_SC_2026}. Higher-rate codes have been proposed for multilayer superconducting chips at rate $1/5$ with a few hundred qubits~\cite{bhardwaj2026highrateqldpcprocessors} and, very recently, at rate $1/2$ with several thousand~\cite{Armillary_2026}.

Ideally, one would therefore combine the operational speed of static platforms with all the code properties desirable for fault-tolerant quantum computing, namely an ultra-high rate, a large code distance, a compact block size, a sizable automorphism group for logical operations, and competitive logical error suppression below threshold. In this work, we show that this is possible by introducing a family of compact qLDPC codes that reach rates up to $3/7$ with large certified distances $d\sim10$--$18$, and whose stabilizers are all laid out explicitly for static hardware. Examples include the $[[154,44,10]]$, $[[476,204,16]]$ and $[[532,228,18]]$ codes, the latter encoding more than five times as many logical qubits per physical qubit as the $[[144,12,12]]$ Gross code~\cite{Bravyi_2024}, at a larger distance.

Our construction generalizes BB codes~\cite{Bravyi_2024} to higher stabilizer weights via \emph{puncturing}, which we define, in analogy to punctures in topological codes, as switching off a subset of stabilizers by removing their ancillas while keeping all data qubits. Puncturing here requires all stabilizers to commute and raises the rate by no longer measuring some of them rather than by discarding those that fail to commute~\cite{yang2026designercodesgalacompact}. Each switched-off stabilizer that is independent of the kept ones then frees one logical qubit, analogously to a hole in the surface code, while itself remaining a logical operator, such that the code distance is upper bounded by the stabilizer weight, $d \le w$~\cite{Lim_2021,yang2026designercodesgalacompact}. Interestingly, we find that this bound, and thus a growing $w$, is the only price to pay in the code parameters, since a systematic choice of the punctured stabilizers saturates $d=w$ at high rates and compact block sizes from $w=10$ up to $w=18$. In addition, we introduce \emph{symmetric puncturing}, in which the switched-off stabilizers form a periodic pattern that preserves a larger translation symmetry, and thus more automorphisms for logical operations, without additional qubits and, for several codes, without loss in code distance.

\begin{figure*}[t!]
    \centering
    \includegraphics[width=\linewidth]{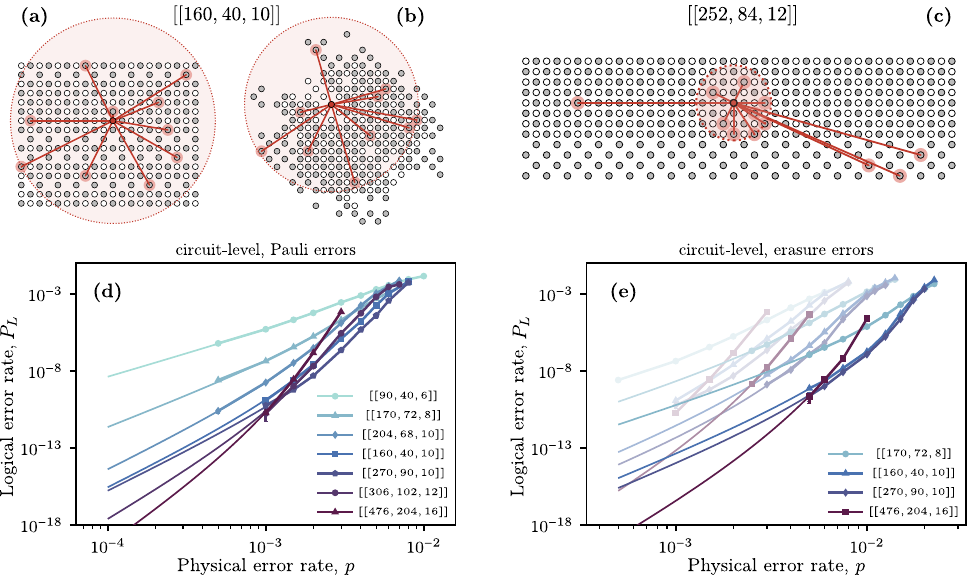}
    \caption{Static layouts and circuit-level performance. (a) Double-fold layout of the bounded-disk code $[[160,40,10]]$ on a $16\times20$ grid of lattice spacing $a$ (gray: data qubits, white: ancillas). The sites of switched-off stabilizers stay empty. One $X$ stabilizer and its interaction disk are highlighted in red. The largest extent over all stabilizers is $r_{\max}=13.6a$, i.e. $34\,\mu$m for $a=2.5\,\mu$m, lying within the bus reach $R_{\rm dsk}=50\,\mu$m. (b) The same code placed by the layout optimizer, which lowers $r_{\max}$ to $12.0a$ at the price of an irregular occupation pattern. (c) Cluster-and-rung code $[[252,84,12]]$ on its periodic grid, where one $X$ stabilizer combines a compact core (red disk) with four long-range rungs. Circuit-level performance. (d) Logical error rate per logical qubit and per round under circuit-level depolarizing noise of strength $p$, with binomial error bars and fits $p^{a}e^{c_0+c_1p}$, $a=\lceil d_{\rm circ}/2\rceil$, extrapolated to $p=10^{-4}$. (e) Logical error rate per logical qubit and per round under circuit-level erasure noise with a fraction $R=0$, $0.6$ and $0.98$ of two-qubit gate errors converted into heralded erasures, from light to saturated colors. In both cases, syndromes are decoded with a telescoping decoder built on belief propagation, which under erasures uses the heralded locations to set the priors of the corresponding faults (see Methods).}
    \label{fig:1}
\end{figure*}

Crucially, the static layout is a hard constraint on our codes, which takes different forms on different platforms. We consider two layouts, which we refer to as \emph{bounded-disk} and \emph{cluster-and-rung}. In the former, each stabilizer is contained within a disk around its ancilla whose radius is set by the maximum gate range, as required in static neutral atom arrays where long-range gates are mediated by atomic buses~\cite{n1ll-yxtt}. In the latter, each stabilizer combines a compact local cluster with a few long-range links, as offered by the additional wiring layers of superconducting chips in the layout proposed for the Gross code~\cite{Bravyi_2024}.

We quantify the time gained by static operation and assess the logical performance of these codes via extensive Monte Carlo simulations. For static atom arrays with bus gates of $\sim0.1$--$0.35\,\mu$s (Rabi frequencies of $4$--$10$\,MHz) applied sequentially and a readout time of $200\,\mu$s per round, we estimate cycle times of $0.3$--$2.1$\,ms, below $1$\,ms for all codes at $10$\,MHz, excluding the time needed to address consecutive gates, which we discuss separately. Per logical qubit, this is more than two orders of magnitude faster than current shuttling-based experiments~\cite{Bluvstein_2025}, and four to seven times faster than theoretical estimates for future ultra-high-rate codes in rearrangement-based architectures~\cite{yang2026designercodesgalacompact}. We simulate memory experiments under circuit-level noise, both for Pauli errors and for heralded erasures, the latter being the relevant error model for erasure-converted gates~\cite{Wu_2022} and, via loss-detection units, for atom loss~\cite{Perrin_2025,Perrin_2026}, and decode them with an extension of the recently introduced telescoping decoder~\cite{bhardwaj2026highrateqldpcprocessors} to heavy stabilizers. We find that the $[[476,204,16]]$ code reaches a logical error rate per logical qubit and round of $2\times10^{-11}$ under Pauli noise at $p=10^{-3}$, and an extrapolated $10^{-20}$ at $p=10^{-4}$, while an extrapolation of our erasure simulations to $p=10^{-3}$ yields $\sim 10^{-17}$ when $98\%$ of the two-qubit gate errors are converted into erasures.

To our knowledge, these are the first compact ultra-high-rate codes designed for static quantum processors, where locality is a hard constraint rather than a cost paid in transport time. Staying just below rate $1/2$ lets them reach the distance bound with a few hundred qubits, so that they combine a rate close to that of Ref.~\cite{yang2026designercodesgalacompact} with block sizes and explicit hardware layouts comparable to those of Ref.~\cite{bhardwaj2026highrateqldpcprocessors}, while keeping the simple abelian structure of BB codes. Together with their logical performance under both Pauli and erasure noise, this shows that static hardware with fixed couplings is a competitive candidate for fast quantum memories and computation at ultra-high encoding rates.

\section{Results}
Combining an ultra-high rate with a static layout of fixed connectivity requires a suitable code family.
Bivariate bicycle (BB) codes~\cite{Bravyi_2024} are a natural starting point, since their abelian circulant structure makes all $X$ ($Z$) stabilizers translates of a single pattern of bounded weight, which can be laid out either within a bounded region or as a nearly local two-dimensional cluster complemented by a few long-range links, as required by a static layout.
We depart from the weight-$6$ BB codes of Ref.~\cite{Bravyi_2024}, whose rates do not exceed $1/6$, in two ways. 
First, we admit larger stabilizer supports, $w=10$-$18$, as large as or larger than in recent ultra-high-rate designs~\cite{lee2026designprinciplesultrahighratequantum,yang2026designercodesgalacompact}. A higher stabilizer weight leaves more freedom in choosing which qubits each stabilizer acts on, and this is what lets a code reach a high distance while every stabilizer stays confined to a bounded spatial range. Second, we \emph{puncture} the code, namely we switch off whole blocks of stabilizers, which releases logical qubits and raises the rate. Puncturing caps the distance at the stabilizer weight, $d\le w$. The question we address is therefore how high the rate can be pushed while the distance stays at this cap and the embedding stays static.

In the following, we first construct the codes and certify their distances exactly, reaching rates up to $3/7$ at block sizes of up to a few hundred qubits. We then translate the hardware constraints of static neutral atom arrays and superconducting circuits into two code shapes and embed the codes accordingly, estimate the duration of a syndrome round with static qubits, and finally simulate memory experiments under circuit-level noise, considering both Pauli errors and heralded erasures.

\subsection{High-weight bivariate bicycle codes}
We construct Calderbank--Shor--Steane (CSS) codes, in which every stabilizer is a product of either Pauli $X$ or Pauli $Z$ operators. The qubits are split into two halves of $\ell m$ qubits each, so that $n=2\ell m$ for some integers $\ell$ and $m$. Within each half, a qubit carries a label $(i,j)$ with $i\in\{0,\dots,\ell-1\}$ and $j\in\{0,\dots,m-1\}$, and both coordinates are taken cyclically, so that the labels of each half form an $\ell\times m$ torus. Any code has $\ell m$ stabilizers of each type, one for each position $(i,j)$ of the torus, and all stabilizers of the same type are translates of a single pattern.

The stabilizer pattern is fixed by two polynomials~\cite{Bravyi_2024}
\begin{equation}
A=\sum_{(a,b)\in S_A} x^{a}y^{b},\qquad B=\sum_{(c,d)\in S_B} x^{c}y^{d},
\end{equation}
with $x^\ell=y^m=1$, where each term $x^a y^b$ denotes a shift by $(a,b)$ on the torus. The $X$-type stabilizer with label $(i,j)$ acts on the qubits $(i+a,\,j+b)$ of the first half, one for each term of $A$, and on the qubits $(i+c,\,j+d)$ of the second half, one for each term of $B$. Every stabilizer therefore acts on $w=|S_A|+|S_B|$ qubits, and we call $w$ the \emph{stabilizer weight}. The $Z$-type stabilizers use the same shifts with the opposite sign and with the roles of the two halves exchanged, so that the $Z$-type stabilizer with label $(i,j)$ acts on the qubits $(i-c,\,j-d)$ of the first half and $(i-a,\,j-b)$ of the second half. 

In matrix form, each term $x^a y^b$ becomes the $\ell m\times\ell m$ permutation matrix that sends label $(i,j)$ to $(i+a,\,j+b)$, and $A$ and $B$ become sums of $|S_A|$ and $|S_B|$ such matrices. Writing each stabilizer as a row of zeros and ones over the $n$ qubits, the $X$- and $Z$-type stabilizers form the two parity-check matrices
\begin{equation}
H_X=[\,A \mid B\,],\qquad H_Z=[\,B^{\top}\mid A^{\top}\,],
\label{eq:HXHZ}
\end{equation}
where the transpose $A^{\top}$ is again of the form of $A$, with every shift reversed. An $X$-type and a $Z$-type stabilizer commute if they share an even number of qubits, which in matrix form reads $H_XH_Z^{\top}=AB+BA=0$ modulo $2$. Because shifts on a torus commute, $AB=BA$, and this condition holds for any choice of polynomials. The Gross code is the case $|S_A|=|S_B|=3$, i.e. $w=6$~\cite{Bravyi_2024}.

\subsection{Contiguous and symmetric puncturing}
The key ingredient that allows our codes to reach rates up to $3/7$ is \emph{puncturing}, which consists of switching off a subset of the stabilizers in order to free logical qubits.
Specifically, we keep only the stabilizers whose first coordinate $i$ takes one of $J<\ell$ chosen values, the same for $X$ and $Z$, and switch off all others.
Here, we define \emph{contiguous} puncturing, where these values are $0,\dots,J-1$, and \emph{symmetric} puncturing, where these values are spread periodically over $0,\dots,\ell-1$. Each of the $2(\ell-J)m$ stabilizers switched off can free one logical qubit, therefore the punctured code encodes $k=n-\operatorname{rank}H_X-\operatorname{rank}H_Z\ \ge\ n-2Jm$, i.e.
\begin{equation}
\frac{k}{n}\ \ge\ 1-\frac{J}{\ell},
\label{eq:rate}
\end{equation}
with equality when the kept stabilizers are all independent, as they are for almost all of the codes we discuss below. 

Switching off stabilizers also has the following effects. First, the fraction of stabilizers switched off sets the rate, to a good approximation. Then, it physically removes their ancilla qubits, hence a punctured code needs fewer ancilla qubits, namely only $2Jm$ ancillas instead of $n$. Nevertheless, there is a limit to the maximum number of stabilizers that can be switched off. In fact, puncturing requires every qubit to remain in at least one kept stabilizer of each type, otherwise an error on that qubit would be undetectable. For contiguous puncturing, this is realized when the first components of the shifts in $A$, and likewise in $B$, leave no gap larger than $J$ around the cycle of length $\ell$. Then, puncturing off more stabilizers forces the retained ones to be more spread out non-locally, with consequences for the code layouts discussed below.

The symmetric puncturing we have introduced also turns the choice of which stabilizers to keep into a design parameter, which determines the symmetries and the automorphisms available in the resulting code. An automorphism is a permutation of the qubits that maps the stabilizer group onto itself. It performs a logical operation simply by relabelling qubits, and for CSS codes it acts on the logical qubits as a circuit of CNOT gates~\cite{koh2026achievinglimitsautomorphismgates,difini2026fastcomputationalprimitiveslacross}. 
Before puncturing, the code is invariant under translations of the torus. Moving every qubit and every stabilizer from $(i,j)$ to $(i+a,\,j+b)$, for any fixed $(a,b)$, maps the code onto itself, so that each of these $\ell m$ translations is an automorphism. Puncturing, instead, partially breaks this symmetry and thus shrinks the automorphism group of the code. Since contiguous puncturing keeps only the stabilizers with $i<J$, no translation along $i$ remains an automorphism, and only the $m$ translations along $j$ survive. Symmetric puncturing instead recovers some of the lost automorphisms. If the kept values of $i$ form a pattern that repeats $p$ times around the $\ell$ values of $i$, which requires $p$ to divide both $\ell$ and $J$, the translations along $i$ by multiples of $\ell/p$ survive as well, giving $pm$ automorphisms.

The additional automorphisms cost no extra qubits, but the choice of pattern also changes the code itself. Applied to the same polynomials, symmetric puncturing keeps the distance of the contiguous version for some codes, raises $k$ at equal distance for others, and lowers the distance for others still, and it changes which ancillas are present in the layout. We therefore treat the puncturing pattern as part of the search, and in some of our searches we also tested symmetric patterns on the best candidates that allow it, namely whenever $\ell$ and $J$ are even (see Methods).

\subsection{Saturating $d=w$: code search and exact certification}
\label{sec:cap}
Puncturing gains logical qubits at the price of capping the code distance at the stabilizer weight, $d \le w$, as is well known for topological codes such as the surface code~\cite{Raussendorf_2007,Fowler_2012,Lim_2021}.
In fact, a switched-off stabilizer still commutes with all kept stabilizers, but is no longer measured.
Unless it is a product of kept stabilizers, a case we exclude since it frees no logical qubit, it thus acts on the encoded qubits undetected, i.e., it is a logical operator of weight $w$.

In this work, we aim at punctured codes that saturate this bound at the highest possible rate, such that the distance remains sufficient for deep quantum algorithms~\cite{Cain_2026}.
Saturating $d=w$, however, is not trivial, as can be understood from the surface code analogy.
There, switching off stabilizers opens holes that encode new logical qubits, whose logical operators include strings encircling a hole or connecting it to another hole or to the code boundary.
If holes are opened too close to each other or to a boundary, these strings become short, and the distance drops.
For this reason, removing stabilizers to gain rate has traditionally been regarded as a suboptimal construction in topological codes~\cite{Fowler_2012,yang2026designercodesgalacompact}.
Recent ultra-high-rate constructions instead employ non-abelian group algebras~\cite{Kasai_2026,yang2026designercodesgalacompact}, in which the rows left out need not commute with the kept stabilizers and thus do not cap the distance, which exceeds the weight for codes of more than a thousand qubits~\cite{yang2026designercodesgalacompact}. When the non-abelian factor of Ref.~\cite{yang2026designercodesgalacompact} is trivial, all rows commute and the construction reduces to puncturing as defined here, and two codes of this kind, $[[132,30,12]]$ and $[[672,336,12]]$, already saturate $d=w$ at $w=12$. Here we show that, within BB codes, a systematic search saturates $d=w$ up to $w=18$, at rates up to $3/7$ and block sizes of a few hundred qubits, with layouts compatible with static hardware.

To this purpose, we fix the weight $w$ and the sizes $\ell$, $m$ and $J$, which set the block size $n=2\ell m$ and a rate of at least $1-J/\ell$, and draw the polynomials $A$ and $B$ of Eq.~\eqref{eq:HXHZ} at random, with constraints set by the target platform (see below).
Each candidate is first screened with a fast randomized upper bound on its distance.
Since this bound can overestimate the distance, we then certify the distance of the best candidates exactly, by enumerating all low-weight undetectable errors that are connected on the Tanner graph (see Methods).
This exact certification guarantees that the reported distances are not mere upper bounds, which is crucial for the scaling of the logical error rates shown in Fig.~\ref{fig:1}(d)-(e) and discussed below.

We find that the distance falls below $w$ whenever either the number of kept blocks $J$ or $m$ is too small, and a larger value of one only partially compensates for the other.
For example, for $J=6$, $m=9$ suffices to reach $d=w=12$, while none of our codes with $J=3$ reaches the bound, even for $m=22$.
Above a rate of $3/7$, we found no instance saturating the bound within our computational budget.
Since our aim is to show that the bound can be reached at ultra-high rates on each platform, rather than to enumerate all such codes, our search is not exhaustive, and its extent was set by the available computing time.
In the following, we discuss how the hardware constraints of different platforms shape the connectivity of the resulting codes.

\subsection{Hardware constraints and code shapes}
\label{sec:locality}
In a static (as opposed to rearrangement-based) architecture, qubits are not moved, such that every stabilizer must be measured via the fixed couplings provided by the hardware.
We place the qubits on a square lattice of spacing $a$, with alternating data and ancilla qubits as in the unrotated surface code [Fig.~\ref{fig:1}(a)--(c)].
We define the reach of a stabilizer as the largest distance between its ancilla and one of its data qubits, and denote by $r_{\max}$ the largest reach in a code, with all reaches given in units of $a$, which is a free hardware parameter.
The two static platforms we consider limit the reach in different ways, and each limit suggests a natural shape for the stabilizers.

In static neutral atom arrays, nearest-neighbor gates are typically implemented via the Rydberg blockade mechanism using time-optimal laser pulses~\cite{Jandura_2022}.
For long-range gates, several static approaches are possible, and here we assume that distant atoms are entangled via atom-bus gates~\cite{n1ll-yxtt}.
There, ancillas placed between the two target atoms act as mediators, are driven by their own global laser and are disentangled at the end of the gate, such that no atom moves during the computation and no additional atoms are needed.
Bus-mediated gates can reach separations beyond $40\,\mu$m, with infidelities below $10^{-3}$ that grow with the number of mediators~\cite{n1ll-yxtt}.
A static atom array therefore supports links of any orientation up to a maximum length $R_{\mathrm{dsk}}$, which we take as $R_{\mathrm{dsk}}=20a$, i.e., $50\,\mu$m for $a=2.5\,\mu$m, noting that a smaller spacing allows for proportionally longer reaches in units of $a$.
Each stabilizer must then fit within a disk of radius $R_{\mathrm{dsk}}$ around its ancilla, $r_{\max}\le R_{\mathrm{dsk}}$, and we refer to such codes as \emph{bounded-disk} codes.

In superconducting processors, qubits are instead coupled by physical lines routed on a stack of fabrication tiers, i.e., separate chip layers bonded on top of each other.
The qubit tier provides couplers to the four nearest neighbors of each qubit, while all other couplings must be routed through the tiers above, which are reached via vertical interconnects such as through-silicon vias and bump bonds~\cite{Mathews_2026}.
Long couplers are particularly demanding, since they occupy chip area, require additional tiers to cross other lines, and are more exposed to loss and crosstalk than short ones~\cite{Mathews_2026}.
Superconducting hardware therefore favors stabilizers consisting of a compact core of short couplers plus a few long-range links, and we refer to such codes as \emph{cluster-and-rung} codes.
Weight-$6$ BB codes~\cite{Bravyi_2024} already follow this design, with two long-range couplers per qubit, although their explicit routing can require up to five tiers~\cite{Mathews_2026}.
We extend this design to higher weights and rates, allowing for up to four long-range rungs per stabilizer.

We note that the distinction between the two shapes is geometric, and not necessarily tied to a given platform.
Bounded-disk codes could run on superconducting hardware with many couplers of moderate length, and cluster-and-rung codes on atom arrays with a few longer bus gates, which are slower and of lower fidelity but fewer in number.
Cluster-and-rung codes are also well suited to hybrid architectures aimed at minimizing atom motion~\cite{Rines_2026}, where only the few rungs would require rearrangement while the quasi-local core is executed statically, as well as to cavity-coupled architectures~\cite{Jandura_2024,Grinkemeyer2025,desantis2026realizationcavitycoupledrydbergarray}.

The two shapes enter our code search in different ways.
For cluster-and-rung codes, we restrict all terms of $A$ and $B$ to a small neighborhood of the origin except for two terms in each polynomial, which yields the long-range rungs.
For bounded-disk codes, we instead leave all terms unconstrained, and determine the reach of each code afterwards by embedding it in the two-dimensional lattice [Fig.~\ref{fig:1}(a)--(c)].

Besides these hardware constraints, the BPT bound limits the parameters of codes with local stabilizers.
In fact, codes whose stabilizers are local in two dimensions obey $kd^2\le cn$, with a constant $c$ that grows with the interaction range~\cite{Bravyi_2010}.
At a fixed reach and rate, the distance thus cannot grow with the block size, which makes compact blocks the natural regime for bounded-disk codes.
Cluster-and-rung codes lift the locality assumption behind the bound via their few long-range rungs.
However, since all other terms are confined to a compact core, much tighter than the bounded disk, only the rungs can spread the stabilizers and raise the rate.
As a consequence, in our searches the cluster-and-rung codes saturate $d=w$ up to a rate of $1/3$, while the bounded-disk codes reach $3/7$.
We now present the best codes we found in both families.

\subsection{Bounded-disk codes}
\label{sec:atoms}
We list in Table~\ref{tab:atoms} the best bounded-disk codes found by our search, with the reach $r_{\max}$ obtained from the numerically optimized embedding discussed below.
Remarkably, the $w=16$ and $18$ codes, such as the $[[476,204,16]]$ and $[[532,228,18]]$ codes, reach a rate of $3/7$ while saturating $d=w$, thus providing at the same time the highest rate and the largest distance among our codes, with reaches of $19.4a$--$26.3a$, i.e., comparable to or above $R_{\mathrm{dsk}}=20a$.
Since bus gates span a fixed physical distance, these codes fit within the disk for a tighter lattice spacing, e.g., $a=1.9\,\mu$m, comparable to the spacing of $\approx 1.7\,\mu$m used in recent experiments~\cite{Evered_2026}, or alternatively when employing more mediator atoms per bus, at the price of a slightly lower gate fidelity.
More generally, these codes show that the distance keeps growing with the stabilizer weight, at the cost of a larger reach and block size, such that even larger codes can be constructed whenever the hardware allows for longer links.

At smaller weights, the codes fit comfortably within the disk.
For $w=10$, all codes require $r_{\max}=8.5a$--$13.5a$ ($21$--$34\,\mu$m for $a=2.5\,\mu$m), well below $R_{\mathrm{dsk}}$, and reach rates up to $1/3$ at $d=w$.
Below the bound, higher rates can be obtained at the price of a lower distance, e.g., $0.424$ and $0.444$ for the $[[170,72,8]]$ and $[[90,40,6]]$ codes, respectively.
For $w=12$, the codes saturating $d=w$ require $16.6a$ and $20.0a$, i.e., within or at the limit of the disk.

\begin{table}[t!]
\centering\renewcommand{\arraystretch}{1.3}
\begin{tabular*}{\columnwidth}{@{\extracolsep{\fill}} ccccc @{}}
\toprule\midrule
Code & rate & $w$ & girth ($t_4$) & $r_{\max}$ \\
\hline
$[[90,40,6]]$    & $0.444$ & $10$ & $4\ (63)$   & $8.5a$ ($21.4\,\mu$m) \\
$[[170,72,8]]$   & $0.424$ & $10$ & $6\ (0)$    & $11.7a$ ($29.3\,\mu$m) \\
$[[270,90,10]]$  & $0.333$ & $10$ & $6\ (0)$    & $13.5a$ ($33.6\,\mu$m) \\
$[[154,44,10]]$  & $0.286$ & $10$ & $6\ (0)$    & $11.2a$ ($28.0\,\mu$m) \\
$[[160,40,10]]$  & $0.250$ & $10$ & $6\ (0)$    & $12.0a$ ($30.1\,\mu$m) \\
\midrule
$[[368,138,12]]$ & $0.375$ & $12$ & $6\ (0)$    & $20.0a$ ($50.1\,\mu$m) \\
$[[306,102,12]]$ & $0.333$ & $12$ & $6\ (0)$    & $16.6a$ ($41.6\,\mu$m) \\
\midrule
$[[476,204,16]]$ & $0.429$ & $16$ & $4\ (493)$  & $19.4a$ ($48.5\,\mu$m) \\
\midrule
$[[532,228,18]]$ & $0.429$ & $18$ & $4\ (1539)$ & $21.9a$ ($54.8\,\mu$m) \\
$[[588,252,18]]$ & $0.429$ & $18$ & $4\ (924)$  & $26.3a$ ($65.6\,\mu$m) \\
\midrule\bottomrule
\end{tabular*}
\caption{Bounded-disk codes for static atom arrays. All distances are certified exactly. Columns: rate $k/n$, stabilizer weight $w$, girth of the Tanner graph with the number of four-cycles $t_4$ per stabilizer type, and reach $r_{\max}$ of the optimized planar layout (an upper bound), in units of $a$ and in micrometres for $a=2.5\,\mu$m. The disk constraint is $r_{\max}\le R_{\rm dsk}=20a$. All codes here use contiguous puncturing, and their symmetric versions are discussed in Methods.}
\label{tab:atoms}
\end{table}

The reach of a bounded-disk code depends not only on its polynomials, but also on the placement of its qubits in the plane.
A naive embedding of the torus turns terms with small exponents into short links, while links across the boundary wrap around the torus and span the entire linear size of the array.
The standard remedy is to fold each periodic direction onto two interleaved lanes, such that each label sits next to the one it wraps to, which makes links across the cut short while at most doubling the length of all others~\cite{Ma1993EmbeddingsAM,Poole_2025}.
Since a planar fold accommodates exactly two periodic directions, it naturally matches the two labels of BB codes [Fig.~\ref{fig:1}(a)].
However, folding is efficient only when most stabilizer links are short, as in the toric code or in weight-$6$ BB codes, while for codes with spread exponents and many long-range links, which include most of our bounded-disk codes, better layouts can be found.
To this purpose, we developed a numerical embedder, in which data qubits are first placed on one sublattice, starting from an arrangement that keeps qubits sharing stabilizers close together and refined via local search, and ancillas are then assigned to the other sublattice via an exact optimization that minimizes the longest link (see Methods). Since the embedder returns a valid layout but not necessarily the best one, its $r_{\max}$ is an upper bound on the optimal reach.

For all codes of Table~\ref{tab:atoms}, the optimized layout reduces $r_{\max}$ with respect to the fold by $6$--$32\%$ ($\sim 20\%$ on average). For example, for the $[[160,40,10]]$ code, the longest link decreases from $13.6a$ to $12.0a$ [Fig.~\ref{fig:1}(a),(b)]. For other codes, such as $[[306,102,12]]$ and $[[476,204,16]]$, the reduction is larger, about $20\%$, and brings the codes within the maximum reach $R_{\rm dsk}$. The price is an irregular qubit array [Fig.~\ref{fig:1}(b)]. For the $[[160,40,10]]$ code, for example, the $280$ atoms of the optimized layout are scattered over $\sim 420$ lattice sites, while the fold fills a $16\times 20$ grid with $40$ vacancies in a periodic pattern. Where the gain is small, as for this code, the denser and regular folded grid may thus be preferable to simplify the preparation of the qubit register in experiments.

Finally, Table~\ref{tab:atoms} also lists the girth of each code, i.e., the length of the shortest cycle in its Tanner graph.
Girth $4$ means that some pairs of stabilizers overlap on two qubits, which generally makes belief-propagation decoding harder.
Such double overlaps are hard to avoid when heavy stabilizers are packed on a small torus, and become more frequent with increasing weight, such that a random search at compact $n$ mostly returns codes of girth $4$.
We therefore imposed girth $6$, and relaxed this constraint only when no girth-$6$ code reaching $d=w$ was found, or to find more compact codes, in which case we kept the candidates with the fewest four-cycles $t_4$.
At $w=10$ and $12$, all our bounded-disk codes have girth $6$, except for the smallest $[[90,40,6]]$ code.

\subsection{Cluster-and-rung codes}
\label{sec:sc}
Table~\ref{tab:supercond} lists the best cluster-and-rung codes we found with our search. They reach the cap at rate $1/3$ for $d=10$, $12$ and $16$, with $b=4$ long rungs per stabilizer, a core within $4.5a$ and rungs of $15a$--$20a$, while codes slightly below the cap, such as $[[500,200,11]]$, reach rate $0.4$. As previously anticipated, the rung budget limits how far each stabilizer can spread, so that at equal distance these rates stay below those of the bounded-disk codes, $0.375$ at $d=12$ and $3/7$ at $d=16$.

For superconducting layouts we build the shape into the search itself as described above. Each polynomial has $w/2$ terms, and we require all but $b/2$ of them to be \emph{local}, i.e. their exponents $(c,d)$ must lie within a small disk around the origin of the periodic $(i,j)$ grid. The remaining $b/2$ terms are unconstrained long-range \emph{rungs}, and their extent can grow with the linear size of the code. Every stabilizer then consists of a compact core plus at most $b$ long links, as in the example of Fig.~\ref{fig:1}(c). The number $b$ of rungs per stabilizer sets a trade-off between code parameters and hardware cost. Each rung is a long coupler, so that more rungs mean more routing and more lower-fidelity couplers, but they also let each stabilizer reach distant parts of the lattice, which gives the search more freedom to avoid light logical operators, and hence to reach a higher code distance. With two rungs per stabilizer, the best $w=12$ code we found stays well below the cap, whereas with four rungs it reaches $d=12$. All our cluster-and-rung codes therefore use $b=4$, the smallest budget we found that is compatible with saturating the cap.

Following the convention used for the Gross code~\cite{Bravyi_2024}, we report reaches on the periodic grid, i.e. on the torus. The rungs are the only hardware-connectivity cost of our codes, reaching $15a$--$20a$, and are thus $15$--$20$ times longer than the nearest-neighbor couplers. This stretches current experimental proposals, which regard couplers up to ten times longer than nearest-neighbor ones as optimistic~\cite{Mathews_2026}. Couplers up to $6.5$\,mm long have been demonstrated with an average CZ fidelity of $99.2\%$, similar to that of local couplers~\cite{Wang_SC_2026}, and a coupler of $\sim1.1$\,cm with a two-qubit gate fidelity of $99.4\%$ between fluxonium qubits~\cite{Xiong_2026}, which covers our longest rungs for lattice spacings below about $0.5$ mm. We view longer low-loss couplers as the natural target for next-generation devices, as they let almost all couplers stay quasi-local, while a few rungs carry the long-range connectivity that high rate requires.

\begin{table}[t!]
\centering\renewcommand{\arraystretch}{1.3}
\begin{tabular*}{\columnwidth}{@{\extracolsep{\fill}} cccccc @{}}
\toprule\midrule
Code & rate & $w$ & girth ($t_4$) & $b$ & $r_{\max}^{\mathrm{core}}\,|\,r_{\max}^{\mathrm{rung}}$ \\
\hline
$[[276,92,10]]$  & $0.333$ & $10$ & $6\ (0)$    & $4$ & $4.5a\,|\,15.2a$ \\
$[[204,68,10]]$  & $0.333$ & $12$ & $4\ (204)$  & $4$ & $2.8a\,|\,16.1a$ \\
$[[252,84,12]]$  & $0.333$ & $12$ & $4\ (357)$  & $4$ & $2.8a\,|\,18.4a$ \\
$[[500,200,11]]$ & $0.400$ & $12$ & $4\ (575)$  & $4$ & $2.8a\,|\,19.7a$ \\
$[[408,136,16]]$ & $0.333$ & $16$ & $4\ (2516)$ & $4$ & $4.0a\,|\,17.1a$ \\
\midrule\bottomrule
\end{tabular*}
\caption{Cluster-and-rung codes for superconducting circuits. All distances are certified exactly. Columns: rate $k/n$, stabilizer weight $w$, girth with the number of four-cycles $t_4$ per stabilizer type, number $b$ of long-range links per stabilizer, and reach of the local core and of the longest rung, in units of $a$, measured on the periodic (toric) $(i,j)$ grid as for the Gross code~\cite{Bravyi_2024}. $[[204,68,10]]$ uses symmetric puncturing, the others are contiguous.}
\label{tab:supercond}
\end{table}

We now turn to the girth column of Table~\ref{tab:supercond}. We find that confining most terms to a compact core makes double overlaps between stabilizers hard to avoid, which explains why all our cluster-and-rung codes at $w\ge12$ have girth $4$. To mitigate this, we let the local stabilizer core grow with the stabilizer weight, from $2.8a$ at $w=12$ to $4.0a$ at $w=16$, to leave room for more local terms with fewer four-cycles, and girth $6$ is reached only with a wider core and fewer local terms, as in $[[276,92,10]]$ ($w=10$, core $4.5a$). Even though four-cycles typically degrade belief-propagation decoding, this penalty is modest as long as the number of four-cycles is comparable to the code size, $t_4\sim n$. For $[[228,76,12]]$, with girth $4$ and $t_4=266$, the logical error rate per logical qubit and round is about two to three times higher than for the girth-$6$ code $[[306,102,12]]$ at $p=0.15$--$0.2\%$, in a test with default schedules and a simpler final decoding stage than in Fig.~\ref{fig:1}, since its four-cycles do not make belief propagation fail more often but make the final stage less effective.

Finally, as anticipated above, Tables~\ref{tab:atoms} and~\ref{tab:supercond} differ in the shape imposed during the search, not in the platform on which a code can run. Embedded with the same optimizer as the bounded-disk codes, four of the five cluster-and-rung codes of Table~\ref{tab:supercond} also fit the atomic disk. $[[252,84,12]]$ needs $r_{\max}=13.0a$, $[[204,68,10]]$ and $[[276,92,10]]$ need $15.0a$, and $[[408,136,16]]$ needs $19.3a$, all within $R_{\mathrm{dsk}}=20a$, while $[[500,200,11]]$ needs $20.6a$. This is achieved by sacrificing the compact stabilizer core and spreading the local terms in order to shorten the longest rungs.

\subsection{Implementation with static qubits}
\label{sec:times}
We now show that static operation leads to remarkably short syndrome-extraction cycles. For the bounded-disk codes in static atom arrays, we find single cycle times down to $\sim4\,\mu$s per logical qubit, excluding the time needed to address consecutive gates, which is about three orders of magnitude faster than a recent shuttling-based surface-code experiment~\cite{Bluvstein_2025}, and four to seven times faster than theoretical estimates for ultra-high-rate codes in rearrangement-based architectures~\cite{yang2026designercodesgalacompact}. Interestingly, codes with higher rates are faster per logical qubit, despite their heavier stabilizers. For superconducting circuits, the cluster-and-rung codes would allow for cycle times of a few tens of nanoseconds per logical qubit.

We start from the bounded-disk codes, with the parameters of the static atom-bus architecture of Ref.~\cite{n1ll-yxtt}. A round of syndrome extraction measures every kept stabilizer once, which requires
\begin{equation}
N_{\rm CZ}=2Jm\,w
\label{eq:ncz}
\end{equation}
controlled-Z (CZ) gates. Since our stabilizers have irregular shapes and our layouts are compact, we conservatively assume a fully sequential schedule, in which gates are applied one at a time, and leave more efficient, code-tailored compilation to future work. The duration of a round then consists of three contributions, namely gates, readout and laser switching,
\begin{equation}
t_{\rm cyc}=\underbrace{N_{\rm CZ}\,T}_{\text{gates}}+\underbrace{t_{\rm meas}}_{\text{readout}}
+\underbrace{N_{\rm CZ}\,t_{\rm sw}}_{\text{switching}},
\label{eq:tcyc}
\end{equation}
which depend on different hardware parameters and which we therefore discuss separately.

\begin{figure}[t!]
    \centering
    \includegraphics[width=\linewidth]{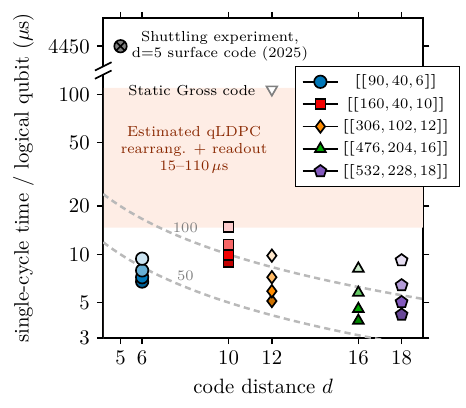}
    \caption{Cycle time per logical qubit, $t_{\rm cyc}/k$, for bounded-disk codes with static neutral atoms, including gates and readout with sequential bus gates, for $\Omega_{\max}/2\pi=4,6,8,10$\,MHz (light to dark). Dashed lines: constant memory time per logical qubit, $d\,t_{\rm cyc}/k$, in $\mu$s. Gray triangle: Gross code with static buses at $2$\,MHz, including switching and readout~\cite{n1ll-yxtt}. Red band: rearrangement-based estimates for $d=12$ codes, consisting of transport plus our readout time of $200\,\mu$s~\cite{yang2026designercodesgalacompact}. Crossed gray point: experimental shuttling-based $d=5$ surface code, with $4.45$\,ms per round~\cite{Bluvstein_2025}.}
    \label{fig:times}
\end{figure}

We assume that each link of length $r$ up to $42.5\,\mu$m, the longest one-mediator gate of Ref.~\cite{n1ll-yxtt}, is implemented with a single mediator atom.
Driven at the maximal Rabi frequency $\Omega_{\max}$, the gate lasts
\begin{equation}
T=\frac{c}{\Omega_{\max}},\qquad c\approx 8.2+1.5\left(\frac{\Omega_{\max}}{B}\right)^{2},
\label{eq:Tgate}
\end{equation}
where $B$ is the van der Waals coupling between each atom and the mediator.
Equation~\eqref{eq:Tgate} fits the time-optimal pulses of Ref.~\cite{n1ll-yxtt}, computed for $B/\Omega_{\max}$ between $0.1$ and $10$, and remains close to $c=8.2$ as long as $B$ exceeds $\Omega_{\max}$ by several times.
For a pure van der Waals coupling at fixed Rydberg states, $B\propto r^{-6}$, such that the correction grows as $r^{12}$.
Calibrating it on the $42.5\,\mu$m gate, for which $c=8.85$, yields
\begin{equation}
c(r)\approx 8.2+0.65\left(\frac{r}{42.5\,\mu{\rm m}}\right)^{12},
\label{eq:cr}
\end{equation}
where the first term is the time-optimal value for strong coupling and the second a range-dependent correction.
Up to $r\approx 35\,\mu$m this correction remains below $1\%$, such that the gate time is practically independent of the link length, and grows steeply only close to $42.5\,\mu$m.
Keeping Eq.~\eqref{eq:cr} fixed for all $\Omega_{\max}$ amounts to keeping $B/\Omega_{\max}$ unchanged at each link length, e.g., via the choice of Rydberg states.
A major concern for these gates is their sensitivity to fluctuations of $B$ caused by atomic motion, which Ref.~\cite{n1ll-yxtt} suppresses by choosing Rydberg states and distances at which $B$ is locally independent of the separation or, where this is not possible, by optimizing pulses that are robust to small variations of $B$, at the cost of slightly longer gates (e.g., $c=12$ instead of $9.8$ for La-cross codes).
Our estimates neglect this overhead, and thus represent lower bounds on the gate time.
Links longer than $42.5\,\mu$m require a second mediator, at the cost of a lower fidelity, for which we take the two-mediator value $c=10.3$~\cite{n1ll-yxtt}.
Among the codes of Fig.~\ref{fig:times}, such links occur only in the $w=16$ and $18$ codes, for $10\%$ of the gates of the $[[476,204,16]]$ code and $21\%$ of those of the $[[532,228,18]]$ code.
We evaluate $c$ for every link of each optimized layout and average it over the $N_{\rm CZ}$ gates of a round, $T=\bar c/\Omega_{\max}$, obtaining $\bar c=8.20$ for the $[[90,40,6]]$ and $[[160,40,10]]$ codes, $8.23$ for $[[306,102,12]]$, $8.44$ for $[[476,204,16]]$ and $8.70$ for $[[532,228,18]]$.
For readout, we assume $X$- and $Z$-type ancillas are measured separately in $100\,\mu$s each, such that $t_{\rm meas}=200\,\mu$s.
Finally, we normalize all times by the number of logical qubits $k$, since small codes would otherwise appear faster only because they protect fewer qubits, and a memory experiment of $d$ rounds takes $t_{\rm mem}=d\,t_{\rm cyc}$.

Figure~\ref{fig:times} shows the resulting cycle times, including gates and readout, for five representative codes from $[[90,40,6]]$ to $[[532,228,18]]$.
For $\Omega_{\max}/2\pi$ from $4$ to $10$\,MHz, a round takes $9.4$--$6.8\,\mu$s per logical qubit for the $[[90,40,6]]$ code, $14.8$--$8.9\,\mu$s for $[[160,40,10]]$, $9.8$--$5.1\,\mu$s for $[[306,102,12]]$, $8.1$--$3.9\,\mu$s for $[[476,204,16]]$ and $9.2$--$4.2\,\mu$s for $[[532,228,18]]$, while a memory experiment of $d$ rounds takes $41$--$165\,\mu$s per logical qubit.
Remarkably, higher rates yield shorter times per logical qubit, even though the corresponding codes have heavier stabilizers and thus require more gates.
At $10$\,MHz, the $w=16$ and $18$ codes are in fact the fastest of all, with $3.9$ and $4.2\,\mu$s per logical qubit, and a full round of the $[[532,228,18]]$ code, protecting $228$ logical qubits at distance $18$, takes less than $1$\,ms.
Within the same model, the Gross code requires $40.2$--$26.1\,\mu$s per logical qubit and round, i.e., between $2.7$ and $7$ times more than our codes, such that in the static setting a higher stabilizer weight comes at almost no cost per logical qubit.
These times compare favorably with rearrangement-based architectures, where the transport time grows with the code size and introduces motional heating.
In fact, recent theoretical estimates for ultra-high-rate codes give $\sim15$--$110\,\mu$s per logical qubit and round, including our readout time and assuming extensive parallel transport with multiple pairs of acousto-optic deflectors~\cite{yang2026designercodesgalacompact}, while a recent shuttling-based experiment with a $d=5$ surface code encoding a single logical qubit requires $4.45$ ms per round~\cite{Bluvstein_2025}. By removing transport altogether, our codes are thus four to seven times faster per logical qubit than the former, and two to three orders of magnitude faster than the latter.

Besides gates and readout, a static architecture must redirect, i.e., \emph{switch}, its laser drive from one atom pair to the next between consecutive gates, which gives the last term of Eq.~\eqref{eq:tcyc}. In contrast to the gate time, the switching time $t_{\rm sw}$ does not depend on $\Omega_{\max}$, and its value depends on the addressing scheme, e.g., steering of the Rydberg beams or shelving of the atoms that should not take part in a gate. Since this contribution is architecture-dependent, we do not include it in Fig.~\ref{fig:times}, and discuss it separately here. As an example, we take $t_{\rm sw}=1\,\mu$s per gate layer, as assumed for the Gross code in Ref.~\cite{n1ll-yxtt}. With a fully sequential schedule, switching then adds $N_{\rm CZ}t_{\rm sw}/k$ per logical qubit and round, namely $13.5\,\mu$s for $[[90,40,6]]$, $30\,\mu$s for $[[160,40,10]]$, $24\,\mu$s for $[[306,102,12]]$ and $[[532,228,18]]$, and $21\,\mu$s for $[[476,204,16]]$, compared to $72\,\mu$s for the Gross code. The ratio of switching to gate time, $t_{\rm sw}\Omega_{\max}/\bar c$, is nearly the same for all codes, and exceeds one above $\Omega_{\max}/2\pi\approx 1.3$\,MHz, such that switching dominates the cycle time over the entire range of Fig.~\ref{fig:times}, reaching almost eight times the gate time at $10$\,MHz. Including serial addressing at $1\,\mu$s per gate, our codes require $\sim 20$--$45\,\mu$s per logical qubit and round, which is still about two orders of magnitude faster than the shuttling-based experiment of Ref.~\cite{Bluvstein_2025}. Addressing at $1\,\mu$s per gate thus brings our cycle times to the level of rearrangement-based estimates, but it is a more accessible target than transport, since doubling the number of AOD pairs shortens the estimated cycles of Refs.~\cite{yang2026designercodesgalacompact,bhardwaj2026highrateqldpcprocessors} by less than a factor of two, whereas the addressing overhead of a static array shrinks with faster switching and with the number of bus gates applied in parallel.

This analysis identifies addressing as the main bottleneck of static architectures, analogous to atom transport in rearrangement-based ones, such that parallel scheduling of bus gates and faster addressing schemes should be developed alongside faster gates. For example, steered Rydberg beams are currently switched within $2\,\mu$s~\cite{Radnaev_2025}, such that faster deflectors would directly shorten $t_{\rm sw}$. Alternatively, the Rydberg drive can remain global, while the atoms that should not take part in a gate are detuned via local light shifts~\cite{Labuhn_2014,Burgers_2022} or shelved in states that do not couple to the drive. Combined with a more parallel schedule of the bus gates, such schemes could bring the switching time below the gate time.

For superconducting qubits, we only provide an order-of-magnitude estimate, since gate and readout times strongly depend on the chosen architecture. Fixed couplers allow disjoint gates to run simultaneously, such that the duration of a round is set by the number of gate layers rather than by $n$. In our schedules, a round consists of $2w$ gate layers applied one after another, of which $2b$ involve rungs. With local tunable-coupler gates of $\sim 50$\,ns, resonator-mediated long-range gates of a few hundred ns, and dispersive readout of $\sim 0.5\,\mu$s~\cite{google2023,google2024}, a round takes $\sim 3$--$6\,\mu$s, nearly independent of the code size.
Per logical qubit, this corresponds to only $\sim 30$--$40$\,ns per round for the $[[408,136,16]]$ and $[[276,92,10]]$ codes, i.e., more than an order of magnitude below a surface-code memory with the same hardware, which requires $\sim 1\,\mu$s per round for a single logical qubit~\cite{google2024}.
Schedules that apply $X$- and $Z$-type gates in the same layers, as in Ref.~\cite{Bravyi_2024}, could shorten these times further.

\subsection{Circuit-level performance}
\label{sec:decoding}
We finally show that our codes offer excellent logical performance under circuit-level noise.
At a physical error rate $p=10^{-3}$, the bounded-disk codes with $d\ge 10$ reach logical error rates between $\sim 2\times 10^{-11}$ and $10^{-10}$ per logical qubit and round, while using only $3.7$ to $7$ physical qubits per logical qubit, ancillas included.
For comparison, a rotated surface code requires $2d^2-1$ physical qubits per logical qubit, i.e., $199$ at $d=10$ and $287$ at $d=12$, which is between $\sim 30$ and $60$ times more.

We simulate memory experiments of $d$ rounds for six bounded-disk codes, from $[[90,40,6]]$ ($w=10$) to $[[476,204,16]]$ ($w=16$), and for the cluster-and-rung code $[[204,68,10]]$ ($w=12$). Every two-qubit gate is followed by two-qubit depolarizing noise of strength $p$, and every reset and measurement is flipped with probability $2p/3$, which is equivalent to single-qubit depolarizing noise of strength $p$, while single-qubit gate and idle errors are neglected, as in Ref.~\cite{bhardwaj2026highrateqldpcprocessors}.
We run memory experiments in both the $Z$ and the $X$ basis, and add up their failures and shots.
Syndromes are decoded with a telescoping decoder, i.e., a sequence of increasingly expensive decoding stages in which a shot moves on to the next stage only if the cheaper stages find no valid correction, which generalizes the decoder of Ref.~\cite{bhardwaj2026highrateqldpcprocessors} to heavy stabilizers and runs on CPUs only (see Methods).
We report the logical error rate per logical qubit and round,
\begin{equation}
P_L=1-\left(1-P_{\rm round}\right)^{1/k},\qquad P_{\rm round}=1-\left(1-P_{\rm shot}\right)^{1/d},
\label{eq:pl}
\end{equation}
where $P_{\rm shot}$ is the fraction of failed $d$-round experiments, such that codes with different $k$ and $d$ can be compared directly.

Each code is measured with a syndrome-extraction schedule obtained from a numerical search, which ranks schedules first by their circuit distance $d_{\rm circ}$, i.e., the minimum number of faults that cause an undetected logical error, and then by the number of minimum-weight failures. We aim for schedules that preserve the code distance, $d_{\rm circ}=d$, and accept $d_{\rm circ}=d-1$ where no such schedule was found. In fact, since all simulated codes have even distance, the minimum number of faults causing a logical error is $\lceil d/2\rceil$ in both cases, such that the leading-order scaling $P_L\propto p^{\lceil d/2\rceil}$ is unchanged, and only the prefactor, set by the number of minimum-weight failures, increases. The selected schedules preserve the distance for the $[[160,40,10]]$ and $[[270,90,10]]$ codes, and lose one unit, in one or both bases, for all other codes. The only exception is the $[[476,204,16]]$ code, for which a schedule with a low detector firing rate loses three units of distance, but yields the lowest $P_L$ in the simulated range of $p$. We find that, at this weight, belief propagation is particularly sensitive to the schedule, such that its convergence, rather than the circuit distance, limits decoding (see Methods). Since the low-firing schedule reduces $P_L$ by more than an order of magnitude at the lowest simulated $p$, we show it in Fig.~\ref{fig:1}(d) instead of the default schedule, whose circuit distance is two units larger.

Figure~\ref{fig:1}(d) shows $P_L$ as a function of $p$. We fit each curve with $P_L=p^{a}\exp(c_0+c_1p)$, following Ref.~\cite{Bravyi_2024}, where $a=\lceil d_{\rm circ}/2\rceil$ is the leading-order exponent, and extrapolate the fits down to $p=10^{-4}$ as a guide to the eye. At $p=10^{-4}$, the extrapolated fit of the $[[476,204,16]]$ code yields $P_L\sim10^{-20}$ per logical qubit and per round.
Since the noise accumulated in each stabilizer measurement grows with its weight, codes of different $w$ do not form a family with a common threshold. Codes of equal weight, instead, do form a family, and the $w=10$ curves cross at $p\approx 0.7$--$0.8\%$, while the two $w=12$ codes cross at $p\approx0.5\%$ in the logical error rate per round, before normalizing by $k$ (not shown in the figure).

Finally, codes of higher weight reach larger distances, but measure each stabilizer with more gates, such that they outperform lower-weight codes only at sufficiently low $p$.
For example, each stabilizer of the $[[476,204,16]]$ code is measured with $16$ instead of $10$ gates, and its $P_L$ falls below that of the $[[270,90,10]]$ code for $p\lesssim 10^{-3}$, below which the advantage of a larger distance grows rapidly.

\subsection{Heralded erasures}
\label{sec:erasure}
We finally show that our codes benefit significantly from erasure conversion.
We find that, when $98\%$ of the two-qubit gate errors are converted into heralded erasures, i.e., errors at known locations, the tolerable gate error rate at equal logical error rate increases by a factor of $3.5$--$4$, and the threshold of the $w=10$ codes rises from $0.7\%$ to $1.9\%$.

We consider erasures for two reasons.
First, our codes are not tied to static arrays, since platforms that move atoms are not limited in reach and can implement them as well, and some of these platforms aim at erasure-dominated noise, e.g., by converting gate errors into erasures in metastable $^{171}$Yb qubits~\cite{Wu_2022,Ma_2023,Pecorari_2025erasures}. Superconducting circuits, for which we designed the cluster-and-rung codes, can also be made erasure dominated with dual-rail qubits, in which energy relaxation becomes a detectable erasure~\cite{Kubica_2023,Teoh_2023,Levine_2024,Chou_2024}.
Second, all neutral atom platforms, static and reconfigurable, suffer from atom loss, and a static architecture, in which atoms do not move during the computation, cannot replace lost atoms on the fly.
Losses can, however, be heralded by loss detection~\cite{Perrin_2025,Baranes_2026}, e.g., with small circuits that entangle each data qubit with an auxiliary atom~\cite{Perrin_2025}, and a decoder that exploits the correlations of the resulting delayed erasures allows them to act effectively as erasures~\cite{Perrin_2026}.
A simple erasure model therefore indicates the performance of our codes in both settings, while we leave the design of a loss model specific to our static architecture to future work.

In our circuit-level simulations, each two-qubit gate fails with probability $p$, and a fraction $R$ of these failures is converted into erasures, as in Ref.~\cite{Wu_2022}. An erased gate applies a uniformly random two-qubit Pauli error and is flagged to the decoder, while the remaining failures, occurring with probability $(1-R)p$, are unheralded depolarizing errors. In contrast to Ref.~\cite{Wu_2022}, resets and measurements also carry Pauli errors with probability $2p/3$, which are never converted into erasures, while single-qubit gates and idle locations are noiseless. Figure~\ref{fig:1}(e) shows the results for the $[[160,40,10]]$, $[[170,72,8]]$, $[[270,90,10]]$ and $[[476,204,16]]$ codes, for $R=0.98$, as predicted for metastable $^{171}$Yb qubits~\cite{Wu_2022}, and for $R=0.6$, closer to the fraction of two-qubit gate errors converted into erasures in current experiments~\cite{Ma_2023}. To reach the same $P_L$, between $10^{-9}$ and $10^{-7}$, the physical error rate can be $3.5$--$4$ times higher with erasure conversion at $R=0.98$, and $\sim 1.8$ times higher at $R=0.6$. Extrapolating to $p=10^{-3}$, the $[[476,204,16]]$ code reaches $P_L\sim10^{-17}$ for $R=0.98$.

We note that this factor hardly depends on $P_L$, such that erasures shift the curves to larger $p$ without making them steeper. In Ref.~\cite{Wu_2022}, where the only Pauli errors are the unconverted gate failures, the fitted exponent instead approaches the pure-erasure value $d$ for large $R$. In our circuits, the Pauli errors of resets and measurements keep the leading order at $p^{\lceil d_{\rm circ}/2\rceil}$, such that erasure conversion lowers only its prefactor. The threshold of the $w=10$ codes, obtained from the crossing of the $[[170,72,8]]$ and $[[160,40,10]]$ codes, increases from $0.7\%$ under Pauli noise to $1.9\%$ for $R=0.98$ and $1.1\%$ for $R=0.6$.
Similarly, the crossing of the $[[476,204,16]]$ and $[[270,90,10]]$ codes moves from $p\approx0.1\%$ under Pauli noise to $\sim0.5\%$ for $R=0.98$, such that the advantage of the larger distance sets in at experimentally more accessible error rates.

\section{Discussion}
\label{sec:discussion}
In this work, we have developed ultra-high-rate qLDPC codes that do not require qubit rearrangement, by puncturing bivariate bicycle codes with heavy stabilizers and embedding them in static bounded-disk and cluster-and-rung layouts. The key insight is that, in a punctured code, the distance is set by the stabilizer weight rather than by the block size, such that the bound $d\le w$, long regarded as the main reason to avoid puncturing, becomes a design target, which we saturate at rates up to $3/7$ with exactly certified distances up to $18$ in blocks of a few hundred data qubits.

We have examined the performance of these codes via circuit-level simulations of memory experiments, finding a logical error rate of $\sim2\times10^{-11}$ per logical qubit and round at $p=10^{-3}$ for the $[[476,204,16]]$ code, with only $3.7$ data and ancilla qubits per logical qubit against $511$ for a rotated surface code of equal distance, although a complete resource comparison should also fix the target logical error rate. Since each heavy stabilizer is measured with more gates, codes of higher weight outperform lower-weight ones only below a crossover error rate, which we expect to increase with schedules and decoders tailored to heavy stabilizers~\cite{bhardwaj2026highrateqldpcprocessors}. Structured noise can further improve these results, since converting $98\%$ of the two-qubit gate errors into heralded erasures~\cite{Wu_2022,Pecorari_2025erasures} already increases the tolerable error rate at equal $P_L$ by a factor of up to $\sim4$, and loss detection~\cite{Perrin_2025,Baranes_2026,Perrin_2026} allows atom loss to be treated in the same way, while a loss model specific to static architectures, including atom replacement, and the inclusion of idle errors remain for future work.

Static operation also makes these memories fast, since at a Rabi frequency of $10$\,MHz a syndrome-extraction round of the $[[532,228,18]]$ code takes less than $1$\,ms, i.e., $\sim4\,\mu$s per logical qubit including readout but without switching, which per logical qubit is about three orders of magnitude shorter than in current shuttling-based experiments~\cite{Bluvstein_2025}, and several times shorter than theoretical estimates for rearrangement-based architectures~\cite{yang2026designercodesgalacompact}. Our timing analysis also shows that, once atom transport is removed, the addressing of consecutive gates becomes the main bottleneck of static architectures, as it can dominate the cycle time of a fully sequential schedule above Rabi frequencies of $\sim1.3$\,MHz. Faster beam steering, global drives with local light shifts and more parallel schedules of the bus gates all offer routes to bring this overhead below the gate time, which makes addressing a natural target for the next generation of static devices. On the hardware side, tighter lattice spacings~\cite{Evered_2026} or two-mediator buses~\cite{n1ll-yxtt} would bring the largest bounded-disk codes within the reach of bus-mediated gates, while for superconducting circuits the cluster-and-rung layouts identify low-loss couplers spanning $15$--$20$ lattice spacings as a concrete hardware target~\cite{Mathews_2026}.

Beyond quantum memories, the puncturing pattern provides a degree of freedom for jointly designing error protection, connectivity and logical functionality. The translations preserving the kept rows provide $m$ automorphisms for contiguous and $pm$ for symmetric puncturing, each implementing a logical operation via a permutation of the physical qubits~\cite{koh2026achievinglimitsautomorphismgates,difini2026fastcomputationalprimitiveslacross}, so that the pattern may be chosen with a target computation in mind. Establishing a fault-tolerant logical gate set, for instance by combining these automorphisms with fold-transversal gates, for which the $ZX$ duality of our codes is a prerequisite, and with lattice surgery, is an important next step. Cluster-and-rung layouts also offer a route to hybrid architectures, in which the quasi-local core operates statically while only the few rungs, or the logical operations, rely on atom transport~\cite{Rines_2026} or cavity links~\cite{Jandura_2024,Grinkemeyer2025,desantis2026realizationcavitycoupledrydbergarray}. Finally, our searches leave room for codes at even higher rates, since a more extensive exploration of the $w=18$ regime, which we have only sparsely sampled, may reveal compact codes that saturate $d=w$ at rate $1/2$, as the $[[476,204,16]]$ code does at $3/7$ and the $[[672,336,12]]$ code of Ref.~\cite{yang2026designercodesgalacompact} does at $w=12$.

\section{Acknowledgments}
L.P. was supported by the University of Strasbourg ITT program QMAT and the Interreg programme UpQuantVal. G.P was supported by the French National Research Agency under the Investments of the Future Program projects ANR-21-ESRE-0032 (aQCess), ANR-22-CE47-0013-02 (CLIMAQS), and ANR-22-CMAS-0001 France 2030 (QuanTEdu-France), the EU project Q-PLANET SGA1 (Quantum Pilot Line for production of Advanced chips for Neutral atom European Technologies) funded under Horizon Europe and the Chips Joint Undertaking with Grant Agreement ID 101291743. Computing time was provided by the High-Performance Computing Center of the University of Strasbourg. Part of the computing resources were funded by the Equipex Equip@Meso project (Programme Investissements d’Avenir) and the CPER Alsacalcul/Big Data. We acknowledge the use of Claude Opus 4.8 and 5.5 for assistance with the coding in this project and the revision of the manuscript. All technical claims and final results were independently verified and are the responsibility of the authors.

\bibliography{bibliography}

\begin{thebibliography}{57}%
\makeatletter
\providecommand \@ifxundefined [1]{%
 \@ifx{#1\undefined}
}%
\providecommand \@ifnum [1]{%
 \ifnum #1\expandafter \@firstoftwo
 \else \expandafter \@secondoftwo
 \fi
}%
\providecommand \@ifx [1]{%
 \ifx #1\expandafter \@firstoftwo
 \else \expandafter \@secondoftwo
 \fi
}%
\providecommand \natexlab [1]{#1}%
\providecommand \enquote  [1]{``#1''}%
\providecommand \bibnamefont  [1]{#1}%
\providecommand \bibfnamefont [1]{#1}%
\providecommand \citenamefont [1]{#1}%
\providecommand \href@noop [0]{\@secondoftwo}%
\providecommand \href [0]{\begingroup \@sanitize@url \@href}%
\providecommand \@href[1]{\@@startlink{#1}\@@href}%
\providecommand \@@href[1]{\endgroup#1\@@endlink}%
\providecommand \@sanitize@url [0]{\catcode `\\12\catcode `\$12\catcode
  `\&12\catcode `\#12\catcode `\^12\catcode `\_12\catcode `\%12\relax}%
\providecommand \@@startlink[1]{}%
\providecommand \@@endlink[0]{}%
\providecommand \url  [0]{\begingroup\@sanitize@url \@url }%
\providecommand \@url [1]{\endgroup\@href {#1}{\urlprefix }}%
\providecommand \urlprefix  [0]{URL }%
\providecommand \Eprint [0]{\href }%
\providecommand \doibase [0]{https://doi.org/}%
\providecommand \selectlanguage [0]{\@gobble}%
\providecommand \bibinfo  [0]{\@secondoftwo}%
\providecommand \bibfield  [0]{\@secondoftwo}%
\providecommand \translation [1]{[#1]}%
\providecommand \BibitemOpen [0]{}%
\providecommand \bibitemStop [0]{}%
\providecommand \bibitemNoStop [0]{.\EOS\space}%
\providecommand \EOS [0]{\spacefactor3000\relax}%
\providecommand \BibitemShut  [1]{\csname bibitem#1\endcsname}%
\let\auto@bib@innerbib\@empty
\bibitem [{\citenamefont {Breuckmann}\ and\ \citenamefont
  {Eberhardt}(2021)}]{Breuckmann_2021}%
  \BibitemOpen
  \bibfield  {author} {\bibinfo {author} {\bibfnamefont {N.~P.}\ \bibnamefont
  {Breuckmann}}\ and\ \bibinfo {author} {\bibfnamefont {J.~N.}\ \bibnamefont
  {Eberhardt}},\ }\bibfield  {title} {\bibinfo {title} {Quantum low-density
  parity-check codes},\ }\bibfield  {journal} {\bibinfo  {journal} {PRX
  Quantum}\ }\textbf {\bibinfo {volume} {2}},\ \href
  {https://doi.org/10.1103/prxquantum.2.040101} {10.1103/prxquantum.2.040101}
  (\bibinfo {year} {2021})\BibitemShut {NoStop}%
\bibitem [{\citenamefont {Panteleev}\ and\ \citenamefont
  {Kalachev}(2022)}]{panteleev2022asymptoticallygoodquantumlocally}%
  \BibitemOpen
  \bibfield  {author} {\bibinfo {author} {\bibfnamefont {P.}~\bibnamefont
  {Panteleev}}\ and\ \bibinfo {author} {\bibfnamefont {G.}~\bibnamefont
  {Kalachev}},\ }\href {https://arxiv.org/abs/2111.03654} {\bibinfo {title}
  {Asymptotically good quantum and locally testable classical ldpc codes}}
  (\bibinfo {year} {2022}),\ \Eprint {https://arxiv.org/abs/2111.03654}
  {arXiv:2111.03654 [cs.IT]} \BibitemShut {NoStop}%
\bibitem [{\citenamefont {Kasai}(2026)}]{Kasai_2026}%
  \BibitemOpen
  \bibfield  {author} {\bibinfo {author} {\bibfnamefont {K.}~\bibnamefont
  {Kasai}},\ }\bibfield  {title} {\bibinfo {title} {Breaking the orthogonality
  barrier in quantum ldpc codes},\ }\href
  {https://doi.org/10.22331/q-2026-09-09-2205} {\bibfield  {journal} {\bibinfo
  {journal} {Quantum}\ }\textbf {\bibinfo {volume} {10}},\ \bibinfo {pages}
  {2205} (\bibinfo {year} {2026})}\BibitemShut {NoStop}%
\bibitem [{\citenamefont {Yang}\ \emph {et~al.}(2026)\citenamefont {Yang},
  \citenamefont {Duckering},\ and\ \citenamefont
  {Dua}}]{yang2026designercodesgalacompact}%
  \BibitemOpen
  \bibfield  {author} {\bibinfo {author} {\bibfnamefont {W.}~\bibnamefont
  {Yang}}, \bibinfo {author} {\bibfnamefont {C.}~\bibnamefont {Duckering}},\
  and\ \bibinfo {author} {\bibfnamefont {A.}~\bibnamefont {Dua}},\ }\href
  {https://arxiv.org/abs/2608.07431} {\bibinfo {title} {Designer codes from
  gala: Compact, self-dual, and rate-1/2 qec on reconfigurable atom arrays}}
  (\bibinfo {year} {2026}),\ \Eprint {https://arxiv.org/abs/2608.07431}
  {arXiv:2608.07431 [quant-ph]} \BibitemShut {NoStop}%
\bibitem [{\citenamefont {Lee}\ \emph {et~al.}(2026)\citenamefont {Lee},
  \citenamefont {Okada}, \citenamefont {Maskara}, \citenamefont {Kasai},\ and\
  \citenamefont {Zhou}}]{lee2026designprinciplesultrahighratequantum}%
  \BibitemOpen
  \bibfield  {author} {\bibinfo {author} {\bibfnamefont {J.~Y.}\ \bibnamefont
  {Lee}}, \bibinfo {author} {\bibfnamefont {K.}~\bibnamefont {Okada}}, \bibinfo
  {author} {\bibfnamefont {N.}~\bibnamefont {Maskara}}, \bibinfo {author}
  {\bibfnamefont {K.}~\bibnamefont {Kasai}},\ and\ \bibinfo {author}
  {\bibfnamefont {H.}~\bibnamefont {Zhou}},\ }\href
  {https://arxiv.org/abs/2609.30069} {\bibinfo {title} {Design principles for
  ultra-high-rate quantum codes}} (\bibinfo {year} {2026}),\ \Eprint
  {https://arxiv.org/abs/2609.30069} {arXiv:2609.30069 [quant-ph]} \BibitemShut
  {NoStop}%
\bibitem [{\citenamefont {Bhardwaj}\ \emph {et~al.}(2026)\citenamefont
  {Bhardwaj}, \citenamefont {Ma}, \citenamefont {Meister}, \citenamefont
  {King}, \citenamefont {Bluvstein}, \citenamefont {Preskill}, \citenamefont
  {Cain}, \citenamefont {Xu},\ and\ \citenamefont
  {Huang}}]{bhardwaj2026highrateqldpcprocessors}%
  \BibitemOpen
  \bibfield  {author} {\bibinfo {author} {\bibfnamefont {A.}~\bibnamefont
  {Bhardwaj}}, \bibinfo {author} {\bibfnamefont {M.}~\bibnamefont {Ma}},
  \bibinfo {author} {\bibfnamefont {N.}~\bibnamefont {Meister}}, \bibinfo
  {author} {\bibfnamefont {R.}~\bibnamefont {King}}, \bibinfo {author}
  {\bibfnamefont {D.}~\bibnamefont {Bluvstein}}, \bibinfo {author}
  {\bibfnamefont {J.}~\bibnamefont {Preskill}}, \bibinfo {author}
  {\bibfnamefont {M.}~\bibnamefont {Cain}}, \bibinfo {author} {\bibfnamefont
  {Q.}~\bibnamefont {Xu}},\ and\ \bibinfo {author} {\bibfnamefont {H.-Y.}\
  \bibnamefont {Huang}},\ }\href {https://arxiv.org/abs/2607.28795} {\bibinfo
  {title} {High-rate qldpc processors}} (\bibinfo {year} {2026}),\ \Eprint
  {https://arxiv.org/abs/2607.28795} {arXiv:2607.28795 [quant-ph]} \BibitemShut
  {NoStop}%
\bibitem [{\citenamefont {Lu}\ \emph {et~al.}(2026)\citenamefont {Lu},
  \citenamefont {Li},\ and\ \citenamefont
  {Deng}}]{lu2026quantumerrorcorrectionultralow}%
  \BibitemOpen
  \bibfield  {author} {\bibinfo {author} {\bibfnamefont {Z.}~\bibnamefont
  {Lu}}, \bibinfo {author} {\bibfnamefont {W.}~\bibnamefont {Li}},\ and\
  \bibinfo {author} {\bibfnamefont {D.-L.}\ \bibnamefont {Deng}},\ }\href
  {https://arxiv.org/abs/2608.02773} {\bibinfo {title} {Quantum error
  correction at ultra-low overhead}} (\bibinfo {year} {2026}),\ \Eprint
  {https://arxiv.org/abs/2608.02773} {arXiv:2608.02773 [quant-ph]} \BibitemShut
  {NoStop}%
\bibitem [{\citenamefont {Bravyi}\ \emph {et~al.}(2010)\citenamefont {Bravyi},
  \citenamefont {Poulin},\ and\ \citenamefont {Terhal}}]{Bravyi_2010}%
  \BibitemOpen
  \bibfield  {author} {\bibinfo {author} {\bibfnamefont {S.}~\bibnamefont
  {Bravyi}}, \bibinfo {author} {\bibfnamefont {D.}~\bibnamefont {Poulin}},\
  and\ \bibinfo {author} {\bibfnamefont {B.}~\bibnamefont {Terhal}},\
  }\bibfield  {title} {\bibinfo {title} {Tradeoffs for reliable quantum
  information storage in 2d systems},\ }\bibfield  {journal} {\bibinfo
  {journal} {Physical Review Letters}\ }\textbf {\bibinfo {volume} {104}},\
  \href {https://doi.org/10.1103/physrevlett.104.050503}
  {10.1103/physrevlett.104.050503} (\bibinfo {year} {2010})\BibitemShut
  {NoStop}%
\bibitem [{\citenamefont {Zhao}\ \emph {et~al.}(2026)\citenamefont {Zhao},
  \citenamefont {Duckering}, \citenamefont {Gu}, \citenamefont {Maskara},\ and\
  \citenamefont {Zhou}}]{Zhao_2026}%
  \BibitemOpen
  \bibfield  {author} {\bibinfo {author} {\bibfnamefont {C.}~\bibnamefont
  {Zhao}}, \bibinfo {author} {\bibfnamefont {C.}~\bibnamefont {Duckering}},
  \bibinfo {author} {\bibfnamefont {A.}~\bibnamefont {Gu}}, \bibinfo {author}
  {\bibfnamefont {N.}~\bibnamefont {Maskara}},\ and\ \bibinfo {author}
  {\bibfnamefont {H.}~\bibnamefont {Zhou}},\ }\href
  {https://arxiv.org/abs/2604.16209} {\bibinfo {title} {Towards ultra-high-rate
  quantum error correction with reconfigurable atom arrays}} (\bibinfo {year}
  {2026}),\ \Eprint {https://arxiv.org/abs/2604.16209} {arXiv:2604.16209
  [quant-ph]} \BibitemShut {NoStop}%
\bibitem [{\citenamefont
  {Siegel}(2026)}]{siegel2026nestultrahighrateqldpccodes}%
  \BibitemOpen
  \bibfield  {author} {\bibinfo {author} {\bibfnamefont {A.}~\bibnamefont
  {Siegel}},\ }\href {https://arxiv.org/abs/2610.28538} {\bibinfo {title}
  {Nest: ultra-high-rate qldpc codes with sub-$50\mu$s stabiliser cycles via
  spin shuttling}} (\bibinfo {year} {2026}),\ \Eprint
  {https://arxiv.org/abs/2610.28538} {arXiv:2610.28538 [quant-ph]} \BibitemShut
  {NoStop}%
\bibitem [{\citenamefont {Manetsch}\ \emph {et~al.}(2025)\citenamefont
  {Manetsch}, \citenamefont {Nomura}, \citenamefont {Bataille}, \citenamefont
  {Lv}, \citenamefont {Leung},\ and\ \citenamefont {Endres}}]{Manetsch_2025}%
  \BibitemOpen
  \bibfield  {author} {\bibinfo {author} {\bibfnamefont {H.~J.}\ \bibnamefont
  {Manetsch}}, \bibinfo {author} {\bibfnamefont {G.}~\bibnamefont {Nomura}},
  \bibinfo {author} {\bibfnamefont {E.}~\bibnamefont {Bataille}}, \bibinfo
  {author} {\bibfnamefont {X.}~\bibnamefont {Lv}}, \bibinfo {author}
  {\bibfnamefont {K.~H.}\ \bibnamefont {Leung}},\ and\ \bibinfo {author}
  {\bibfnamefont {M.}~\bibnamefont {Endres}},\ }\bibfield  {title} {\bibinfo
  {title} {A tweezer array with 6,100 highly coherent atomic qubits},\ }\href
  {https://doi.org/10.1038/s41586-025-09641-4} {\bibfield  {journal} {\bibinfo
  {journal} {Nature}\ }\textbf {\bibinfo {volume} {647}},\ \bibinfo {pages}
  {60–67} (\bibinfo {year} {2025})}\BibitemShut {NoStop}%
\bibitem [{\citenamefont {Wang}\ \emph
  {et~al.}(2026{\natexlab{a}})\citenamefont {Wang}, \citenamefont {Zhang},
  \citenamefont {Zhang}, \citenamefont {Liao}, \citenamefont {Wang},
  \citenamefont {Tian}, \citenamefont {Ji}, \citenamefont {Wu}, \citenamefont
  {Ma}, \citenamefont {Qing}, \citenamefont {Li}, \citenamefont {Zhang},
  \citenamefont {Huang}, \citenamefont {Zhang}, \citenamefont {Feng},
  \citenamefont {Chen},\ and\ \citenamefont {Zhai}}]{wang_2026}%
  \BibitemOpen
  \bibfield  {author} {\bibinfo {author} {\bibfnamefont {Y.}~\bibnamefont
  {Wang}}, \bibinfo {author} {\bibfnamefont {Z.}~\bibnamefont {Zhang}},
  \bibinfo {author} {\bibfnamefont {T.}~\bibnamefont {Zhang}}, \bibinfo
  {author} {\bibfnamefont {Y.}~\bibnamefont {Liao}}, \bibinfo {author}
  {\bibfnamefont {H.}~\bibnamefont {Wang}}, \bibinfo {author} {\bibfnamefont
  {Y.}~\bibnamefont {Tian}}, \bibinfo {author} {\bibfnamefont {B.}~\bibnamefont
  {Ji}}, \bibinfo {author} {\bibfnamefont {Y.}~\bibnamefont {Wu}}, \bibinfo
  {author} {\bibfnamefont {L.}~\bibnamefont {Ma}}, \bibinfo {author}
  {\bibfnamefont {C.}~\bibnamefont {Qing}}, \bibinfo {author} {\bibfnamefont
  {C.}~\bibnamefont {Li}}, \bibinfo {author} {\bibfnamefont {W.}~\bibnamefont
  {Zhang}}, \bibinfo {author} {\bibfnamefont {Y.}~\bibnamefont {Huang}},
  \bibinfo {author} {\bibfnamefont {W.}~\bibnamefont {Zhang}}, \bibinfo
  {author} {\bibfnamefont {X.}~\bibnamefont {Feng}}, \bibinfo {author}
  {\bibfnamefont {W.}~\bibnamefont {Chen}},\ and\ \bibinfo {author}
  {\bibfnamefont {H.}~\bibnamefont {Zhai}},\ }\href
  {https://arxiv.org/abs/2606.02715} {\bibinfo {title} {Trapping 11,000 atoms
  in a tweezer array generated by a single metasurface}} (\bibinfo {year}
  {2026}{\natexlab{a}}),\ \Eprint {https://arxiv.org/abs/2606.02715}
  {arXiv:2606.02715 [quant-ph]} \BibitemShut {NoStop}%
\bibitem [{\citenamefont {Evered}\ \emph {et~al.}(2023)\citenamefont {Evered},
  \citenamefont {Bluvstein}, \citenamefont {Kalinowski}, \citenamefont {Ebadi},
  \citenamefont {Manovitz}, \citenamefont {Zhou}, \citenamefont {Li},
  \citenamefont {Geim}, \citenamefont {Wang}, \citenamefont {Maskara},
  \citenamefont {Levine}, \citenamefont {Semeghini}, \citenamefont {Greiner},
  \citenamefont {Vuletić},\ and\ \citenamefont {Lukin}}]{Evered_2023}%
  \BibitemOpen
  \bibfield  {author} {\bibinfo {author} {\bibfnamefont {S.~J.}\ \bibnamefont
  {Evered}}, \bibinfo {author} {\bibfnamefont {D.}~\bibnamefont {Bluvstein}},
  \bibinfo {author} {\bibfnamefont {M.}~\bibnamefont {Kalinowski}}, \bibinfo
  {author} {\bibfnamefont {S.}~\bibnamefont {Ebadi}}, \bibinfo {author}
  {\bibfnamefont {T.}~\bibnamefont {Manovitz}}, \bibinfo {author}
  {\bibfnamefont {H.}~\bibnamefont {Zhou}}, \bibinfo {author} {\bibfnamefont
  {S.~H.}\ \bibnamefont {Li}}, \bibinfo {author} {\bibfnamefont {A.~A.}\
  \bibnamefont {Geim}}, \bibinfo {author} {\bibfnamefont {T.~T.}\ \bibnamefont
  {Wang}}, \bibinfo {author} {\bibfnamefont {N.}~\bibnamefont {Maskara}},
  \bibinfo {author} {\bibfnamefont {H.}~\bibnamefont {Levine}}, \bibinfo
  {author} {\bibfnamefont {G.}~\bibnamefont {Semeghini}}, \bibinfo {author}
  {\bibfnamefont {M.}~\bibnamefont {Greiner}}, \bibinfo {author} {\bibfnamefont
  {V.}~\bibnamefont {Vuletić}},\ and\ \bibinfo {author} {\bibfnamefont
  {M.~D.}\ \bibnamefont {Lukin}},\ }\bibfield  {title} {\bibinfo {title}
  {High-fidelity parallel entangling gates on a neutral-atom quantum
  computer},\ }\href {https://doi.org/10.1038/s41586-023-06481-y} {\bibfield
  {journal} {\bibinfo  {journal} {Nature}\ }\textbf {\bibinfo {volume} {622}},\
  \bibinfo {pages} {268–272} (\bibinfo {year} {2023})}\BibitemShut {NoStop}%
\bibitem [{\citenamefont {Evered}\ \emph {et~al.}(2026)\citenamefont {Evered},
  \citenamefont {Xu}, \citenamefont {Li}, \citenamefont {Geim}, \citenamefont
  {Ataides}, \citenamefont {Kalinowski}, \citenamefont {Bluvstein},
  \citenamefont {Maskara}, \citenamefont {Kokail}, \citenamefont {Greiner},
  \citenamefont {Vuletić},\ and\ \citenamefont {Lukin}}]{Evered_2026}%
  \BibitemOpen
  \bibfield  {author} {\bibinfo {author} {\bibfnamefont {S.~J.}\ \bibnamefont
  {Evered}}, \bibinfo {author} {\bibfnamefont {M.}~\bibnamefont {Xu}}, \bibinfo
  {author} {\bibfnamefont {S.~H.}\ \bibnamefont {Li}}, \bibinfo {author}
  {\bibfnamefont {A.~A.}\ \bibnamefont {Geim}}, \bibinfo {author}
  {\bibfnamefont {J.~P.~B.}\ \bibnamefont {Ataides}}, \bibinfo {author}
  {\bibfnamefont {M.}~\bibnamefont {Kalinowski}}, \bibinfo {author}
  {\bibfnamefont {D.}~\bibnamefont {Bluvstein}}, \bibinfo {author}
  {\bibfnamefont {N.}~\bibnamefont {Maskara}}, \bibinfo {author} {\bibfnamefont
  {C.}~\bibnamefont {Kokail}}, \bibinfo {author} {\bibfnamefont
  {M.}~\bibnamefont {Greiner}}, \bibinfo {author} {\bibfnamefont
  {V.}~\bibnamefont {Vuletić}},\ and\ \bibinfo {author} {\bibfnamefont
  {M.~D.}\ \bibnamefont {Lukin}},\ }\href {https://arxiv.org/abs/2604.25987}
  {\bibinfo {title} {High-fidelity entangling gates and nonlocal circuits with
  neutral atoms}} (\bibinfo {year} {2026}),\ \Eprint
  {https://arxiv.org/abs/2604.25987} {arXiv:2604.25987 [quant-ph]} \BibitemShut
  {NoStop}%
\bibitem [{\citenamefont {Liu}\ \emph {et~al.}(2026)\citenamefont {Liu},
  \citenamefont {Bornet}, \citenamefont {Kurdak}, \citenamefont {Xiao},
  \citenamefont {Li}, \citenamefont {Zhang},\ and\ \citenamefont
  {Thompson}}]{Liu_2026}%
  \BibitemOpen
  \bibfield  {author} {\bibinfo {author} {\bibfnamefont {G.}~\bibnamefont
  {Liu}}, \bibinfo {author} {\bibfnamefont {G.}~\bibnamefont {Bornet}},
  \bibinfo {author} {\bibfnamefont {D.}~\bibnamefont {Kurdak}}, \bibinfo
  {author} {\bibfnamefont {M.}~\bibnamefont {Xiao}}, \bibinfo {author}
  {\bibfnamefont {C.}~\bibnamefont {Li}}, \bibinfo {author} {\bibfnamefont
  {B.}~\bibnamefont {Zhang}},\ and\ \bibinfo {author} {\bibfnamefont {J.~D.}\
  \bibnamefont {Thompson}},\ }\href {https://arxiv.org/abs/2606.05060}
  {\bibinfo {title} {High-fidelity neutral atom gates leveraging low-rank
  hessian optimization}} (\bibinfo {year} {2026}),\ \Eprint
  {https://arxiv.org/abs/2606.05060} {arXiv:2606.05060 [quant-ph]} \BibitemShut
  {NoStop}%
\bibitem [{\citenamefont {Bluvstein}\ \emph {et~al.}(2025)\citenamefont
  {Bluvstein}, \citenamefont {Geim}, \citenamefont {Li}, \citenamefont
  {Evered}, \citenamefont {Bonilla~Ataides}, \citenamefont {Baranes},
  \citenamefont {Gu}, \citenamefont {Manovitz}, \citenamefont {Xu},
  \citenamefont {Kalinowski}, \citenamefont {Majidy}, \citenamefont {Kokail},
  \citenamefont {Maskara}, \citenamefont {Trapp}, \citenamefont {Stewart},
  \citenamefont {Hollerith}, \citenamefont {Zhou}, \citenamefont {Gullans},
  \citenamefont {Yelin}, \citenamefont {Greiner}, \citenamefont {Vuletić},
  \citenamefont {Cain},\ and\ \citenamefont {Lukin}}]{Bluvstein_2025}%
  \BibitemOpen
  \bibfield  {author} {\bibinfo {author} {\bibfnamefont {D.}~\bibnamefont
  {Bluvstein}}, \bibinfo {author} {\bibfnamefont {A.~A.}\ \bibnamefont {Geim}},
  \bibinfo {author} {\bibfnamefont {S.~H.}\ \bibnamefont {Li}}, \bibinfo
  {author} {\bibfnamefont {S.~J.}\ \bibnamefont {Evered}}, \bibinfo {author}
  {\bibfnamefont {J.~P.}\ \bibnamefont {Bonilla~Ataides}}, \bibinfo {author}
  {\bibfnamefont {G.}~\bibnamefont {Baranes}}, \bibinfo {author} {\bibfnamefont
  {A.}~\bibnamefont {Gu}}, \bibinfo {author} {\bibfnamefont {T.}~\bibnamefont
  {Manovitz}}, \bibinfo {author} {\bibfnamefont {M.}~\bibnamefont {Xu}},
  \bibinfo {author} {\bibfnamefont {M.}~\bibnamefont {Kalinowski}}, \bibinfo
  {author} {\bibfnamefont {S.}~\bibnamefont {Majidy}}, \bibinfo {author}
  {\bibfnamefont {C.}~\bibnamefont {Kokail}}, \bibinfo {author} {\bibfnamefont
  {N.}~\bibnamefont {Maskara}}, \bibinfo {author} {\bibfnamefont {E.~C.}\
  \bibnamefont {Trapp}}, \bibinfo {author} {\bibfnamefont {L.~M.}\ \bibnamefont
  {Stewart}}, \bibinfo {author} {\bibfnamefont {S.}~\bibnamefont {Hollerith}},
  \bibinfo {author} {\bibfnamefont {H.}~\bibnamefont {Zhou}}, \bibinfo {author}
  {\bibfnamefont {M.~J.}\ \bibnamefont {Gullans}}, \bibinfo {author}
  {\bibfnamefont {S.~F.}\ \bibnamefont {Yelin}}, \bibinfo {author}
  {\bibfnamefont {M.}~\bibnamefont {Greiner}}, \bibinfo {author} {\bibfnamefont
  {V.}~\bibnamefont {Vuletić}}, \bibinfo {author} {\bibfnamefont
  {M.}~\bibnamefont {Cain}},\ and\ \bibinfo {author} {\bibfnamefont {M.~D.}\
  \bibnamefont {Lukin}},\ }\bibfield  {title} {\bibinfo {title} {A
  fault-tolerant neutral-atom architecture for universal quantum computation},\
  }\href {https://doi.org/10.1038/s41586-025-09848-5} {\bibfield  {journal}
  {\bibinfo  {journal} {Nature}\ }\textbf {\bibinfo {volume} {649}},\ \bibinfo
  {pages} {39–46} (\bibinfo {year} {2025})}\BibitemShut {NoStop}%
\bibitem [{\citenamefont {{Atom Computing and
  collaborators}}(2026)}]{AtomComputing_2026}%
  \BibitemOpen
  \bibfield  {author} {\bibinfo {author} {\bibnamefont {{Atom Computing and
  collaborators}}},\ }\href {https://arxiv.org/abs/2606.04079} {\bibinfo
  {title} {Quantum error correction with the toric code}} (\bibinfo {year}
  {2026}),\ \Eprint {https://arxiv.org/abs/2606.04079} {arXiv:2606.04079
  [quant-ph]} \BibitemShut {NoStop}%
\bibitem [{\citenamefont {{Google Quantum AI}}(2024)}]{google2024}%
  \BibitemOpen
  \bibfield  {author} {\bibinfo {author} {\bibnamefont {{Google Quantum AI}}},\
  }\bibfield  {title} {\bibinfo {title} {Quantum error correction below the
  surface code threshold},\ }\href {https://doi.org/10.1038/s41586-024-08449-y}
  {\bibfield  {journal} {\bibinfo  {journal} {Nature}\ }\textbf {\bibinfo
  {volume} {638}},\ \bibinfo {pages} {920–926} (\bibinfo {year}
  {2024})}\BibitemShut {NoStop}%
\bibitem [{\citenamefont {Poole}\ \emph {et~al.}(2025)\citenamefont {Poole},
  \citenamefont {Graham}, \citenamefont {Perlin}, \citenamefont {Otten},\ and\
  \citenamefont {Saffman}}]{Poole_2025}%
  \BibitemOpen
  \bibfield  {author} {\bibinfo {author} {\bibfnamefont {C.}~\bibnamefont
  {Poole}}, \bibinfo {author} {\bibfnamefont {T.~M.}\ \bibnamefont {Graham}},
  \bibinfo {author} {\bibfnamefont {M.~A.}\ \bibnamefont {Perlin}}, \bibinfo
  {author} {\bibfnamefont {M.}~\bibnamefont {Otten}},\ and\ \bibinfo {author}
  {\bibfnamefont {M.}~\bibnamefont {Saffman}},\ }\bibfield  {title} {\bibinfo
  {title} {Architecture for fast implementation of quantum low-density
  parity-check codes with optimized rydberg gates},\ }\bibfield  {journal}
  {\bibinfo  {journal} {Physical Review A}\ }\textbf {\bibinfo {volume}
  {111}},\ \href {https://doi.org/10.1103/physreva.111.022433}
  {10.1103/physreva.111.022433} (\bibinfo {year} {2025})\BibitemShut {NoStop}%
\bibitem [{\citenamefont {Bergonzoni}\ \emph {et~al.}(2026)\citenamefont
  {Bergonzoni}, \citenamefont {Pecorari}, \citenamefont {Norrell},
  \citenamefont {Poole}, \citenamefont {Pupillo},\ and\ \citenamefont
  {Saffman}}]{n1ll-yxtt}%
  \BibitemOpen
  \bibfield  {author} {\bibinfo {author} {\bibfnamefont {M.}~\bibnamefont
  {Bergonzoni}}, \bibinfo {author} {\bibfnamefont {L.}~\bibnamefont
  {Pecorari}}, \bibinfo {author} {\bibfnamefont {S.~A.}\ \bibnamefont
  {Norrell}}, \bibinfo {author} {\bibfnamefont {C.}~\bibnamefont {Poole}},
  \bibinfo {author} {\bibfnamefont {G.}~\bibnamefont {Pupillo}},\ and\ \bibinfo
  {author} {\bibfnamefont {M.}~\bibnamefont {Saffman}},\ }\bibfield  {title}
  {\bibinfo {title} {Fault-tolerant quantum computation with static atomic
  buses},\ }\href {https://doi.org/10.1103/n1ll-yxtt} {\bibfield  {journal}
  {\bibinfo  {journal} {PRX Quantum}\ }\textbf {\bibinfo {volume} {7}},\
  \bibinfo {pages} {043041} (\bibinfo {year} {2026})}\BibitemShut {NoStop}%
\bibitem [{\citenamefont {Pecorari}\ \emph {et~al.}(2025)\citenamefont
  {Pecorari}, \citenamefont {Jandura}, \citenamefont {Brennen},\ and\
  \citenamefont {Pupillo}}]{Pecorari_2025}%
  \BibitemOpen
  \bibfield  {author} {\bibinfo {author} {\bibfnamefont {L.}~\bibnamefont
  {Pecorari}}, \bibinfo {author} {\bibfnamefont {S.}~\bibnamefont {Jandura}},
  \bibinfo {author} {\bibfnamefont {G.~K.}\ \bibnamefont {Brennen}},\ and\
  \bibinfo {author} {\bibfnamefont {G.}~\bibnamefont {Pupillo}},\ }\bibfield
  {title} {\bibinfo {title} {High-rate quantum ldpc codes for
  long-range-connected neutral atom registers},\ }\href
  {https://doi.org/10.1038/s41467-025-56255-5} {\bibfield  {journal} {\bibinfo
  {journal} {Nature Communications}\ }\textbf {\bibinfo {volume} {16}},\
  \bibinfo {pages} {1111} (\bibinfo {year} {2025})}\BibitemShut {NoStop}%
\bibitem [{\citenamefont {Hong}\ \emph {et~al.}(2024)\citenamefont {Hong},
  \citenamefont {Marinelli}, \citenamefont {Kaufman},\ and\ \citenamefont
  {Lucas}}]{Hong_2024}%
  \BibitemOpen
  \bibfield  {author} {\bibinfo {author} {\bibfnamefont {Y.}~\bibnamefont
  {Hong}}, \bibinfo {author} {\bibfnamefont {M.}~\bibnamefont {Marinelli}},
  \bibinfo {author} {\bibfnamefont {A.~M.}\ \bibnamefont {Kaufman}},\ and\
  \bibinfo {author} {\bibfnamefont {A.}~\bibnamefont {Lucas}},\ }\bibfield
  {title} {\bibinfo {title} {Long-range-enhanced surface codes},\ }\bibfield
  {journal} {\bibinfo  {journal} {Physical Review A}\ }\textbf {\bibinfo
  {volume} {110}},\ \href {https://doi.org/10.1103/physreva.110.022607}
  {10.1103/physreva.110.022607} (\bibinfo {year} {2024})\BibitemShut {NoStop}%
\bibitem [{\citenamefont {Bravyi}\ \emph {et~al.}(2024)\citenamefont {Bravyi},
  \citenamefont {Cross}, \citenamefont {Gambetta}, \citenamefont {Maslov},
  \citenamefont {Rall},\ and\ \citenamefont {Yoder}}]{Bravyi_2024}%
  \BibitemOpen
  \bibfield  {author} {\bibinfo {author} {\bibfnamefont {S.}~\bibnamefont
  {Bravyi}}, \bibinfo {author} {\bibfnamefont {A.~W.}\ \bibnamefont {Cross}},
  \bibinfo {author} {\bibfnamefont {J.~M.}\ \bibnamefont {Gambetta}}, \bibinfo
  {author} {\bibfnamefont {D.}~\bibnamefont {Maslov}}, \bibinfo {author}
  {\bibfnamefont {P.}~\bibnamefont {Rall}},\ and\ \bibinfo {author}
  {\bibfnamefont {T.~J.}\ \bibnamefont {Yoder}},\ }\bibfield  {title} {\bibinfo
  {title} {High-threshold and low-overhead fault-tolerant quantum memory},\
  }\href {https://doi.org/10.1038/s41586-024-07107-7} {\bibfield  {journal}
  {\bibinfo  {journal} {Nature}\ }\textbf {\bibinfo {volume} {627}},\ \bibinfo
  {pages} {778–782} (\bibinfo {year} {2024})}\BibitemShut {NoStop}%
\bibitem [{\citenamefont {Voss}\ \emph {et~al.}(2025)\citenamefont {Voss},
  \citenamefont {Xian}, \citenamefont {Haug},\ and\ \citenamefont
  {Bharti}}]{Voss_2024}%
  \BibitemOpen
  \bibfield  {author} {\bibinfo {author} {\bibfnamefont {L.}~\bibnamefont
  {Voss}}, \bibinfo {author} {\bibfnamefont {S.~J.}\ \bibnamefont {Xian}},
  \bibinfo {author} {\bibfnamefont {T.}~\bibnamefont {Haug}},\ and\ \bibinfo
  {author} {\bibfnamefont {K.}~\bibnamefont {Bharti}},\ }\href
  {https://arxiv.org/abs/2406.19151} {\bibinfo {title} {Multivariate bicycle
  codes}} (\bibinfo {year} {2025}),\ \Eprint {https://arxiv.org/abs/2406.19151}
  {arXiv:2406.19151 [quant-ph]} \BibitemShut {NoStop}%
\bibitem [{\citenamefont {Mathews}\ \emph {et~al.}(2026)\citenamefont
  {Mathews}, \citenamefont {Pahl}, \citenamefont {Pahl}, \citenamefont
  {Addala}, \citenamefont {Tang}, \citenamefont {Oliver},\ and\ \citenamefont
  {Grover}}]{Mathews_2026}%
  \BibitemOpen
  \bibfield  {author} {\bibinfo {author} {\bibfnamefont {M.}~\bibnamefont
  {Mathews}}, \bibinfo {author} {\bibfnamefont {L.}~\bibnamefont {Pahl}},
  \bibinfo {author} {\bibfnamefont {D.}~\bibnamefont {Pahl}}, \bibinfo {author}
  {\bibfnamefont {V.~L.}\ \bibnamefont {Addala}}, \bibinfo {author}
  {\bibfnamefont {C.}~\bibnamefont {Tang}}, \bibinfo {author} {\bibfnamefont
  {W.~D.}\ \bibnamefont {Oliver}},\ and\ \bibinfo {author} {\bibfnamefont
  {J.~A.}\ \bibnamefont {Grover}},\ }\bibfield  {title} {\bibinfo {title}
  {Placing and routing quantum ldpc codes in multilayer superconducting
  hardware},\ }\bibfield  {journal} {\bibinfo  {journal} {npj Quantum
  Information}\ }\textbf {\bibinfo {volume} {12}},\ \href
  {https://doi.org/10.1038/s41534-026-01243-w} {10.1038/s41534-026-01243-w}
  (\bibinfo {year} {2026})\BibitemShut {NoStop}%
\bibitem [{\citenamefont {Wang}\ \emph
  {et~al.}(2026{\natexlab{b}})\citenamefont {Wang}, \citenamefont {Lu},
  \citenamefont {Zhang}, \citenamefont {Liu}, \citenamefont {Chen},
  \citenamefont {Wang}, \citenamefont {Wu}, \citenamefont {Xu}, \citenamefont
  {Zhu}, \citenamefont {Jin}, \citenamefont {Gao}, \citenamefont {Tan},
  \citenamefont {Cui}, \citenamefont {Wang}, \citenamefont {Zou}, \citenamefont
  {Zhang}, \citenamefont {Li}, \citenamefont {Shen}, \citenamefont {Zhong},
  \citenamefont {Bao}, \citenamefont {Zhu}, \citenamefont {Han}, \citenamefont
  {He}, \citenamefont {Shen}, \citenamefont {Wang}, \citenamefont {Yang},
  \citenamefont {Song}, \citenamefont {Deng}, \citenamefont {Dong},
  \citenamefont {Sun}, \citenamefont {Li}, \citenamefont {Ye}, \citenamefont
  {Jiang}, \citenamefont {Ma}, \citenamefont {Shen}, \citenamefont {Zhang},
  \citenamefont {Li}, \citenamefont {Guo}, \citenamefont {Wang}, \citenamefont
  {Song}, \citenamefont {Wang},\ and\ \citenamefont {Deng}}]{Wang_SC_2026}%
  \BibitemOpen
  \bibfield  {author} {\bibinfo {author} {\bibfnamefont {K.}~\bibnamefont
  {Wang}}, \bibinfo {author} {\bibfnamefont {Z.}~\bibnamefont {Lu}}, \bibinfo
  {author} {\bibfnamefont {C.}~\bibnamefont {Zhang}}, \bibinfo {author}
  {\bibfnamefont {G.}~\bibnamefont {Liu}}, \bibinfo {author} {\bibfnamefont
  {J.}~\bibnamefont {Chen}}, \bibinfo {author} {\bibfnamefont {Y.}~\bibnamefont
  {Wang}}, \bibinfo {author} {\bibfnamefont {Y.}~\bibnamefont {Wu}}, \bibinfo
  {author} {\bibfnamefont {S.}~\bibnamefont {Xu}}, \bibinfo {author}
  {\bibfnamefont {X.}~\bibnamefont {Zhu}}, \bibinfo {author} {\bibfnamefont
  {F.}~\bibnamefont {Jin}}, \bibinfo {author} {\bibfnamefont {Y.}~\bibnamefont
  {Gao}}, \bibinfo {author} {\bibfnamefont {Z.}~\bibnamefont {Tan}}, \bibinfo
  {author} {\bibfnamefont {Z.}~\bibnamefont {Cui}}, \bibinfo {author}
  {\bibfnamefont {N.}~\bibnamefont {Wang}}, \bibinfo {author} {\bibfnamefont
  {Y.}~\bibnamefont {Zou}}, \bibinfo {author} {\bibfnamefont {A.}~\bibnamefont
  {Zhang}}, \bibinfo {author} {\bibfnamefont {T.}~\bibnamefont {Li}}, \bibinfo
  {author} {\bibfnamefont {F.}~\bibnamefont {Shen}}, \bibinfo {author}
  {\bibfnamefont {J.}~\bibnamefont {Zhong}}, \bibinfo {author} {\bibfnamefont
  {Z.}~\bibnamefont {Bao}}, \bibinfo {author} {\bibfnamefont {Z.}~\bibnamefont
  {Zhu}}, \bibinfo {author} {\bibfnamefont {Y.}~\bibnamefont {Han}}, \bibinfo
  {author} {\bibfnamefont {Y.}~\bibnamefont {He}}, \bibinfo {author}
  {\bibfnamefont {J.}~\bibnamefont {Shen}}, \bibinfo {author} {\bibfnamefont
  {H.}~\bibnamefont {Wang}}, \bibinfo {author} {\bibfnamefont {J.-N.}\
  \bibnamefont {Yang}}, \bibinfo {author} {\bibfnamefont {Z.}~\bibnamefont
  {Song}}, \bibinfo {author} {\bibfnamefont {J.}~\bibnamefont {Deng}}, \bibinfo
  {author} {\bibfnamefont {H.}~\bibnamefont {Dong}}, \bibinfo {author}
  {\bibfnamefont {Z.-Z.}\ \bibnamefont {Sun}}, \bibinfo {author} {\bibfnamefont
  {W.}~\bibnamefont {Li}}, \bibinfo {author} {\bibfnamefont {Q.}~\bibnamefont
  {Ye}}, \bibinfo {author} {\bibfnamefont {S.}~\bibnamefont {Jiang}}, \bibinfo
  {author} {\bibfnamefont {Y.}~\bibnamefont {Ma}}, \bibinfo {author}
  {\bibfnamefont {P.-X.}\ \bibnamefont {Shen}}, \bibinfo {author}
  {\bibfnamefont {P.}~\bibnamefont {Zhang}}, \bibinfo {author} {\bibfnamefont
  {H.}~\bibnamefont {Li}}, \bibinfo {author} {\bibfnamefont {Q.}~\bibnamefont
  {Guo}}, \bibinfo {author} {\bibfnamefont {Z.}~\bibnamefont {Wang}}, \bibinfo
  {author} {\bibfnamefont {C.}~\bibnamefont {Song}}, \bibinfo {author}
  {\bibfnamefont {H.}~\bibnamefont {Wang}},\ and\ \bibinfo {author}
  {\bibfnamefont {D.-L.}\ \bibnamefont {Deng}},\ }\bibfield  {title} {\bibinfo
  {title} {Demonstration of low-overhead quantum error correction codes},\
  }\href {https://doi.org/10.1038/s41567-025-03157-4} {\bibfield  {journal}
  {\bibinfo  {journal} {Nature Physics}\ }\textbf {\bibinfo {volume} {22}},\
  \bibinfo {pages} {308–314} (\bibinfo {year}
  {2026}{\natexlab{b}})}\BibitemShut {NoStop}%
\bibitem [{\citenamefont {Zhang}\ \emph {et~al.}(2026)\citenamefont {Zhang},
  \citenamefont {Chen}, \citenamefont {Li}, \citenamefont {Wei}, \citenamefont
  {Hou}, \citenamefont {Kong}, \citenamefont {Wu},\ and\ \citenamefont
  {Guo}}]{Armillary_2026}%
  \BibitemOpen
  \bibfield  {author} {\bibinfo {author} {\bibfnamefont {J.}~\bibnamefont
  {Zhang}}, \bibinfo {author} {\bibfnamefont {Z.-Y.}\ \bibnamefont {Chen}},
  \bibinfo {author} {\bibfnamefont {J.-N.}\ \bibnamefont {Li}}, \bibinfo
  {author} {\bibfnamefont {T.-H.}\ \bibnamefont {Wei}}, \bibinfo {author}
  {\bibfnamefont {Q.-Y.}\ \bibnamefont {Hou}}, \bibinfo {author} {\bibfnamefont
  {W.-C.}\ \bibnamefont {Kong}}, \bibinfo {author} {\bibfnamefont {Y.-C.}\
  \bibnamefont {Wu}},\ and\ \bibinfo {author} {\bibfnamefont {G.-P.}\
  \bibnamefont {Guo}},\ }\href {https://arxiv.org/abs/2611.20410} {\bibinfo
  {title} {Rate-1/2 quantum ldpc codes for multi-tier superconducting
  hardware}} (\bibinfo {year} {2026}),\ \Eprint
  {https://arxiv.org/abs/2611.20410} {arXiv:2611.20410 [quant-ph]} \BibitemShut
  {NoStop}%
\bibitem [{\citenamefont {Lim}\ \emph {et~al.}(2021)\citenamefont {Lim},
  \citenamefont {Shtengel},\ and\ \citenamefont {Pryadko}}]{Lim_2021}%
  \BibitemOpen
  \bibfield  {author} {\bibinfo {author} {\bibfnamefont {P.~K.}\ \bibnamefont
  {Lim}}, \bibinfo {author} {\bibfnamefont {K.}~\bibnamefont {Shtengel}},\ and\
  \bibinfo {author} {\bibfnamefont {L.~P.}\ \bibnamefont {Pryadko}},\ }\bibinfo
  {title} {Topological defects in general quantum ldpc codes},\ in\ \href
  {https://doi.org/10.1142/9789811231711_0003} {\emph {\bibinfo {booktitle}
  {Memorial Volume for Shoucheng Zhang}}}\ (\bibinfo  {publisher} {WORLD
  SCIENTIFIC},\ \bibinfo {year} {2021})\ p.\ \bibinfo {pages}
  {1–17}\BibitemShut {NoStop}%
\bibitem [{\citenamefont {Wu}\ \emph {et~al.}(2022)\citenamefont {Wu},
  \citenamefont {Kolkowitz}, \citenamefont {Puri},\ and\ \citenamefont
  {Thompson}}]{Wu_2022}%
  \BibitemOpen
  \bibfield  {author} {\bibinfo {author} {\bibfnamefont {Y.}~\bibnamefont
  {Wu}}, \bibinfo {author} {\bibfnamefont {S.}~\bibnamefont {Kolkowitz}},
  \bibinfo {author} {\bibfnamefont {S.}~\bibnamefont {Puri}},\ and\ \bibinfo
  {author} {\bibfnamefont {J.~D.}\ \bibnamefont {Thompson}},\ }\bibfield
  {title} {\bibinfo {title} {Erasure conversion for fault-tolerant quantum
  computing in alkaline earth rydberg atom arrays},\ }\href
  {https://doi.org/10.1038/s41467-022-32094-6} {\bibfield  {journal} {\bibinfo
  {journal} {Nature Communications}\ }\textbf {\bibinfo {volume} {13}},\
  \bibinfo {pages} {4657} (\bibinfo {year} {2022})}\BibitemShut {NoStop}%
\bibitem [{\citenamefont {Perrin}\ \emph {et~al.}(2025)\citenamefont {Perrin},
  \citenamefont {Jandura},\ and\ \citenamefont {Pupillo}}]{Perrin_2025}%
  \BibitemOpen
  \bibfield  {author} {\bibinfo {author} {\bibfnamefont {H.}~\bibnamefont
  {Perrin}}, \bibinfo {author} {\bibfnamefont {S.}~\bibnamefont {Jandura}},\
  and\ \bibinfo {author} {\bibfnamefont {G.}~\bibnamefont {Pupillo}},\
  }\bibfield  {title} {\bibinfo {title} {Quantum error correction resilient
  against atom loss},\ }\href {https://doi.org/10.22331/q-2025-10-13-1884}
  {\bibfield  {journal} {\bibinfo  {journal} {Quantum}\ }\textbf {\bibinfo
  {volume} {9}},\ \bibinfo {pages} {1884} (\bibinfo {year} {2025})}\BibitemShut
  {NoStop}%
\bibitem [{\citenamefont {Perrin}\ \emph {et~al.}(2026)\citenamefont {Perrin},
  \citenamefont {Roger},\ and\ \citenamefont {Pupillo}}]{Perrin_2026}%
  \BibitemOpen
  \bibfield  {author} {\bibinfo {author} {\bibfnamefont {H.}~\bibnamefont
  {Perrin}}, \bibinfo {author} {\bibfnamefont {G.}~\bibnamefont {Roger}},\ and\
  \bibinfo {author} {\bibfnamefont {G.}~\bibnamefont {Pupillo}},\ }\href
  {https://arxiv.org/abs/2603.24237} {\bibinfo {title} {Correlated atom loss as
  a resource for quantum error correction}} (\bibinfo {year} {2026}),\ \Eprint
  {https://arxiv.org/abs/2603.24237} {arXiv:2603.24237 [quant-ph]} \BibitemShut
  {NoStop}%
\bibitem [{\citenamefont {Koh}\ \emph {et~al.}(2026)\citenamefont {Koh},
  \citenamefont {Majidy}, \citenamefont {Chakraborty}, \citenamefont {Gong},
  \citenamefont {Tan},\ and\ \citenamefont
  {Yao}}]{koh2026achievinglimitsautomorphismgates}%
  \BibitemOpen
  \bibfield  {author} {\bibinfo {author} {\bibfnamefont {J.~M.}\ \bibnamefont
  {Koh}}, \bibinfo {author} {\bibfnamefont {S.}~\bibnamefont {Majidy}},
  \bibinfo {author} {\bibfnamefont {A.}~\bibnamefont {Chakraborty}}, \bibinfo
  {author} {\bibfnamefont {A.}~\bibnamefont {Gong}}, \bibinfo {author}
  {\bibfnamefont {S.~J.~S.}\ \bibnamefont {Tan}},\ and\ \bibinfo {author}
  {\bibfnamefont {N.~Y.}\ \bibnamefont {Yao}},\ }\href
  {https://arxiv.org/abs/2609.19250} {\bibinfo {title} {Achieving the limits of
  automorphism gates}} (\bibinfo {year} {2026}),\ \Eprint
  {https://arxiv.org/abs/2609.19250} {arXiv:2609.19250 [quant-ph]} \BibitemShut
  {NoStop}%
\bibitem [{\citenamefont {Fini}\ \emph {et~al.}(2026)\citenamefont {Fini},
  \citenamefont {Hartweg}, \citenamefont {Pecorari}, \citenamefont {Pupillo},\
  and\ \citenamefont {Crew}}]{difini2026fastcomputationalprimitiveslacross}%
  \BibitemOpen
  \bibfield  {author} {\bibinfo {author} {\bibfnamefont {A.~D.}\ \bibnamefont
  {Fini}}, \bibinfo {author} {\bibfnamefont {T.}~\bibnamefont {Hartweg}},
  \bibinfo {author} {\bibfnamefont {L.}~\bibnamefont {Pecorari}}, \bibinfo
  {author} {\bibfnamefont {G.}~\bibnamefont {Pupillo}},\ and\ \bibinfo {author}
  {\bibfnamefont {S.}~\bibnamefont {Crew}},\ }\href
  {https://arxiv.org/abs/2610.12685} {\bibinfo {title} {Fast computational
  primitives for la-cross qldpc codes}} (\bibinfo {year} {2026}),\ \Eprint
  {https://arxiv.org/abs/2610.12685} {arXiv:2610.12685 [quant-ph]} \BibitemShut
  {NoStop}%
\bibitem [{\citenamefont {Raussendorf}\ and\ \citenamefont
  {Harrington}(2007)}]{Raussendorf_2007}%
  \BibitemOpen
  \bibfield  {author} {\bibinfo {author} {\bibfnamefont {R.}~\bibnamefont
  {Raussendorf}}\ and\ \bibinfo {author} {\bibfnamefont {J.}~\bibnamefont
  {Harrington}},\ }\bibfield  {title} {\bibinfo {title} {Fault-tolerant quantum
  computation with high threshold in two dimensions},\ }\bibfield  {journal}
  {\bibinfo  {journal} {Physical Review Letters}\ }\textbf {\bibinfo {volume}
  {98}},\ \href {https://doi.org/10.1103/physrevlett.98.190504}
  {10.1103/physrevlett.98.190504} (\bibinfo {year} {2007})\BibitemShut
  {NoStop}%
\bibitem [{\citenamefont {Fowler}\ \emph {et~al.}(2012)\citenamefont {Fowler},
  \citenamefont {Mariantoni}, \citenamefont {Martinis},\ and\ \citenamefont
  {Cleland}}]{Fowler_2012}%
  \BibitemOpen
  \bibfield  {author} {\bibinfo {author} {\bibfnamefont {A.~G.}\ \bibnamefont
  {Fowler}}, \bibinfo {author} {\bibfnamefont {M.}~\bibnamefont {Mariantoni}},
  \bibinfo {author} {\bibfnamefont {J.~M.}\ \bibnamefont {Martinis}},\ and\
  \bibinfo {author} {\bibfnamefont {A.~N.}\ \bibnamefont {Cleland}},\
  }\bibfield  {title} {\bibinfo {title} {Surface codes: Towards practical
  large-scale quantum computation},\ }\bibfield  {journal} {\bibinfo  {journal}
  {Physical Review A}\ }\textbf {\bibinfo {volume} {86}},\ \href
  {https://doi.org/10.1103/physreva.86.032324} {10.1103/physreva.86.032324}
  (\bibinfo {year} {2012})\BibitemShut {NoStop}%
\bibitem [{\citenamefont {Cain}\ \emph {et~al.}(2026)\citenamefont {Cain},
  \citenamefont {Xu}, \citenamefont {King}, \citenamefont {Picard},
  \citenamefont {Levine}, \citenamefont {Endres}, \citenamefont {Preskill},
  \citenamefont {Huang},\ and\ \citenamefont {Bluvstein}}]{Cain_2026}%
  \BibitemOpen
  \bibfield  {author} {\bibinfo {author} {\bibfnamefont {M.}~\bibnamefont
  {Cain}}, \bibinfo {author} {\bibfnamefont {Q.}~\bibnamefont {Xu}}, \bibinfo
  {author} {\bibfnamefont {R.}~\bibnamefont {King}}, \bibinfo {author}
  {\bibfnamefont {L.~R.~B.}\ \bibnamefont {Picard}}, \bibinfo {author}
  {\bibfnamefont {H.}~\bibnamefont {Levine}}, \bibinfo {author} {\bibfnamefont
  {M.}~\bibnamefont {Endres}}, \bibinfo {author} {\bibfnamefont
  {J.}~\bibnamefont {Preskill}}, \bibinfo {author} {\bibfnamefont {H.-Y.}\
  \bibnamefont {Huang}},\ and\ \bibinfo {author} {\bibfnamefont
  {D.}~\bibnamefont {Bluvstein}},\ }\href {https://arxiv.org/abs/2603.28627}
  {\bibinfo {title} {Shor's algorithm is possible with as few as 10,000
  reconfigurable atomic qubits}} (\bibinfo {year} {2026}),\ \Eprint
  {https://arxiv.org/abs/2603.28627} {arXiv:2603.28627 [quant-ph]} \BibitemShut
  {NoStop}%
\bibitem [{\citenamefont {Jandura}\ and\ \citenamefont
  {Pupillo}(2022)}]{Jandura_2022}%
  \BibitemOpen
  \bibfield  {author} {\bibinfo {author} {\bibfnamefont {S.}~\bibnamefont
  {Jandura}}\ and\ \bibinfo {author} {\bibfnamefont {G.}~\bibnamefont
  {Pupillo}},\ }\bibfield  {title} {\bibinfo {title} {Time-optimal two- and
  three-qubit gates for rydberg atoms},\ }\href
  {https://doi.org/10.22331/q-2022-05-13-712} {\bibfield  {journal} {\bibinfo
  {journal} {Quantum}\ }\textbf {\bibinfo {volume} {6}},\ \bibinfo {pages}
  {712} (\bibinfo {year} {2022})}\BibitemShut {NoStop}%
\bibitem [{\citenamefont {Rines}\ \emph {et~al.}(2026)\citenamefont {Rines},
  \citenamefont {Hall}, \citenamefont {Teo}, \citenamefont {Viszlai},
  \citenamefont {Cole}, \citenamefont {Mason}, \citenamefont {Barker},
  \citenamefont {Bedalov}, \citenamefont {Blakely}, \citenamefont {Bothwell},
  \citenamefont {Carnahan}, \citenamefont {Chong}, \citenamefont {Eubanks},
  \citenamefont {Fields}, \citenamefont {Gillette}, \citenamefont {Goiporia},
  \citenamefont {Gokhale}, \citenamefont {Hickman}, \citenamefont {Iliev},
  \citenamefont {Jones}, \citenamefont {Jones}, \citenamefont {Kuper},
  \citenamefont {Lee}, \citenamefont {Lichtman}, \citenamefont {Loeffler},
  \citenamefont {Mackintosh}, \citenamefont {Majdeteimouri}, \citenamefont
  {Mitchell}, \citenamefont {Noel}, \citenamefont {Novakoski}, \citenamefont
  {Omole}, \citenamefont {Owusu-Antwi}, \citenamefont {Radnaev}, \citenamefont
  {Reiter}, \citenamefont {Saffman}, \citenamefont {Thotakura}, \citenamefont
  {Tomesh},\ and\ \citenamefont {Vinogradov}}]{Rines_2026}%
  \BibitemOpen
  \bibfield  {author} {\bibinfo {author} {\bibfnamefont {R.}~\bibnamefont
  {Rines}}, \bibinfo {author} {\bibfnamefont {B.}~\bibnamefont {Hall}},
  \bibinfo {author} {\bibfnamefont {M.~H.}\ \bibnamefont {Teo}}, \bibinfo
  {author} {\bibfnamefont {J.}~\bibnamefont {Viszlai}}, \bibinfo {author}
  {\bibfnamefont {D.~C.}\ \bibnamefont {Cole}}, \bibinfo {author}
  {\bibfnamefont {D.}~\bibnamefont {Mason}}, \bibinfo {author} {\bibfnamefont
  {C.}~\bibnamefont {Barker}}, \bibinfo {author} {\bibfnamefont {M.~J.}\
  \bibnamefont {Bedalov}}, \bibinfo {author} {\bibfnamefont {M.}~\bibnamefont
  {Blakely}}, \bibinfo {author} {\bibfnamefont {T.}~\bibnamefont {Bothwell}},
  \bibinfo {author} {\bibfnamefont {C.}~\bibnamefont {Carnahan}}, \bibinfo
  {author} {\bibfnamefont {F.~T.}\ \bibnamefont {Chong}}, \bibinfo {author}
  {\bibfnamefont {S.~Y.}\ \bibnamefont {Eubanks}}, \bibinfo {author}
  {\bibfnamefont {B.}~\bibnamefont {Fields}}, \bibinfo {author} {\bibfnamefont
  {M.}~\bibnamefont {Gillette}}, \bibinfo {author} {\bibfnamefont
  {P.}~\bibnamefont {Goiporia}}, \bibinfo {author} {\bibfnamefont
  {P.}~\bibnamefont {Gokhale}}, \bibinfo {author} {\bibfnamefont {G.~T.}\
  \bibnamefont {Hickman}}, \bibinfo {author} {\bibfnamefont {M.}~\bibnamefont
  {Iliev}}, \bibinfo {author} {\bibfnamefont {E.~B.}\ \bibnamefont {Jones}},
  \bibinfo {author} {\bibfnamefont {R.~A.}\ \bibnamefont {Jones}}, \bibinfo
  {author} {\bibfnamefont {K.~W.}\ \bibnamefont {Kuper}}, \bibinfo {author}
  {\bibfnamefont {S.}~\bibnamefont {Lee}}, \bibinfo {author} {\bibfnamefont
  {M.~T.}\ \bibnamefont {Lichtman}}, \bibinfo {author} {\bibfnamefont
  {K.}~\bibnamefont {Loeffler}}, \bibinfo {author} {\bibfnamefont
  {N.}~\bibnamefont {Mackintosh}}, \bibinfo {author} {\bibfnamefont
  {F.}~\bibnamefont {Majdeteimouri}}, \bibinfo {author} {\bibfnamefont {P.~T.}\
  \bibnamefont {Mitchell}}, \bibinfo {author} {\bibfnamefont {T.~W.}\
  \bibnamefont {Noel}}, \bibinfo {author} {\bibfnamefont {E.}~\bibnamefont
  {Novakoski}}, \bibinfo {author} {\bibfnamefont {V.}~\bibnamefont {Omole}},
  \bibinfo {author} {\bibfnamefont {D.}~\bibnamefont {Owusu-Antwi}}, \bibinfo
  {author} {\bibfnamefont {A.~G.}\ \bibnamefont {Radnaev}}, \bibinfo {author}
  {\bibfnamefont {A.}~\bibnamefont {Reiter}}, \bibinfo {author} {\bibfnamefont
  {M.}~\bibnamefont {Saffman}}, \bibinfo {author} {\bibfnamefont
  {B.}~\bibnamefont {Thotakura}}, \bibinfo {author} {\bibfnamefont
  {T.}~\bibnamefont {Tomesh}},\ and\ \bibinfo {author} {\bibfnamefont
  {I.}~\bibnamefont {Vinogradov}},\ }\href {https://arxiv.org/abs/2509.13247}
  {\bibinfo {title} {Demonstration of a logical architecture uniting motion and
  in-place entanglement}} (\bibinfo {year} {2026}),\ \Eprint
  {https://arxiv.org/abs/2509.13247} {arXiv:2509.13247 [quant-ph]} \BibitemShut
  {NoStop}%
\bibitem [{\citenamefont {Jandura}\ \emph {et~al.}(2024)\citenamefont
  {Jandura}, \citenamefont {Srivastava}, \citenamefont {Pecorari},
  \citenamefont {Brennen},\ and\ \citenamefont {Pupillo}}]{Jandura_2024}%
  \BibitemOpen
  \bibfield  {author} {\bibinfo {author} {\bibfnamefont {S.}~\bibnamefont
  {Jandura}}, \bibinfo {author} {\bibfnamefont {V.}~\bibnamefont {Srivastava}},
  \bibinfo {author} {\bibfnamefont {L.}~\bibnamefont {Pecorari}}, \bibinfo
  {author} {\bibfnamefont {G.~K.}\ \bibnamefont {Brennen}},\ and\ \bibinfo
  {author} {\bibfnamefont {G.}~\bibnamefont {Pupillo}},\ }\bibfield  {title}
  {\bibinfo {title} {Nonlocal multiqubit quantum gates via a driven cavity},\
  }\bibfield  {journal} {\bibinfo  {journal} {Physical Review A}\ }\textbf
  {\bibinfo {volume} {110}},\ \href
  {https://doi.org/10.1103/physreva.110.062610} {10.1103/physreva.110.062610}
  (\bibinfo {year} {2024})\BibitemShut {NoStop}%
\bibitem [{\citenamefont {Grinkemeyer}\ \emph {et~al.}(2025)\citenamefont
  {Grinkemeyer}, \citenamefont {Guardado-Sanchez}, \citenamefont {Dimitrova},
  \citenamefont {Shchepanovich}, \citenamefont {Mandopoulou}, \citenamefont
  {Borregaard}, \citenamefont {Vuletić},\ and\ \citenamefont
  {Lukin}}]{Grinkemeyer2025}%
  \BibitemOpen
  \bibfield  {author} {\bibinfo {author} {\bibfnamefont {B.}~\bibnamefont
  {Grinkemeyer}}, \bibinfo {author} {\bibfnamefont {E.}~\bibnamefont
  {Guardado-Sanchez}}, \bibinfo {author} {\bibfnamefont {I.}~\bibnamefont
  {Dimitrova}}, \bibinfo {author} {\bibfnamefont {D.}~\bibnamefont
  {Shchepanovich}}, \bibinfo {author} {\bibfnamefont {G.~E.}\ \bibnamefont
  {Mandopoulou}}, \bibinfo {author} {\bibfnamefont {J.}~\bibnamefont
  {Borregaard}}, \bibinfo {author} {\bibfnamefont {V.}~\bibnamefont
  {Vuletić}},\ and\ \bibinfo {author} {\bibfnamefont {M.~D.}\ \bibnamefont
  {Lukin}},\ }\bibfield  {title} {\bibinfo {title} {Error-detected quantum
  operations with neutral atoms mediated by an optical cavity},\ }\href
  {https://doi.org/10.1126/science.adr7075} {\bibfield  {journal} {\bibinfo
  {journal} {Science}\ }\textbf {\bibinfo {volume} {387}},\ \bibinfo {pages}
  {1301} (\bibinfo {year} {2025})},\ \Eprint
  {https://arxiv.org/abs/https://www.science.org/doi/pdf/10.1126/science.adr7075}
  {https://www.science.org/doi/pdf/10.1126/science.adr7075} \BibitemShut
  {NoStop}%
\bibitem [{\citenamefont {{De Santis}}\ \emph {et~al.}(2026)\citenamefont {{De
  Santis}}, \citenamefont {Dura-Kovács}, \citenamefont {Öncü}, \citenamefont
  {Bouscal}, \citenamefont {Vasileiadis},\ and\ \citenamefont
  {Zeiher}}]{desantis2026realizationcavitycoupledrydbergarray}%
  \BibitemOpen
  \bibfield  {author} {\bibinfo {author} {\bibfnamefont {J.}~\bibnamefont {{De
  Santis}}}, \bibinfo {author} {\bibfnamefont {B.}~\bibnamefont
  {Dura-Kovács}}, \bibinfo {author} {\bibfnamefont {M.}~\bibnamefont
  {Öncü}}, \bibinfo {author} {\bibfnamefont {A.}~\bibnamefont {Bouscal}},
  \bibinfo {author} {\bibfnamefont {D.}~\bibnamefont {Vasileiadis}},\ and\
  \bibinfo {author} {\bibfnamefont {J.}~\bibnamefont {Zeiher}},\ }\href
  {https://arxiv.org/abs/2602.12152} {\bibinfo {title} {Realization of a
  cavity-coupled rydberg array}} (\bibinfo {year} {2026}),\ \Eprint
  {https://arxiv.org/abs/2602.12152} {arXiv:2602.12152 [quant-ph]} \BibitemShut
  {NoStop}%
\bibitem [{\citenamefont {Ma}\ and\ \citenamefont
  {Tao}(1993)}]{Ma1993EmbeddingsAM}%
  \BibitemOpen
  \bibfield  {author} {\bibinfo {author} {\bibfnamefont {E.}~\bibnamefont
  {Ma}}\ and\ \bibinfo {author} {\bibfnamefont {L.-X.}\ \bibnamefont {Tao}},\
  }\bibfield  {title} {\bibinfo {title} {Embeddings among meshes and tori},\
  }\href {https://api.semanticscholar.org/CorpusID:2150745} {\bibfield
  {journal} {\bibinfo  {journal} {J. Parallel Distributed Comput.}\ }\textbf
  {\bibinfo {volume} {18}},\ \bibinfo {pages} {44} (\bibinfo {year}
  {1993})}\BibitemShut {NoStop}%
\bibitem [{\citenamefont {Xiong}\ \emph {et~al.}(2026)\citenamefont {Xiong},
  \citenamefont {Wang}, \citenamefont {Song}, \citenamefont {Yang},
  \citenamefont {Bao}, \citenamefont {Li}, \citenamefont {Mi}, \citenamefont
  {Zhang}, \citenamefont {Yu}, \citenamefont {Song},\ and\ \citenamefont
  {Duan}}]{Xiong_2026}%
  \BibitemOpen
  \bibfield  {author} {\bibinfo {author} {\bibfnamefont {H.}~\bibnamefont
  {Xiong}}, \bibinfo {author} {\bibfnamefont {J.}~\bibnamefont {Wang}},
  \bibinfo {author} {\bibfnamefont {J.}~\bibnamefont {Song}}, \bibinfo {author}
  {\bibfnamefont {J.}~\bibnamefont {Yang}}, \bibinfo {author} {\bibfnamefont
  {Z.}~\bibnamefont {Bao}}, \bibinfo {author} {\bibfnamefont {Y.}~\bibnamefont
  {Li}}, \bibinfo {author} {\bibfnamefont {Z.-Y.}\ \bibnamefont {Mi}}, \bibinfo
  {author} {\bibfnamefont {H.}~\bibnamefont {Zhang}}, \bibinfo {author}
  {\bibfnamefont {H.-F.}\ \bibnamefont {Yu}}, \bibinfo {author} {\bibfnamefont
  {Y.}~\bibnamefont {Song}},\ and\ \bibinfo {author} {\bibfnamefont
  {L.}~\bibnamefont {Duan}},\ }\bibfield  {title} {\bibinfo {title} {Scalable
  low-overhead superconducting nonlocal coupler for circuit connectivity
  enhancement},\ }\bibfield  {journal} {\bibinfo  {journal} {Physical Review
  Applied}\ }\textbf {\bibinfo {volume} {25}},\ \href
  {https://doi.org/10.1103/kfy3-bwgr} {10.1103/kfy3-bwgr} (\bibinfo {year}
  {2026})\BibitemShut {NoStop}%
\bibitem [{\citenamefont {Radnaev}\ \emph {et~al.}(2025)\citenamefont
  {Radnaev}, \citenamefont {Chung}, \citenamefont {Cole}, \citenamefont
  {Mason}, \citenamefont {Ballance}, \citenamefont {Bedalov}, \citenamefont
  {Belknap}, \citenamefont {Berman}, \citenamefont {Blakely}, \citenamefont
  {Bloomfield}, \citenamefont {Buttler}, \citenamefont {Campbell},
  \citenamefont {Chopinaud}, \citenamefont {Copenhaver}, \citenamefont {Dawes},
  \citenamefont {Eubanks}, \citenamefont {Friss}, \citenamefont {Garcia},
  \citenamefont {Gilbert}, \citenamefont {Gillette}, \citenamefont {Goiporia},
  \citenamefont {Gokhale}, \citenamefont {Goldwin}, \citenamefont {Goodwin},
  \citenamefont {Graham}, \citenamefont {Guttormsson}, \citenamefont {Hickman},
  \citenamefont {Hurtley}, \citenamefont {Iliev}, \citenamefont {Jones},
  \citenamefont {Jones}, \citenamefont {Kuper}, \citenamefont {Lewis},
  \citenamefont {Lichtman}, \citenamefont {Majdeteimouri}, \citenamefont
  {Mason}, \citenamefont {McMaster}, \citenamefont {Miles}, \citenamefont
  {Mitchell}, \citenamefont {Murphree}, \citenamefont {Neff-Mallon},
  \citenamefont {Oh}, \citenamefont {Omole}, \citenamefont {Parlo~Simon},
  \citenamefont {Pederson}, \citenamefont {Perlin}, \citenamefont {Reiter},
  \citenamefont {Rines}, \citenamefont {Romlow}, \citenamefont {Scott},
  \citenamefont {Stiefvater}, \citenamefont {Tanner}, \citenamefont {Tucker},
  \citenamefont {Vinogradov}, \citenamefont {Warter}, \citenamefont {Yeo},
  \citenamefont {Saffman},\ and\ \citenamefont {Noel}}]{Radnaev_2025}%
  \BibitemOpen
  \bibfield  {author} {\bibinfo {author} {\bibfnamefont {A.}~\bibnamefont
  {Radnaev}}, \bibinfo {author} {\bibfnamefont {W.}~\bibnamefont {Chung}},
  \bibinfo {author} {\bibfnamefont {D.}~\bibnamefont {Cole}}, \bibinfo {author}
  {\bibfnamefont {D.}~\bibnamefont {Mason}}, \bibinfo {author} {\bibfnamefont
  {T.}~\bibnamefont {Ballance}}, \bibinfo {author} {\bibfnamefont
  {M.}~\bibnamefont {Bedalov}}, \bibinfo {author} {\bibfnamefont
  {D.}~\bibnamefont {Belknap}}, \bibinfo {author} {\bibfnamefont
  {M.}~\bibnamefont {Berman}}, \bibinfo {author} {\bibfnamefont
  {M.}~\bibnamefont {Blakely}}, \bibinfo {author} {\bibfnamefont
  {I.}~\bibnamefont {Bloomfield}}, \bibinfo {author} {\bibfnamefont
  {P.}~\bibnamefont {Buttler}}, \bibinfo {author} {\bibfnamefont
  {C.}~\bibnamefont {Campbell}}, \bibinfo {author} {\bibfnamefont
  {A.}~\bibnamefont {Chopinaud}}, \bibinfo {author} {\bibfnamefont
  {E.}~\bibnamefont {Copenhaver}}, \bibinfo {author} {\bibfnamefont
  {M.}~\bibnamefont {Dawes}}, \bibinfo {author} {\bibfnamefont
  {S.}~\bibnamefont {Eubanks}}, \bibinfo {author} {\bibfnamefont
  {A.}~\bibnamefont {Friss}}, \bibinfo {author} {\bibfnamefont
  {D.}~\bibnamefont {Garcia}}, \bibinfo {author} {\bibfnamefont
  {J.}~\bibnamefont {Gilbert}}, \bibinfo {author} {\bibfnamefont
  {M.}~\bibnamefont {Gillette}}, \bibinfo {author} {\bibfnamefont
  {P.}~\bibnamefont {Goiporia}}, \bibinfo {author} {\bibfnamefont
  {P.}~\bibnamefont {Gokhale}}, \bibinfo {author} {\bibfnamefont
  {J.}~\bibnamefont {Goldwin}}, \bibinfo {author} {\bibfnamefont
  {D.}~\bibnamefont {Goodwin}}, \bibinfo {author} {\bibfnamefont
  {T.}~\bibnamefont {Graham}}, \bibinfo {author} {\bibfnamefont
  {C.}~\bibnamefont {Guttormsson}}, \bibinfo {author} {\bibfnamefont
  {G.}~\bibnamefont {Hickman}}, \bibinfo {author} {\bibfnamefont
  {L.}~\bibnamefont {Hurtley}}, \bibinfo {author} {\bibfnamefont
  {M.}~\bibnamefont {Iliev}}, \bibinfo {author} {\bibfnamefont
  {E.}~\bibnamefont {Jones}}, \bibinfo {author} {\bibfnamefont
  {R.}~\bibnamefont {Jones}}, \bibinfo {author} {\bibfnamefont
  {K.}~\bibnamefont {Kuper}}, \bibinfo {author} {\bibfnamefont
  {T.}~\bibnamefont {Lewis}}, \bibinfo {author} {\bibfnamefont
  {M.}~\bibnamefont {Lichtman}}, \bibinfo {author} {\bibfnamefont
  {F.}~\bibnamefont {Majdeteimouri}}, \bibinfo {author} {\bibfnamefont
  {J.}~\bibnamefont {Mason}}, \bibinfo {author} {\bibfnamefont
  {J.}~\bibnamefont {McMaster}}, \bibinfo {author} {\bibfnamefont
  {J.}~\bibnamefont {Miles}}, \bibinfo {author} {\bibfnamefont
  {P.}~\bibnamefont {Mitchell}}, \bibinfo {author} {\bibfnamefont
  {J.}~\bibnamefont {Murphree}}, \bibinfo {author} {\bibfnamefont
  {N.}~\bibnamefont {Neff-Mallon}}, \bibinfo {author} {\bibfnamefont
  {T.}~\bibnamefont {Oh}}, \bibinfo {author} {\bibfnamefont {V.}~\bibnamefont
  {Omole}}, \bibinfo {author} {\bibfnamefont {C.}~\bibnamefont {Parlo~Simon}},
  \bibinfo {author} {\bibfnamefont {N.}~\bibnamefont {Pederson}}, \bibinfo
  {author} {\bibfnamefont {M.}~\bibnamefont {Perlin}}, \bibinfo {author}
  {\bibfnamefont {A.}~\bibnamefont {Reiter}}, \bibinfo {author} {\bibfnamefont
  {R.}~\bibnamefont {Rines}}, \bibinfo {author} {\bibfnamefont
  {P.}~\bibnamefont {Romlow}}, \bibinfo {author} {\bibfnamefont
  {A.}~\bibnamefont {Scott}}, \bibinfo {author} {\bibfnamefont
  {D.}~\bibnamefont {Stiefvater}}, \bibinfo {author} {\bibfnamefont
  {J.}~\bibnamefont {Tanner}}, \bibinfo {author} {\bibfnamefont
  {A.}~\bibnamefont {Tucker}}, \bibinfo {author} {\bibfnamefont
  {I.}~\bibnamefont {Vinogradov}}, \bibinfo {author} {\bibfnamefont
  {M.}~\bibnamefont {Warter}}, \bibinfo {author} {\bibfnamefont
  {M.}~\bibnamefont {Yeo}}, \bibinfo {author} {\bibfnamefont {M.}~\bibnamefont
  {Saffman}},\ and\ \bibinfo {author} {\bibfnamefont {T.}~\bibnamefont
  {Noel}},\ }\bibfield  {title} {\bibinfo {title} {Universal neutral-atom
  quantum computer with individual optical addressing and nondestructive
  readout},\ }\bibfield  {journal} {\bibinfo  {journal} {PRX Quantum}\ }\textbf
  {\bibinfo {volume} {6}},\ \href {https://doi.org/10.1103/66s8-jj18}
  {10.1103/66s8-jj18} (\bibinfo {year} {2025})\BibitemShut {NoStop}%
\bibitem [{\citenamefont {Labuhn}\ \emph {et~al.}(2014)\citenamefont {Labuhn},
  \citenamefont {Ravets}, \citenamefont {Barredo}, \citenamefont {Béguin},
  \citenamefont {Nogrette}, \citenamefont {Lahaye},\ and\ \citenamefont
  {Browaeys}}]{Labuhn_2014}%
  \BibitemOpen
  \bibfield  {author} {\bibinfo {author} {\bibfnamefont {H.}~\bibnamefont
  {Labuhn}}, \bibinfo {author} {\bibfnamefont {S.}~\bibnamefont {Ravets}},
  \bibinfo {author} {\bibfnamefont {D.}~\bibnamefont {Barredo}}, \bibinfo
  {author} {\bibfnamefont {L.}~\bibnamefont {Béguin}}, \bibinfo {author}
  {\bibfnamefont {F.}~\bibnamefont {Nogrette}}, \bibinfo {author}
  {\bibfnamefont {T.}~\bibnamefont {Lahaye}},\ and\ \bibinfo {author}
  {\bibfnamefont {A.}~\bibnamefont {Browaeys}},\ }\bibfield  {title} {\bibinfo
  {title} {Single-atom addressing in microtraps for quantum-state engineering
  using rydberg atoms},\ }\bibfield  {journal} {\bibinfo  {journal} {Physical
  Review A}\ }\textbf {\bibinfo {volume} {90}},\ \href
  {https://doi.org/10.1103/physreva.90.023415} {10.1103/physreva.90.023415}
  (\bibinfo {year} {2014})\BibitemShut {NoStop}%
\bibitem [{\citenamefont {Burgers}\ \emph {et~al.}(2022)\citenamefont
  {Burgers}, \citenamefont {Ma}, \citenamefont {Saskin}, \citenamefont
  {Wilson}, \citenamefont {Alarcón}, \citenamefont {Greene},\ and\
  \citenamefont {Thompson}}]{Burgers_2022}%
  \BibitemOpen
  \bibfield  {author} {\bibinfo {author} {\bibfnamefont {A.~P.}\ \bibnamefont
  {Burgers}}, \bibinfo {author} {\bibfnamefont {S.}~\bibnamefont {Ma}},
  \bibinfo {author} {\bibfnamefont {S.}~\bibnamefont {Saskin}}, \bibinfo
  {author} {\bibfnamefont {J.}~\bibnamefont {Wilson}}, \bibinfo {author}
  {\bibfnamefont {M.~A.}\ \bibnamefont {Alarcón}}, \bibinfo {author}
  {\bibfnamefont {C.~H.}\ \bibnamefont {Greene}},\ and\ \bibinfo {author}
  {\bibfnamefont {J.~D.}\ \bibnamefont {Thompson}},\ }\bibfield  {title}
  {\bibinfo {title} {Controlling rydberg excitations using ion-core transitions
  in alkaline-earth atom-tweezer arrays},\ }\bibfield  {journal} {\bibinfo
  {journal} {PRX Quantum}\ }\textbf {\bibinfo {volume} {3}},\ \href
  {https://doi.org/10.1103/prxquantum.3.020326} {10.1103/prxquantum.3.020326}
  (\bibinfo {year} {2022})\BibitemShut {NoStop}%
\bibitem [{\citenamefont {{Google Quantum AI}}(2023)}]{google2023}%
  \BibitemOpen
  \bibfield  {author} {\bibinfo {author} {\bibnamefont {{Google Quantum AI}}},\
  }\bibfield  {title} {\bibinfo {title} {Suppressing quantum errors by scaling
  a surface code logical qubit},\ }\href
  {https://doi.org/10.1038/s41586-022-05434-1} {\bibfield  {journal} {\bibinfo
  {journal} {Nature}\ }\textbf {\bibinfo {volume} {614}},\ \bibinfo {pages}
  {676–681} (\bibinfo {year} {2023})}\BibitemShut {NoStop}%
\bibitem [{\citenamefont {Ma}\ \emph {et~al.}(2023)\citenamefont {Ma},
  \citenamefont {Liu}, \citenamefont {Peng}, \citenamefont {Zhang},
  \citenamefont {Jandura}, \citenamefont {Claes}, \citenamefont {Burgers},
  \citenamefont {Pupillo}, \citenamefont {Puri},\ and\ \citenamefont
  {Thompson}}]{Ma_2023}%
  \BibitemOpen
  \bibfield  {author} {\bibinfo {author} {\bibfnamefont {S.}~\bibnamefont
  {Ma}}, \bibinfo {author} {\bibfnamefont {G.}~\bibnamefont {Liu}}, \bibinfo
  {author} {\bibfnamefont {P.}~\bibnamefont {Peng}}, \bibinfo {author}
  {\bibfnamefont {B.}~\bibnamefont {Zhang}}, \bibinfo {author} {\bibfnamefont
  {S.}~\bibnamefont {Jandura}}, \bibinfo {author} {\bibfnamefont
  {J.}~\bibnamefont {Claes}}, \bibinfo {author} {\bibfnamefont {A.~P.}\
  \bibnamefont {Burgers}}, \bibinfo {author} {\bibfnamefont {G.}~\bibnamefont
  {Pupillo}}, \bibinfo {author} {\bibfnamefont {S.}~\bibnamefont {Puri}},\ and\
  \bibinfo {author} {\bibfnamefont {J.~D.}\ \bibnamefont {Thompson}},\
  }\bibfield  {title} {\bibinfo {title} {High-fidelity gates and mid-circuit
  erasure conversion in an atomic qubit},\ }\href
  {https://doi.org/10.1038/s41586-023-06438-1} {\bibfield  {journal} {\bibinfo
  {journal} {Nature}\ }\textbf {\bibinfo {volume} {622}},\ \bibinfo {pages}
  {279–284} (\bibinfo {year} {2023})}\BibitemShut {NoStop}%
\bibitem [{\citenamefont {Pecorari}\ and\ \citenamefont
  {Pupillo}(2025)}]{Pecorari_2025erasures}%
  \BibitemOpen
  \bibfield  {author} {\bibinfo {author} {\bibfnamefont {L.}~\bibnamefont
  {Pecorari}}\ and\ \bibinfo {author} {\bibfnamefont {G.}~\bibnamefont
  {Pupillo}},\ }\bibfield  {title} {\bibinfo {title} {Quantum low-density
  parity-check codes for erasure-biased atomic quantum processors},\ }\bibfield
   {journal} {\bibinfo  {journal} {Physical Review A}\ }\textbf {\bibinfo
  {volume} {112}},\ \href {https://doi.org/10.1103/mgkt-ctv8}
  {10.1103/mgkt-ctv8} (\bibinfo {year} {2025})\BibitemShut {NoStop}%
\bibitem [{\citenamefont {Kubica}\ \emph {et~al.}(2023)\citenamefont {Kubica},
  \citenamefont {Haim}, \citenamefont {Vaknin}, \citenamefont {Levine},
  \citenamefont {Brandão},\ and\ \citenamefont {Retzker}}]{Kubica_2023}%
  \BibitemOpen
  \bibfield  {author} {\bibinfo {author} {\bibfnamefont {A.}~\bibnamefont
  {Kubica}}, \bibinfo {author} {\bibfnamefont {A.}~\bibnamefont {Haim}},
  \bibinfo {author} {\bibfnamefont {Y.}~\bibnamefont {Vaknin}}, \bibinfo
  {author} {\bibfnamefont {H.}~\bibnamefont {Levine}}, \bibinfo {author}
  {\bibfnamefont {F.}~\bibnamefont {Brandão}},\ and\ \bibinfo {author}
  {\bibfnamefont {A.}~\bibnamefont {Retzker}},\ }\bibfield  {title} {\bibinfo
  {title} {Erasure qubits: Overcoming the {$T_1$} limit in superconducting
  circuits},\ }\bibfield  {journal} {\bibinfo  {journal} {Physical Review X}\
  }\textbf {\bibinfo {volume} {13}},\ \href
  {https://doi.org/10.1103/physrevx.13.041022} {10.1103/physrevx.13.041022}
  (\bibinfo {year} {2023})\BibitemShut {NoStop}%
\bibitem [{\citenamefont {Teoh}\ \emph {et~al.}(2023)\citenamefont {Teoh},
  \citenamefont {Winkel}, \citenamefont {Babla}, \citenamefont {Chapman},
  \citenamefont {Claes}, \citenamefont {de~Graaf}, \citenamefont {Garmon},
  \citenamefont {Kalfus}, \citenamefont {Lu}, \citenamefont {Maiti},
  \citenamefont {Sahay}, \citenamefont {Thakur}, \citenamefont {Tsunoda},
  \citenamefont {Xue}, \citenamefont {Frunzio}, \citenamefont {Girvin},
  \citenamefont {Puri},\ and\ \citenamefont {Schoelkopf}}]{Teoh_2023}%
  \BibitemOpen
  \bibfield  {author} {\bibinfo {author} {\bibfnamefont {J.~D.}\ \bibnamefont
  {Teoh}}, \bibinfo {author} {\bibfnamefont {P.}~\bibnamefont {Winkel}},
  \bibinfo {author} {\bibfnamefont {H.~K.}\ \bibnamefont {Babla}}, \bibinfo
  {author} {\bibfnamefont {B.~J.}\ \bibnamefont {Chapman}}, \bibinfo {author}
  {\bibfnamefont {J.}~\bibnamefont {Claes}}, \bibinfo {author} {\bibfnamefont
  {S.~J.}\ \bibnamefont {de~Graaf}}, \bibinfo {author} {\bibfnamefont
  {J.~W.~O.}\ \bibnamefont {Garmon}}, \bibinfo {author} {\bibfnamefont {W.~D.}\
  \bibnamefont {Kalfus}}, \bibinfo {author} {\bibfnamefont {Y.}~\bibnamefont
  {Lu}}, \bibinfo {author} {\bibfnamefont {A.}~\bibnamefont {Maiti}}, \bibinfo
  {author} {\bibfnamefont {K.}~\bibnamefont {Sahay}}, \bibinfo {author}
  {\bibfnamefont {N.}~\bibnamefont {Thakur}}, \bibinfo {author} {\bibfnamefont
  {T.}~\bibnamefont {Tsunoda}}, \bibinfo {author} {\bibfnamefont {S.~H.}\
  \bibnamefont {Xue}}, \bibinfo {author} {\bibfnamefont {L.}~\bibnamefont
  {Frunzio}}, \bibinfo {author} {\bibfnamefont {S.~M.}\ \bibnamefont {Girvin}},
  \bibinfo {author} {\bibfnamefont {S.}~\bibnamefont {Puri}},\ and\ \bibinfo
  {author} {\bibfnamefont {R.~J.}\ \bibnamefont {Schoelkopf}},\ }\bibfield
  {title} {\bibinfo {title} {Dual-rail encoding with superconducting
  cavities},\ }\bibfield  {journal} {\bibinfo  {journal} {Proceedings of the
  National Academy of Sciences}\ }\textbf {\bibinfo {volume} {120}},\ \href
  {https://doi.org/10.1073/pnas.2221736120} {10.1073/pnas.2221736120} (\bibinfo
  {year} {2023})\BibitemShut {NoStop}%
\bibitem [{\citenamefont {Levine}\ \emph {et~al.}(2024)\citenamefont {Levine},
  \citenamefont {Haim}, \citenamefont {Hung}, \citenamefont {Alidoust},
  \citenamefont {Kalaee}, \citenamefont {DeLorenzo}, \citenamefont {Wollack},
  \citenamefont {Arrangoiz-Arriola}, \citenamefont {Khalajhedayati},
  \citenamefont {Sanil}, \citenamefont {Moradinejad}, \citenamefont {Vaknin},
  \citenamefont {Kubica}, \citenamefont {Hover}, \citenamefont {Aghaeimeibodi},
  \citenamefont {Alcid}, \citenamefont {Baek}, \citenamefont {Barnett},
  \citenamefont {Bawdekar}, \citenamefont {Bienias}, \citenamefont {Carson},
  \citenamefont {Chen}, \citenamefont {Chen}, \citenamefont {Chinkezian},
  \citenamefont {Chisholm}, \citenamefont {Clifford}, \citenamefont {Cosmic},
  \citenamefont {Crisosto}, \citenamefont {Dalzell}, \citenamefont {Davis},
  \citenamefont {D’Ewart}, \citenamefont {Diez}, \citenamefont {D’Souza},
  \citenamefont {Dumitrescu}, \citenamefont {Elkhouly}, \citenamefont {Fang},
  \citenamefont {Fang}, \citenamefont {Flammia}, \citenamefont {Fling},
  \citenamefont {Garcia}, \citenamefont {Gharzai}, \citenamefont {Gorshkov},
  \citenamefont {Gray}, \citenamefont {Grimberg}, \citenamefont {Grimsmo},
  \citenamefont {Hann}, \citenamefont {He}, \citenamefont {Heidel},
  \citenamefont {Howell}, \citenamefont {Hunt}, \citenamefont {Iverson},
  \citenamefont {Jarrige}, \citenamefont {Jiang}, \citenamefont {Jones},
  \citenamefont {Karabalin}, \citenamefont {Karalekas}, \citenamefont {Keller},
  \citenamefont {Lasi}, \citenamefont {Lee}, \citenamefont {Ly}, \citenamefont
  {MacCabe}, \citenamefont {Mahuli}, \citenamefont {Marcaud}, \citenamefont
  {Matheny}, \citenamefont {McArdle}, \citenamefont {McCabe}, \citenamefont
  {Merton}, \citenamefont {Miles}, \citenamefont {Milsted}, \citenamefont
  {Mishra}, \citenamefont {Moncelsi}, \citenamefont {Naghiloo}, \citenamefont
  {Noh}, \citenamefont {Oblepias}, \citenamefont {Ortuno}, \citenamefont
  {Owens}, \citenamefont {Pagdilao}, \citenamefont {Panduro}, \citenamefont
  {Paquette}, \citenamefont {Patel}, \citenamefont {Peairs}, \citenamefont
  {Perello}, \citenamefont {Peterson}, \citenamefont {Ponte}, \citenamefont
  {Putterman}, \citenamefont {Refael}, \citenamefont {Reinhold}, \citenamefont
  {Resnick}, \citenamefont {Reyna}, \citenamefont {Rodriguez}, \citenamefont
  {Rose}, \citenamefont {Rubin}, \citenamefont {Runyan}, \citenamefont {Ryan},
  \citenamefont {Sahmoud}, \citenamefont {Scaffidi}, \citenamefont {Shah},
  \citenamefont {Siavoshi}, \citenamefont {Sivarajah}, \citenamefont
  {Skogland}, \citenamefont {Su}, \citenamefont {Swenson}, \citenamefont
  {Sylvia}, \citenamefont {Teo}, \citenamefont {Tomada}, \citenamefont
  {Torlai}, \citenamefont {Wistrom}, \citenamefont {Zhang}, \citenamefont
  {Zuk}, \citenamefont {Clerk}, \citenamefont {Brandão}, \citenamefont
  {Retzker},\ and\ \citenamefont {Painter}}]{Levine_2024}%
  \BibitemOpen
  \bibfield  {author} {\bibinfo {author} {\bibfnamefont {H.}~\bibnamefont
  {Levine}}, \bibinfo {author} {\bibfnamefont {A.}~\bibnamefont {Haim}},
  \bibinfo {author} {\bibfnamefont {J.}~\bibnamefont {Hung}}, \bibinfo {author}
  {\bibfnamefont {N.}~\bibnamefont {Alidoust}}, \bibinfo {author}
  {\bibfnamefont {M.}~\bibnamefont {Kalaee}}, \bibinfo {author} {\bibfnamefont
  {L.}~\bibnamefont {DeLorenzo}}, \bibinfo {author} {\bibfnamefont
  {E.}~\bibnamefont {Wollack}}, \bibinfo {author} {\bibfnamefont
  {P.}~\bibnamefont {Arrangoiz-Arriola}}, \bibinfo {author} {\bibfnamefont
  {A.}~\bibnamefont {Khalajhedayati}}, \bibinfo {author} {\bibfnamefont
  {R.}~\bibnamefont {Sanil}}, \bibinfo {author} {\bibfnamefont
  {H.}~\bibnamefont {Moradinejad}}, \bibinfo {author} {\bibfnamefont
  {Y.}~\bibnamefont {Vaknin}}, \bibinfo {author} {\bibfnamefont
  {A.}~\bibnamefont {Kubica}}, \bibinfo {author} {\bibfnamefont
  {D.}~\bibnamefont {Hover}}, \bibinfo {author} {\bibfnamefont
  {S.}~\bibnamefont {Aghaeimeibodi}}, \bibinfo {author} {\bibfnamefont
  {J.}~\bibnamefont {Alcid}}, \bibinfo {author} {\bibfnamefont
  {C.}~\bibnamefont {Baek}}, \bibinfo {author} {\bibfnamefont {J.}~\bibnamefont
  {Barnett}}, \bibinfo {author} {\bibfnamefont {K.}~\bibnamefont {Bawdekar}},
  \bibinfo {author} {\bibfnamefont {P.}~\bibnamefont {Bienias}}, \bibinfo
  {author} {\bibfnamefont {H.}~\bibnamefont {Carson}}, \bibinfo {author}
  {\bibfnamefont {C.}~\bibnamefont {Chen}}, \bibinfo {author} {\bibfnamefont
  {L.}~\bibnamefont {Chen}}, \bibinfo {author} {\bibfnamefont {H.}~\bibnamefont
  {Chinkezian}}, \bibinfo {author} {\bibfnamefont {E.}~\bibnamefont
  {Chisholm}}, \bibinfo {author} {\bibfnamefont {A.}~\bibnamefont {Clifford}},
  \bibinfo {author} {\bibfnamefont {R.}~\bibnamefont {Cosmic}}, \bibinfo
  {author} {\bibfnamefont {N.}~\bibnamefont {Crisosto}}, \bibinfo {author}
  {\bibfnamefont {A.}~\bibnamefont {Dalzell}}, \bibinfo {author} {\bibfnamefont
  {E.}~\bibnamefont {Davis}}, \bibinfo {author} {\bibfnamefont
  {J.}~\bibnamefont {D’Ewart}}, \bibinfo {author} {\bibfnamefont
  {S.}~\bibnamefont {Diez}}, \bibinfo {author} {\bibfnamefont {N.}~\bibnamefont
  {D’Souza}}, \bibinfo {author} {\bibfnamefont {P.}~\bibnamefont
  {Dumitrescu}}, \bibinfo {author} {\bibfnamefont {E.}~\bibnamefont
  {Elkhouly}}, \bibinfo {author} {\bibfnamefont {M.}~\bibnamefont {Fang}},
  \bibinfo {author} {\bibfnamefont {Y.}~\bibnamefont {Fang}}, \bibinfo {author}
  {\bibfnamefont {S.}~\bibnamefont {Flammia}}, \bibinfo {author} {\bibfnamefont
  {M.}~\bibnamefont {Fling}}, \bibinfo {author} {\bibfnamefont
  {G.}~\bibnamefont {Garcia}}, \bibinfo {author} {\bibfnamefont
  {M.}~\bibnamefont {Gharzai}}, \bibinfo {author} {\bibfnamefont
  {A.}~\bibnamefont {Gorshkov}}, \bibinfo {author} {\bibfnamefont
  {M.}~\bibnamefont {Gray}}, \bibinfo {author} {\bibfnamefont {S.}~\bibnamefont
  {Grimberg}}, \bibinfo {author} {\bibfnamefont {A.}~\bibnamefont {Grimsmo}},
  \bibinfo {author} {\bibfnamefont {C.}~\bibnamefont {Hann}}, \bibinfo {author}
  {\bibfnamefont {Y.}~\bibnamefont {He}}, \bibinfo {author} {\bibfnamefont
  {S.}~\bibnamefont {Heidel}}, \bibinfo {author} {\bibfnamefont
  {S.}~\bibnamefont {Howell}}, \bibinfo {author} {\bibfnamefont
  {M.}~\bibnamefont {Hunt}}, \bibinfo {author} {\bibfnamefont {J.}~\bibnamefont
  {Iverson}}, \bibinfo {author} {\bibfnamefont {I.}~\bibnamefont {Jarrige}},
  \bibinfo {author} {\bibfnamefont {L.}~\bibnamefont {Jiang}}, \bibinfo
  {author} {\bibfnamefont {W.}~\bibnamefont {Jones}}, \bibinfo {author}
  {\bibfnamefont {R.}~\bibnamefont {Karabalin}}, \bibinfo {author}
  {\bibfnamefont {P.}~\bibnamefont {Karalekas}}, \bibinfo {author}
  {\bibfnamefont {A.}~\bibnamefont {Keller}}, \bibinfo {author} {\bibfnamefont
  {D.}~\bibnamefont {Lasi}}, \bibinfo {author} {\bibfnamefont {M.}~\bibnamefont
  {Lee}}, \bibinfo {author} {\bibfnamefont {V.}~\bibnamefont {Ly}}, \bibinfo
  {author} {\bibfnamefont {G.}~\bibnamefont {MacCabe}}, \bibinfo {author}
  {\bibfnamefont {N.}~\bibnamefont {Mahuli}}, \bibinfo {author} {\bibfnamefont
  {G.}~\bibnamefont {Marcaud}}, \bibinfo {author} {\bibfnamefont
  {M.}~\bibnamefont {Matheny}}, \bibinfo {author} {\bibfnamefont
  {S.}~\bibnamefont {McArdle}}, \bibinfo {author} {\bibfnamefont
  {G.}~\bibnamefont {McCabe}}, \bibinfo {author} {\bibfnamefont
  {G.}~\bibnamefont {Merton}}, \bibinfo {author} {\bibfnamefont
  {C.}~\bibnamefont {Miles}}, \bibinfo {author} {\bibfnamefont
  {A.}~\bibnamefont {Milsted}}, \bibinfo {author} {\bibfnamefont
  {A.}~\bibnamefont {Mishra}}, \bibinfo {author} {\bibfnamefont
  {L.}~\bibnamefont {Moncelsi}}, \bibinfo {author} {\bibfnamefont
  {M.}~\bibnamefont {Naghiloo}}, \bibinfo {author} {\bibfnamefont
  {K.}~\bibnamefont {Noh}}, \bibinfo {author} {\bibfnamefont {E.}~\bibnamefont
  {Oblepias}}, \bibinfo {author} {\bibfnamefont {G.}~\bibnamefont {Ortuno}},
  \bibinfo {author} {\bibfnamefont {J.}~\bibnamefont {Owens}}, \bibinfo
  {author} {\bibfnamefont {J.}~\bibnamefont {Pagdilao}}, \bibinfo {author}
  {\bibfnamefont {A.}~\bibnamefont {Panduro}}, \bibinfo {author} {\bibfnamefont
  {J.-P.}\ \bibnamefont {Paquette}}, \bibinfo {author} {\bibfnamefont
  {R.}~\bibnamefont {Patel}}, \bibinfo {author} {\bibfnamefont
  {G.}~\bibnamefont {Peairs}}, \bibinfo {author} {\bibfnamefont
  {D.}~\bibnamefont {Perello}}, \bibinfo {author} {\bibfnamefont
  {E.}~\bibnamefont {Peterson}}, \bibinfo {author} {\bibfnamefont
  {S.}~\bibnamefont {Ponte}}, \bibinfo {author} {\bibfnamefont
  {H.}~\bibnamefont {Putterman}}, \bibinfo {author} {\bibfnamefont
  {G.}~\bibnamefont {Refael}}, \bibinfo {author} {\bibfnamefont
  {P.}~\bibnamefont {Reinhold}}, \bibinfo {author} {\bibfnamefont
  {R.}~\bibnamefont {Resnick}}, \bibinfo {author} {\bibfnamefont
  {O.}~\bibnamefont {Reyna}}, \bibinfo {author} {\bibfnamefont
  {R.}~\bibnamefont {Rodriguez}}, \bibinfo {author} {\bibfnamefont
  {J.}~\bibnamefont {Rose}}, \bibinfo {author} {\bibfnamefont {A.}~\bibnamefont
  {Rubin}}, \bibinfo {author} {\bibfnamefont {M.}~\bibnamefont {Runyan}},
  \bibinfo {author} {\bibfnamefont {C.}~\bibnamefont {Ryan}}, \bibinfo {author}
  {\bibfnamefont {A.}~\bibnamefont {Sahmoud}}, \bibinfo {author} {\bibfnamefont
  {T.}~\bibnamefont {Scaffidi}}, \bibinfo {author} {\bibfnamefont
  {B.}~\bibnamefont {Shah}}, \bibinfo {author} {\bibfnamefont {S.}~\bibnamefont
  {Siavoshi}}, \bibinfo {author} {\bibfnamefont {P.}~\bibnamefont {Sivarajah}},
  \bibinfo {author} {\bibfnamefont {T.}~\bibnamefont {Skogland}}, \bibinfo
  {author} {\bibfnamefont {C.-J.}\ \bibnamefont {Su}}, \bibinfo {author}
  {\bibfnamefont {L.}~\bibnamefont {Swenson}}, \bibinfo {author} {\bibfnamefont
  {J.}~\bibnamefont {Sylvia}}, \bibinfo {author} {\bibfnamefont
  {S.}~\bibnamefont {Teo}}, \bibinfo {author} {\bibfnamefont {A.}~\bibnamefont
  {Tomada}}, \bibinfo {author} {\bibfnamefont {G.}~\bibnamefont {Torlai}},
  \bibinfo {author} {\bibfnamefont {M.}~\bibnamefont {Wistrom}}, \bibinfo
  {author} {\bibfnamefont {K.}~\bibnamefont {Zhang}}, \bibinfo {author}
  {\bibfnamefont {I.}~\bibnamefont {Zuk}}, \bibinfo {author} {\bibfnamefont
  {A.}~\bibnamefont {Clerk}}, \bibinfo {author} {\bibfnamefont
  {F.}~\bibnamefont {Brandão}}, \bibinfo {author} {\bibfnamefont
  {A.}~\bibnamefont {Retzker}},\ and\ \bibinfo {author} {\bibfnamefont
  {O.}~\bibnamefont {Painter}},\ }\bibfield  {title} {\bibinfo {title}
  {Demonstrating a long-coherence dual-rail erasure qubit using tunable
  transmons},\ }\bibfield  {journal} {\bibinfo  {journal} {Physical Review X}\
  }\textbf {\bibinfo {volume} {14}},\ \href
  {https://doi.org/10.1103/physrevx.14.011051} {10.1103/physrevx.14.011051}
  (\bibinfo {year} {2024})\BibitemShut {NoStop}%
\bibitem [{\citenamefont {Chou}\ \emph {et~al.}(2024)\citenamefont {Chou} \emph
  {et~al.}}]{Chou_2024}%
  \BibitemOpen
  \bibfield  {author} {\bibinfo {author} {\bibfnamefont {K.~S.}\ \bibnamefont
  {Chou}} \emph {et~al.},\ }\bibfield  {title} {\bibinfo {title} {A
  superconducting dual-rail cavity qubit with erasure-detected logical
  measurements},\ }\href {https://doi.org/10.1038/s41567-024-02539-4}
  {\bibfield  {journal} {\bibinfo  {journal} {Nat. Phys.}\ }\textbf {\bibinfo
  {volume} {20}},\ \bibinfo {pages} {1454} (\bibinfo {year}
  {2024})}\BibitemShut {NoStop}%
\bibitem [{\citenamefont {Baranes}\ \emph {et~al.}(2026)\citenamefont
  {Baranes}, \citenamefont {Cain}, \citenamefont {Ataides}, \citenamefont
  {Bluvstein}, \citenamefont {Sinclair}, \citenamefont {Vuletić},
  \citenamefont {Zhou},\ and\ \citenamefont {Lukin}}]{Baranes_2026}%
  \BibitemOpen
  \bibfield  {author} {\bibinfo {author} {\bibfnamefont {G.}~\bibnamefont
  {Baranes}}, \bibinfo {author} {\bibfnamefont {M.}~\bibnamefont {Cain}},
  \bibinfo {author} {\bibfnamefont {J.~P.~B.}\ \bibnamefont {Ataides}},
  \bibinfo {author} {\bibfnamefont {D.}~\bibnamefont {Bluvstein}}, \bibinfo
  {author} {\bibfnamefont {J.}~\bibnamefont {Sinclair}}, \bibinfo {author}
  {\bibfnamefont {V.}~\bibnamefont {Vuletić}}, \bibinfo {author}
  {\bibfnamefont {H.}~\bibnamefont {Zhou}},\ and\ \bibinfo {author}
  {\bibfnamefont {M.~D.}\ \bibnamefont {Lukin}},\ }\bibfield  {title} {\bibinfo
  {title} {Leveraging qubit loss detection in fault-tolerant quantum
  algorithms},\ }\bibfield  {journal} {\bibinfo  {journal} {Physical Review X}\
  }\textbf {\bibinfo {volume} {16}},\ \href {https://doi.org/10.1103/ycwc-3myc}
  {10.1103/ycwc-3myc} (\bibinfo {year} {2026})\BibitemShut {NoStop}%
\bibitem [{\citenamefont {Pryadko}\ \emph {et~al.}(2022)\citenamefont
  {Pryadko}, \citenamefont {Shabashov},\ and\ \citenamefont
  {Kozin}}]{Pryadko_2022}%
  \BibitemOpen
  \bibfield  {author} {\bibinfo {author} {\bibfnamefont {L.~P.}\ \bibnamefont
  {Pryadko}}, \bibinfo {author} {\bibfnamefont {V.~A.}\ \bibnamefont
  {Shabashov}},\ and\ \bibinfo {author} {\bibfnamefont {V.~K.}\ \bibnamefont
  {Kozin}},\ }\bibfield  {title} {\bibinfo {title} {Qdistrnd: A gap package for
  computing the distance of quantum error-correcting codes},\ }\href
  {https://doi.org/10.21105/joss.04120} {\bibfield  {journal} {\bibinfo
  {journal} {Journal of Open Source Software}\ }\textbf {\bibinfo {volume}
  {7}},\ \bibinfo {pages} {4120} (\bibinfo {year} {2022})}\BibitemShut
  {NoStop}%
\bibitem [{\citenamefont {Müller}\ \emph {et~al.}(2025)\citenamefont
  {Müller}, \citenamefont {Alexander}, \citenamefont {Beverland},
  \citenamefont {Bühler}, \citenamefont {Johnson}, \citenamefont {Maurer},\
  and\ \citenamefont {Vandeth}}]{Mueller_2025}%
  \BibitemOpen
  \bibfield  {author} {\bibinfo {author} {\bibfnamefont {T.}~\bibnamefont
  {Müller}}, \bibinfo {author} {\bibfnamefont {T.}~\bibnamefont {Alexander}},
  \bibinfo {author} {\bibfnamefont {M.~E.}\ \bibnamefont {Beverland}}, \bibinfo
  {author} {\bibfnamefont {M.}~\bibnamefont {Bühler}}, \bibinfo {author}
  {\bibfnamefont {B.~R.}\ \bibnamefont {Johnson}}, \bibinfo {author}
  {\bibfnamefont {T.}~\bibnamefont {Maurer}},\ and\ \bibinfo {author}
  {\bibfnamefont {D.}~\bibnamefont {Vandeth}},\ }\href
  {https://arxiv.org/abs/2506.01779} {\bibinfo {title} {Improved belief
  propagation is sufficient for real-time decoding of quantum memory}}
  (\bibinfo {year} {2025}),\ \Eprint {https://arxiv.org/abs/2506.01779}
  {arXiv:2506.01779 [quant-ph]} \BibitemShut {NoStop}%
\bibitem [{\citenamefont {Maan}\ \emph {et~al.}(2026)\citenamefont {Maan},
  \citenamefont {Garcia~Herrero}, \citenamefont {Paler},\ and\ \citenamefont
  {Savin}}]{Maan_2026}%
  \BibitemOpen
  \bibfield  {author} {\bibinfo {author} {\bibfnamefont {A.~S.}\ \bibnamefont
  {Maan}}, \bibinfo {author} {\bibfnamefont {F.~M.}\ \bibnamefont
  {Garcia~Herrero}}, \bibinfo {author} {\bibfnamefont {A.}~\bibnamefont
  {Paler}},\ and\ \bibinfo {author} {\bibfnamefont {V.}~\bibnamefont {Savin}},\
  }\bibfield  {title} {\bibinfo {title} {Decoding correlated errors in quantum
  ldpc codes},\ }\bibfield  {journal} {\bibinfo  {journal} {Nature
  Communications}\ }\textbf {\bibinfo {volume} {17}},\ \href
  {https://doi.org/10.1038/s41467-026-70556-3} {10.1038/s41467-026-70556-3}
  (\bibinfo {year} {2026})\BibitemShut {NoStop}%
\end{thebibliography}%

\section{Methods}
\subsection{Code search}
For each target weight $w$ we fix $\ell$, $J$ and $m$, which set the code length and rate, and draw pairs of polynomials $A$ and $B$ at random, each with $w/2$ distinct terms. From every pair, we build the check matrices of Eq.~\eqref{eq:HXHZ} explicitly as sparse binary matrices and compute $k$ by Gaussian elimination over $\mathbb{F}_2$. Terms are drawn differently depending on the target hardware. For superconducting layouts, all but two terms of each polynomial are drawn from a small neighborhood of the origin, namely shifts $(a,b)$ within a short distance of the origin on the torus, which we varied between codes, while the remaining two are drawn freely. Each stabilizer then consists of a compact cluster plus four long-range rungs, two from each polynomial. For atomic layouts we impose no restriction on the terms, because the reach of a code turned out to depend strongly on how it is embedded, which made any locality filter at this stage unreliable. Instead, the reach is set afterwards by the layout optimization.

Candidate codes are filtered in order of increasing cost. We first discard codes whose rate falls outside a target window, and codes whose check matrices contain two equal columns or two pairs of columns with equal sums, which correspond to undetectable errors of weight two and four. The remaining candidates receive an upper bound on the distance from a randomized information-set search~\cite{Pryadko_2022}, taken as the minimum over runs with independent seeds, and we keep those with the highest bound. In part of the runs, for even $\ell$ and $J$, the best candidates were also punctured symmetrically, with patterns invariant under the shift $i\to i+\ell/2$, and their bound recomputed. We drew one to a few hundred pairs per choice of parameters and ran the randomized search for one to a few hundred iterations per seed. Finally, since we devoted most of our search budget to $w=10$ and $12$, and at $w=16$ and $18$ only aimed at exhibiting codes at the cap, a dedicated search at high weight may reveal compact codes that saturate $d=w$ at rate $1/2$, as the $[[672,336,12]]$ code of Ref.~\cite{yang2026designercodesgalacompact} does at $w=12$.

\subsection{Exact distance certification}
The exact distance certification that we used in this work relies on the Tanner graph of the code, i.e. the bipartite graph that connects each stabilizer to the qubits it acts on. A minimum-weight logical operator is first connected on this graph. If its qubits split into two groups that no stabilizer touches together, each group is undetectable on its own, and one of them would be a lighter logical operator. It is therefore enough to enumerate all connected undetectable errors of weight up to $d-1$, separately for $X$- and $Z$-type errors, and to check that none of them is a logical operator. The enumeration starts from one qubit, whose position is fixed up to the translation symmetry along $j$, and grows the error one qubit at a time from a stabilizer that the current error violates. The last three qubits are completed by a table lookup. Together with $d\le w$, this proves $d=w$. For codes below the cap, an explicit logical operator of weight $d$ gives the matching upper bound. 

\subsection{Code catalogue}
\label{sec:catalogue}
Table~\ref{tab:catalogue} lists every code of this work alongside its generators for reproducibility. Qubits in each half carry labels $(i,j)\in\mathbb{Z}_\ell\times\mathbb{Z}_m$, and a monomial $x^ay^b$ stands for the permutation $(i,j)\to(i+a,j+b)$, so that the polynomials $A$ and $B$ of the table define the check matrices through Eq.~\eqref{eq:HXHZ}. Of their rows, which carry the same labels, only those with first label $i$ in the listed set of kept rows are measured, the same for $X$- and $Z$-type stabilizers. For every code we verified that $H_XH_Z^{\top}=0$, that every qubit is acted on by at least one kept stabilizer of each type, and that the ranks of $H_X$ and $H_Z$ give the listed $k$. All distances are certified exactly with the method described above, except those of the two $w=18$ codes at rate $1/3$, $[[300,100]]$ and $[[342,114]]$. For these two codes, the enumeration up to weight $16$ proves $d\ge17$, which together with the cap $d\le18$ places their distance at $17$ or $18$.

The kept stabilizers are independent, so that $k=n-2Jm$, for all codes except $[[90,40,6]]$, $[[170,72,8]]$, $[[220,92,8]]$, $[[80,44,5]]$ and $[[176,92,7]]$. In each of these, two kept stabilizers of each type are products of the others, so that $k=n-2Jm+4$. Since we still measure all kept stabilizers, these codes use $2Jm=n-k+4$ ancillas, and the redundant measurements provide additional detectors. Every code is ZX-dual, since exchanging the two halves while sending each label $(i,j)$ to $(s-i,-j)$ maps every kept $Z$-type stabilizer onto a kept $X$-type one, with $s=J-1$ for contiguous puncturing and $s=1$ and $s=2$ for the symmetric patterns $\{0,1,3,4\}$ and $\{0,1,2,4,5,6\}$, as for the codes of Ref.~\cite{yang2026designercodesgalacompact} with a trivial non-abelian factor. As a consequence, the number of four-cycles $t_4$ is the same for $X$- and $Z$-type stabilizers in every code.

The translations of the torus that preserve the punctured code are automorphisms. With contiguous puncturing, these are the $m$ translations along $j$, while a symmetric puncturing, whose kept rows repeat along $i$, also preserves the translations along $i$ that map them onto themselves. Since the number of repetitions must divide both $\ell$ and $J$, symmetric puncturing is not available for $[[90,40,6]]$, $[[170,72,8]]$ and $[[154,44,10]]$, whose $\ell$ is prime, nor for $[[368,138,12]]$, whose $J=5$ has no common factor with $\ell=8$. Where it is available, it can give a different code from contiguous puncturing. For $[[204,68,10]]$, keeping the rows $i\in\{0,1,3,4\}$ out of $\ell=6$ preserves the translation $i\to i+3$ and thus doubles the number of automorphisms to $2m$, and we report this version since its distance is the one we certified exactly. For $[[160,40,10]]$, keeping the rows $0,1,2,4,5,6$ instead of $0,\dots,5$ preserves $d=10$ and doubles the number of automorphisms to $20$, at the price of one unit of circuit distance and a logical error rate about $1.25$ times higher, which is why the main text uses the contiguous version. For $[[272,70,12]]$, the symmetric pattern raises $k$ to $72$ at an equal, certified distance $d=12$, whereas for $[[500,200,11]]$ it lowers the distance. For the remaining codes we report the contiguous versions, which are the ones we certified.

\subsection{Additional codes}
\label{sec:additional}
We list three further codes at weight $10$ and $12$ because they show how the choice of $J$, $m$ and girth shapes the codes of the main text. $[[144,36,12]]$ reaches the cap with $m=9$, below the weight, because it keeps $J=6$ of its $\ell=8$ rows, and it is the smallest code with $d=12$ that we found. $[[220,92,8]]$, which keeps only $J=3$ of its $\ell=5$ rows, stays below the cap like $[[90,40,6]]$ and $[[170,72,8]]$, even though its $m=22$ is more than twice the weight. $[[228,76,12]]$ reaches the cap at rate $1/3$ with fewer qubits than $[[306,102,12]]$, but with girth $4$ and $266$ four-cycles per stabilizer type, so that we preferred the girth-$6$ code for the main text.

The codes at rate $\ge1/2$ show what happens when the rate is pushed beyond $3/7$. Found by searches without locality constraints, they have distances that grow with the block length, from $d=5$ at $n=80$ to $d=7$ at $n=176$ and $d=10$ at $n=544$ for $w=16$, but stay far below the weight. In our searches, raising the rate from $3/7$ to $1/2$ at $w=16$ thus lowers the certified distance from $16$, for $[[476,204,16]]$, to $10$, for $[[544,272,10]]$. Since these searches imposed no locality, this drop is not caused by the layout constraints of the main text, although abelian codes at the cap exist at rate $1/2$ for larger blocks, such as the $[[672,336,12]]$ code of Ref.~\cite{yang2026designercodesgalacompact}.

Finally, we list two compact $w=18$ codes at rate $1/3$, $[[300,100,\ge17]]$ and $[[342,114,\ge17]]$, whose distance lies at or just below the cap. Their many four-cycles, $1775$ and $1235$ per stabilizer type, make the enumeration of connected errors much slower than for the other codes, and we certified them to $d\ge17$, which together with the cap places their distance at $17$ or $18$.

\providecommand{\polycell}[1]{\parbox[t]{0.3\textwidth}{\medmuskip=4mu plus 2mu\raggedright\strut#1\strut}}
\providecommand{\seqcell}[1]{\parbox[t]{0.78\textwidth}{\raggedright\strut#1\strut}}

\begin{table*}[t!]
\centering\footnotesize\renewcommand{\arraystretch}{1.15}
\begin{tabular*}{\textwidth}{@{}l@{\extracolsep{\fill}}rrlllr@{}}
\toprule\midrule
Code & $\ell$ & $m$ & Kept rows & \polycell{$A$} & \polycell{$B$} & $t_4$ \\
\midrule
\multicolumn{7}{@{}l}{\emph{Bounded-disk codes (Table~\ref{tab:atoms})}}\\
$[[90,40,6]]$ & $5$ & $9$ & $0$--$2$ & \polycell{$y+xy^{4}+x^{2}y^{2}+x^{3}y^{2}+x^{4}y^{4}$} & \polycell{$1+xy^{2}+x^{2}y+x^{3}y^{5}+x^{4}y^{4}$} & $63$ \\
$[[170,72,8]]$ & $5$ & $17$ & $0$--$2$ & \polycell{$y^{12}+x+x^{2}y+x^{3}y^{10}+x^{4}y^{14}$} & \polycell{$y^{11}+xy^{2}+x^{2}y^{12}+x^{3}y^{14}+x^{4}y^{11}$} & $0$ \\
$[[154,44,10]]$ & $7$ & $11$ & $0$--$4$ & \polycell{$y^{9}+xy^{2}+x^{2}y^{4}+x^{3}y^{2}+x^{6}y^{4}$} & \polycell{$y^{8}+xy^{4}+x^{3}+x^{4}y+x^{6}y^{5}$} & $0$ \\
$[[160,40,10]]$ & $8$ & $10$ & $0$--$5$ & \polycell{$y^{9}+xy^{3}+x^{2}y^{3}+x^{3}y^{5}+x^{4}y$} & \polycell{$y^{6}+xy+x^{2}y^{2}+x^{3}+x^{4}y^{3}$} & $0$ \\
$[[270,90,10]]$ & $9$ & $15$ & $0$--$5$ & \polycell{$y^{5}+x^{3}y^{8}+x^{4}y^{12}+x^{5}y^{4}+x^{7}y^{2}$} & \polycell{$y^{14}+xy^{4}+x^{3}y^{3}+x^{5}y^{4}+x^{6}$} & $0$ \\
$[[306,102,12]]$ & $9$ & $17$ & $0$--$5$ & \polycell{$y^{12}+x+x^{2}y^{9}+x^{5}y^{8}+x^{6}y^{2}+x^{8}y^{5}$} & \polycell{$y^{16}+x^{2}y^{15}+x^{3}y^{8}+x^{4}y^{11}+x^{5}y^{15}+x^{8}y^{3}$} & $0$ \\
$[[368,138,12]]$ & $8$ & $23$ & $0$--$4$ & \polycell{$xy^{16}+x^{2}y^{15}+x^{3}y^{10}+x^{4}+x^{5}y^{19}+x^{7}y^{16}$} & \polycell{$y^{7}+x^{2}y^{22}+x^{3}y^{20}+x^{4}y^{9}+x^{5}y^{10}+x^{7}y^{5}$} & $0$ \\
$[[476,204,16]]$ & $14$ & $17$ & $0$--$7$ & \polycell{$y^{3}+x+x^{4}y^{15}+x^{6}y^{12}+x^{11}y^{4}+x^{11}y^{6}+x^{12}y^{14}+x^{13}y^{4}$} & \polycell{$xy^{8}+x^{4}y^{16}+x^{6}y^{7}+x^{7}y^{4}+x^{9}y^{9}+x^{12}y^{8}+x^{13}y^{8}+x^{13}y^{13}$} & $493$ \\
$[[532,228,18]]$ & $14$ & $19$ & $0$--$7$ & \polycell{$y^{4}+y^{13}+y^{16}+xy^{5}+x^{3}y^{4}+x^{6}y^{11}+x^{7}+x^{10}y^{2}+x^{13}y^{7}$} & \polycell{$xy^{7}+x^{2}y^{8}+x^{3}y^{2}+x^{4}y^{16}+x^{6}y^{12}+x^{10}y^{16}+x^{10}y^{18}+x^{11}y^{17}+x^{12}y^{14}$} & $1539$ \\
$[[588,252,18]]$ & $14$ & $21$ & $0$--$7$ & \polycell{$xy^{6}+x^{2}y^{9}+x^{2}y^{14}+x^{5}y^{20}+x^{7}y^{9}+x^{7}y^{17}+x^{8}y^{2}+x^{9}y^{15}+x^{10}y^{9}$} & \polycell{$xy+x^{2}y+x^{2}y^{12}+x^{3}y^{14}+x^{3}y^{15}+x^{4}y^{6}+x^{8}y^{11}+x^{10}y^{7}+x^{10}y^{10}$} & $924$ \\
\midrule
\multicolumn{7}{@{}l}{\emph{Cluster-and-rung codes (Table~\ref{tab:supercond})}}\\
$[[276,92,10]]$ & $6$ & $23$ & $0$--$3$ & \polycell{$y^{21}+xy^{16}+x^{4}y^{17}+x^{4}y^{22}+x^{5}y^{2}$} & \polycell{$y^{22}+xy^{22}+x^{3}y^{4}+x^{3}y^{7}+x^{4}y$} & $0$ \\
$[[204,68,10]]$ & $6$ & $17$ & $0,1,3,4$ & \polycell{$y^{16}+xy+xy^{16}+x^{2}y^{14}+x^{5}+x^{5}y^{8}$} & \polycell{$y^{10}+y^{16}+x+xy^{16}+x^{3}y^{2}+x^{5}y^{16}$} & $204$ \\
$[[500,200,11]]$ & $10$ & $25$ & $0$--$5$ & \polycell{$y+xy+xy^{24}+x^{3}+x^{7}y^{8}+x^{9}y^{24}$} & \polycell{$y^{24}+x+xy^{24}+x^{4}y^{9}+x^{6}y^{20}+x^{9}y^{24}$} & $575$ \\
$[[252,84,12]]$ & $6$ & $21$ & $0$--$3$ & \polycell{$y+y^{13}+xy+xy^{20}+x^{3}y^{6}+x^{5}$} & \polycell{$y+x+xy+x^{2}y^{9}+x^{3}y^{8}+x^{5}y^{20}$} & $357$ \\
$[[408,136,16]]$ & $12$ & $17$ & $0$--$7$ & \polycell{$y+y^{2}+x+x^{2}+x^{3}y^{10}+x^{5}y^{15}+x^{11}+x^{11}y^{16}$} & \polycell{$y^{2}+y^{15}+y^{16}+x+xy+x^{4}y^{12}+x^{9}y^{9}+x^{10}$} & $2516$ \\
\midrule
\multicolumn{7}{@{}l}{\emph{Symmetric puncturing}}\\
$[[160,40,10]]$ & $8$ & $10$ & $0,1,2,4,5,6$ & \polycell{$y^{9}+xy^{3}+x^{2}y^{3}+x^{3}y^{5}+x^{4}y$} & \polycell{$y^{6}+xy+x^{2}y^{2}+x^{3}+x^{4}y^{3}$} & $0$ \\
$[[272,70,12]]$ & $8$ & $17$ & $0$--$5$ & \polycell{$x^{3}y^{5}+x^{3}y^{8}+x^{4}y^{15}+x^{5}y+x^{6}y^{4}+x^{7}y^{13}$} & \polycell{$y^{10}+x^{2}y+x^{2}y^{2}+x^{3}+x^{4}y^{4}+x^{7}y^{16}$} & $85$ \\
$[[272,72,12]]$ & $8$ & $17$ & $0,1,2,4,5,6$ & \polycell{$x^{3}y^{5}+x^{3}y^{8}+x^{4}y^{15}+x^{5}y+x^{6}y^{4}+x^{7}y^{13}$} & \polycell{$y^{10}+x^{2}y+x^{2}y^{2}+x^{3}+x^{4}y^{4}+x^{7}y^{16}$} & $68$ \\
\midrule
\multicolumn{7}{@{}l}{\emph{Further codes mentioned in the text}}\\
$[[144,36,12]]$ & $8$ & $9$ & $0$--$5$ & \polycell{$x+x^{2}y^{4}+x^{2}y^{6}+x^{4}y^{4}+x^{5}+x^{6}y$} & \polycell{$y^{7}+xy^{3}+xy^{8}+x^{3}y^{8}+x^{6}y^{5}+x^{7}y$} & $387$ \\
$[[220,92,8]]$ & $5$ & $22$ & $0$--$2$ & \polycell{$y^{7}+xy^{12}+x^{2}y^{7}+x^{3}+x^{4}y^{4}$} & \polycell{$y^{19}+xy^{15}+x^{2}y^{3}+x^{3}y^{10}+x^{4}y^{19}$} & $0$ \\
$[[228,76,12]]$ & $6$ & $19$ & $0$--$3$ & \polycell{$y^{6}+y^{9}+xy^{3}+x^{2}y^{3}+x^{3}y^{10}+x^{3}y^{16}$} & \polycell{$y^{2}+xy^{5}+xy^{6}+x^{2}y^{11}+x^{5}y+x^{5}y^{18}$} & $266$ \\
\midrule
\multicolumn{7}{@{}l}{\emph{Codes at rate $\ge1/2$, below the cap}}\\
$[[80,44,5]]$ & $4$ & $10$ & $0$--$1$ & \polycell{$y^{4}+y^{6}+xy^{5}+xy^{8}+x^{2}y^{2}+x^{2}y^{8}+x^{3}y^{3}+x^{3}y^{6}$} & \polycell{$1+y^{5}+x+xy^{2}+x^{2}y^{4}+x^{2}y^{8}+x^{3}y^{6}+x^{3}y^{8}$} & $570$ \\
$[[176,92,7]]$ & $4$ & $22$ & $0$--$1$ & \polycell{$1+y^{18}+xy^{4}+xy^{21}+x^{2}y+x^{2}y^{17}+x^{3}y^{6}+x^{3}y^{9}$} & \polycell{$y^{3}+y^{7}+x+xy^{2}+x^{2}y^{2}+x^{2}y^{17}+x^{3}y^{2}+x^{3}y^{15}$} & $308$ \\
$[[224,112,7]]$ & $8$ & $14$ & $0$--$3$ & \polycell{$y^{4}+xy^{2}+x^{2}y^{7}+x^{3}y^{9}+x^{4}y^{5}+x^{5}y^{8}+x^{6}y$} & \polycell{$y^{9}+xy^{9}+x^{2}y^{3}+x^{3}y^{4}+x^{4}y^{8}+x^{5}y^{5}+x^{6}y^{11}$} & $126$ \\
$[[544,272,10]]$ & $16$ & $17$ & $0$--$7$ & \polycell{$x^{2}y^{5}+x^{4}y^{13}+x^{8}y^{2}+x^{10}y+x^{10}y^{5}+x^{12}y+x^{13}y^{5}+x^{13}y^{7}$} & \polycell{$xy+x^{4}y^{8}+x^{5}y^{3}+x^{6}y^{13}+x^{9}y^{5}+x^{11}y^{2}+x^{12}y^{8}+x^{14}y^{10}$} & $357$ \\
\midrule
\multicolumn{7}{@{}l}{\emph{Codes with $d\ge17$ only}}\\
$[[300,100,\ge17]]$ & $6$ & $25$ & $0$--$3$ & \polycell{$y^{8}+y^{24}+xy+xy^{4}+xy^{7}+x^{3}y^{3}+x^{4}y^{18}+x^{5}y^{17}+x^{5}y^{23}$} & \polycell{$y^{20}+xy^{5}+xy^{8}+x^{3}+x^{3}y^{15}+x^{3}y^{23}+x^{4}y^{15}+x^{4}y^{16}+x^{4}y^{20}$} & $1775$ \\
$[[342,114,\ge17]]$ & $9$ & $19$ & $0$--$5$ & \polycell{$y^{2}+y^{18}+xy^{13}+x^{4}+x^{5}y^{12}+x^{6}+x^{7}+x^{8}y^{2}+x^{8}y^{17}$} & \polycell{$y^{11}+x^{2}y^{14}+x^{2}y^{15}+x^{4}y^{2}+x^{5}y^{12}+x^{5}y^{14}+x^{6}y^{3}+x^{7}y^{3}+x^{7}y^{6}$} & $1235$ \\
\midrule\bottomrule
\end{tabular*}
\caption{Parameters of all codes of this work. The kept rows are the values of $i$ whose stabilizers are measured, and $t_4$ is the number of four-cycles among the stabilizers of each type.}
\label{tab:catalogue}
\end{table*}

\subsection{Syndrome-extraction circuits}
\label{sec:circuits}
Each round measures all kept stabilizers, each with its own ancilla, which is reset and measured directly in the $X$ or $Z$ basis, so that no single-qubit gates are needed in our simulations. The two-qubit gates are grouped into $2w$ layers, each of which applies one term of $A$ or $B$ to all kept stabilizers of one type. We denote by $X_A(a,b)$ the layer in which every $X$ ancilla at $(i,j)$ acts on the data qubit at $(i+a,j+b)$ in the first half, by $X_B(c,d)$ the layer in which it acts on the data qubit at $(i+c,j+d)$ in the second half, and by $Z_B(c,d)$ and $Z_A(a,b)$ the layers in which every $Z$ ancilla at $(i,j)$ is acted on by the data qubits at $(i-c,j-d)$ in the first half and at $(i-a,j-b)$ in the second half, following Eq.~\eqref{eq:HXHZ} with indices modulo $\ell$ and $m$. The $X$ ancillas control CNOT gates on the data qubits, and the data qubits control CNOT gates on the $Z$ ancillas. A schedule fixes the order of these layers and of the resets $R_X$, $R_Z$ and measurements $M_X$, $M_Z$ of the ancillas, and with it how $X$- and $Z$-type gates interleave. The same schedule is repeated in every round, with the data qubits prepared before the first round and measured after the last, and Table~\ref{tab:schedules} lists the schedules of all simulated circuits. Since an interleaved schedule is valid only if every detector remains deterministic in the absence of noise, the schedule search rejects candidates that violate this condition, and the simulator checks it again for every circuit.

We estimate the circuit distance with a randomized information-set search based on belief propagation with ordered-statistics post-processing~\cite{bhardwaj2026highrateqldpcprocessors}, applied to the detector error model of a two-round experiment that includes gate, reset and measurement faults, separately for each memory basis. The search runs twice per basis, once on the full error model and once on the model restricted to two-qubit-gate faults, whose smaller search space makes rare low-weight failures easier to find. Since every failure of the restricted model is also one of the full circuit, we report the minimum of the two, and since every logical failure found is verified, the result is an upper bound on the circuit distance.

Schedules are ranked first by their circuit distance, minimized over the two bases, then by the number of distinct minimum-weight failure mechanisms found by the search, and, among the final candidates, by a short simulation of the logical error rate at fixed $p$. We search with a local annealing algorithm, in which each move either swaps two layers of the same stabilizer type or moves one layer, reset or measurement to another position, thereby changing the interleaving. A move that raises the distance is always accepted, as is one that keeps the distance and lowers the number of minimum-weight mechanisms, while one that raises this number is accepted with a Metropolis probability at a temperature that decreases linearly to zero. Candidates are screened with $2\times10^4$ trials of the distance search per basis, each new best schedule is checked again with $10^6$ trials, and the best schedule of each run is certified with $10^7$ trials per basis. Among the certified runs we kept, for each code, the schedule with the fewest minimum-weight mechanisms or the lowest simulated logical error rate. All selected schedules interleave $X$- and $Z$-type gates, except those of $[[476,204,16]]$.

\begin{table*}[t!]
\centering\footnotesize\renewcommand{\arraystretch}{1.25}
\begin{tabular*}{\textwidth}{@{}l@{\extracolsep{\fill}}l@{}}
\toprule\midrule
Circuit & \seqcell{Sequence of resets, layers and measurements in one round} \\
\midrule
$[[90,40,6]]$ & \seqcell{$R_X$ $R_Z$ $X_A(4,4)$ $X_A(1,4)$ $X_A(0,1)$ $X_B(1,2)$ $X_A(3,2)$ $X_A(2,2)$ $Z_B(2,1)$ $Z_B(3,5)$ $X_B(4,4)$ $X_B(0,0)$ $X_B(2,1)$ $Z_B(0,0)$ $X_B(3,5)$ $Z_B(1,2)$ $Z_A(2,2)$ $Z_B(4,4)$ $Z_A(1,4)$ $Z_A(4,4)$ $Z_A(3,2)$ $Z_A(0,1)$ $M_X$ $M_Z$} \\
$[[170,72,8]]$ & \seqcell{$R_X$ $X_A(1,0)$ $X_A(0,12)$ $R_Z$ $X_A(4,14)$ $X_A(2,1)$ $X_A(3,10)$ $Z_B(4,11)$ $X_B(0,11)$ $X_B(2,12)$ $X_B(3,14)$ $Z_B(1,2)$ $Z_B(2,12)$ $Z_B(3,14)$ $X_B(1,2)$ $X_B(4,11)$ $Z_A(0,12)$ $Z_B(0,11)$ $Z_A(3,10)$ $Z_A(2,1)$ $Z_A(1,0)$ $M_X$ $Z_A(4,14)$ $M_Z$} \\
$[[160,40,10]]$ & \seqcell{$R_X$ $X_A(2,3)$ $X_A(3,5)$ $X_A(4,1)$ $R_Z$ $X_B(2,2)$ $Z_B(4,3)$ $X_A(0,9)$ $X_A(1,3)$ $X_B(0,6)$ $Z_B(0,6)$ $Z_B(3,0)$ $Z_B(1,1)$ $X_B(1,1)$ $X_B(3,0)$ $Z_A(1,3)$ $Z_A(0,9)$ $X_B(4,3)$ $Z_B(2,2)$ $Z_A(4,1)$ $Z_A(3,5)$ $Z_A(2,3)$ $M_Z$ $M_X$} \\
$[[270,90,10]]$ & \seqcell{$R_X$ $X_B(1,4)$ $X_B(0,14)$ $X_B(6,0)$ $X_B(5,4)$ $R_Z$ $X_A(3,8)$ $X_B(3,3)$ $Z_A(3,8)$ $Z_A(0,5)$ $X_A(7,2)$ $X_A(5,4)$ $X_A(0,5)$ $X_A(4,12)$ $Z_B(3,3)$ $Z_B(6,0)$ $M_X$ $Z_A(4,12)$ $Z_B(1,4)$ $Z_B(5,4)$ $Z_B(0,14)$ $Z_A(7,2)$ $Z_A(5,4)$ $M_Z$} \\
$[[306,102,12]]$ & \seqcell{$R_X$ $X_A(8,5)$ $X_B(3,8)$ $X_A(6,2)$ $X_B(5,15)$ $X_B(0,16)$ $X_A(2,9)$ $X_A(5,8)$ $X_A(1,0)$ $X_B(4,11)$ $X_B(8,3)$ $X_B(2,15)$ $R_Z$ $X_A(0,12)$ $Z_B(8,3)$ $Z_B(0,16)$ $Z_A(5,8)$ $M_X$ $Z_B(2,15)$ $Z_A(6,2)$ $Z_A(1,0)$ $Z_B(4,11)$ $Z_A(2,9)$ $Z_A(0,12)$ $Z_B(3,8)$ $Z_A(8,5)$ $Z_B(5,15)$ $M_Z$} \\
$[[204,68,10]]$ & \seqcell{$R_X$ $X_A(2,14)$ $X_A(5,8)$ $X_A(1,1)$ $X_A(5,0)$ $R_Z$ $X_B(1,16)$ $X_B(3,2)$ $X_A(1,16)$ $X_B(0,16)$ $X_B(5,16)$ $X_A(0,16)$ $X_B(0,10)$ $X_B(1,0)$ $Z_A(0,16)$ $Z_B(1,16)$ $Z_A(2,14)$ $Z_B(5,16)$ $Z_B(0,10)$ $Z_A(1,1)$ $Z_A(1,16)$ $Z_A(5,8)$ $Z_B(3,2)$ $Z_A(5,0)$ $Z_B(0,16)$ $M_X$ $Z_B(1,0)$ $M_Z$} \\
$[[476,204,16]]$, low-firing & \seqcell{$R_X$ $X_B(9,9)$ $X_A(4,15)$ $X_B(6,7)$ $X_A(6,12)$ $X_A(0,3)$ $X_B(12,8)$ $X_B(13,8)$ $X_A(1,0)$ $X_B(1,8)$ $X_A(12,14)$ $X_A(11,6)$ $X_B(4,16)$ $X_A(13,4)$ $X_B(13,13)$ $X_A(11,4)$ $X_B(7,4)$ $M_X$ $R_Z$ $Z_B(7,4)$ $Z_A(11,4)$ $Z_B(13,13)$ $Z_A(12,14)$ $Z_B(13,8)$ $Z_A(1,0)$ $Z_B(9,9)$ $Z_A(4,15)$ $Z_B(4,16)$ $Z_A(11,6)$ $Z_B(1,8)$ $Z_A(13,4)$ $Z_B(12,8)$ $Z_A(0,3)$ $Z_A(6,12)$ $Z_B(6,7)$ $M_Z$} \\
$[[476,204,16]]$, default & \seqcell{$R_X$ $X_A(6,12)$ $X_A(13,4)$ $X_A(11,4)$ $X_A(11,6)$ $X_A(4,15)$ $X_A(1,0)$ $X_A(12,14)$ $X_A(0,3)$ $X_B(4,16)$ $X_B(7,4)$ $X_B(13,8)$ $X_B(13,13)$ $X_B(6,7)$ $X_B(9,9)$ $X_B(1,8)$ $X_B(12,8)$ $M_X$ $R_Z$ $Z_B(4,16)$ $Z_B(7,4)$ $Z_B(13,8)$ $Z_B(13,13)$ $Z_B(6,7)$ $Z_B(9,9)$ $Z_B(1,8)$ $Z_B(12,8)$ $Z_A(6,12)$ $Z_A(13,4)$ $Z_A(11,4)$ $Z_A(11,6)$ $Z_A(4,15)$ $Z_A(1,0)$ $Z_A(12,14)$ $Z_A(0,3)$ $M_Z$} \\
\midrule\bottomrule
\end{tabular*}
\caption{Gate schedules for the stabilizer measurement circuits of the codes simulated in the main text.}
\label{tab:schedules}
\end{table*}

For $[[476,204,16]]$, the detector firing rate replaces the number of minimum-weight mechanisms as the second criterion. On this code, decoding is limited by shots on which belief propagation does not converge, and their rate grows steeply with the fraction of detectors that fire. Its default schedule applies all $X$-type layers before the $Z$-type ones, each in the order of the monomials of $A$ and $B$, and we searched over the order of the layers within each type for schedules with a lower firing rate, rejecting candidates that lost circuit distance at the screening budgets. Once certified with $10^8$ trials per basis in both distance searches, none of the six surviving candidates preserves the circuit distance of the default schedule, $d_{\rm circ}\le15/16$ for $Z/X$. The one we use has $d_{\rm circ}\le13/15$ and lowers the firing rate from $0.162$ to $0.120$.

\subsection{Telescoping decoder}
\label{sec:decoder}
The decoder uses only the measured syndrome and the detector error model, and decodes all $d$ rounds at once. It follows the telescoping structure of Ref.~\cite{bhardwaj2026highrateqldpcprocessors}, in which a sequence of increasingly expensive stages, listed in Table~\ref{tab:decoder}, each accepts a shot only if it finds a correction consistent with the syndrome, so that the expensive stages run only on the shots that the cheaper ones leave undecoded. Before the first stage, a belief-propagation pass on the detectors of the other basis sets the prior probabilities of the fault mechanisms, and the two bases exchange information again if the first stage fails. Shots on which no belief-propagation stage converges reach the final local search, whose library of low-weight logical operators is computed once from the code, by an information-set search on one round of the detector error model, before any shot is sampled. Throughout, ``most likely'' refers to the smallest sum of $\log[(1-p_j)/p_j]$ over the fault mechanisms of a correction, with the priors $p_j$ of that shot. The decoder never accesses the sampled error or the true logical observable, which are read only after its decision to count failures.

\begin{table*}[t!]
\centering\renewcommand{\arraystretch}{1.25}
\begin{tabular}{@{}ll@{}}
\toprule\midrule
Stage & \decodercell{Method} \\
\midrule
0 & \decodercell{Belief propagation on the detectors of the other basis, which sets the priors of the fault mechanisms} \\
1 & \decodercell{Serial min-sum belief propagation with memory} \\
2 & \decodercell{Relay belief propagation~\cite{Mueller_2025}, which chains runs of belief propagation with memory} \\
3 & \decodercell{Belief propagation over perturbed priors} \\
4 & \decodercell{Relay belief propagation on the GARI form of the error model~\cite{Maan_2026}, which removes the four-cycles created by faults with both $X$ and $Z$ components} \\
5 & \decodercell{Local search on shots where no stage converges. It takes the logical class returned by a plurality of rescue relay runs, if there is one, and otherwise the most likely valid correction among those obtained by ordered-statistics decoding, windowed local search, and the application of low-weight logical operators followed by re-decoding of the affected windows of rounds} \\
\midrule\bottomrule
\end{tabular}
\caption{Stages of the telescoping decoder. Each stage runs only on the shots that the previous ones leave undecoded.}
\label{tab:decoder}
\end{table*}

The final search runs with a fixed budget, which we raised fourfold for all Pauli points with $p\ge0.4\%$, for some points of the smaller codes $[[90,40,6]]$, $[[170,72,8]]$ and $[[204,68,10]]$, and for the Pauli curve of $[[476,204,16]]$ shown in Fig.~\ref{fig:1}(d)-(e), where it lowers the logical error rate by a factor of about $2.2$. All erasure simulations use the fixed budget.

With heralded erasures, each of the four independent components $IX$, $IZ$, $XI$ and $ZI$ of an erased gate receives prior probability $0.499$ for that shot. A uniformly random two-qubit Pauli error is equivalent to these four components occurring independently with probability $1/2$, so this prior is exact up to the offset, which we keep because a prior of exactly $1/2$ stalls min-sum belief propagation.

\end{document}